\documentclass{aa}
\usepackage{graphicx}
\usepackage{txfonts}
\usepackage{todonotes}
\usepackage[normalem]{ulem}
\usepackage{amstext}
\usepackage[breaklinks=true]{hyperref}
\usepackage{xspace}
\usepackage{multirow}

\usepackage{listings}
\makeatletter
\renewcommand*\aa@pageof{, page \thepage{} of \pageref*{LastPage}}
\makeatother

\newcommand{\orcit}[1]{\protect\href{https://orcid.org/#1}{\protect\includegraphics[width=8pt]{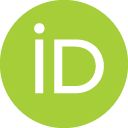}}}

\newcommand{\gdr}[1]{\gaia~DR#1\xspace}

\newcommand{\gaia}{\textit{Gaia}\xspace}

\newcommand{\bprp}{\ensuremath{G_{\rm BP}-G_{\rm RP}}\xspace}

\newcommand{\xpor}{BP or RP\xspace}

\newcommand{\pupil}{\ensuremath{\mathcal{A}}}
\newcommand{\gaiaxpy}{\texttt{GaiaXPy}\xspace}

\newcommand{\secname}{Sect.}

\newcommand{\secref}[1]{\secname~\ref{sec:#1}}

\newcommand{\figref}[1]{Fig.~\ref{fig:#1}}

\newcommand{\instref}[1]{\inst{\ref{inst:#1}}}
\authorrunning{P.~Montegriffo~et~al.}

\begin{document} 

\title{\gaia Data Release 4: External calibration of BP/RP low-resolution spectroscopic data}
%
%
\author{
P.~Montegriffo\orcit{0000-0001-5013-5948}\instref{oabo}\fnmsep\thanks{Corresponding author: P.~Montegriffo\newline
e-mail: \href{mailto:paolo.montegriffo@inaf.it}{\tt paolo.montegriffo@inaf.it}}
\and
F.~De~Angeli\orcit{0000-0003-1879-0488}\instref{ioa}
\and
R.~Andrae\orcit{0000-0001-8006-6365}\inst{\ref{inst:mpia},\ref{inst:dza}}
\and
M.~Bellazzini\orcit{0000-0001-8200-810X}\instref{oabo}
\and
L.~Delchambre\orcit{0000-0003-2559-408X}\instref{liege}
\and
M.~Messineo\orcit{0000-0002-7198-1518}\instref{oapa}
\and
D.~Ruz-Mieres\orcit{0000-0002-9455-157X}\instref{ioa}
\and
M.~Riello\orcit{0000-0002-3134-0935}\instref{ioa}
\and
D.~W.~Evans\orcit{0000-0002-6685-5998}\instref{ioa}
\and
E.~Pancino\orcit{0000-0003-0788-5879}\instref{oafi}
\and
N.~Sanna\orcit{0000-0001-9275-9492}\instref{oafi}
\and
M.~Tsantaki\orcit{0000-0002-0552-2313}\instref{oafi}
\and
M.~Fouesneau\orcit{0000-0001-9256-5516}\instref{mpia}
\and
R.~Sordo\orcit{0000-0003-4979-0659}\instref{oapd}
\and
G.~Busso\orcit{0000-0003-0937-9849}\instref{ioa}
\and
C.~Cacciari\orcit{0000-0001-5174-3179}\instref{oabo}
\and
J.~M.~Carrasco\orcit{0000-0002-3029-5853} \inst{\ref{inst:barcelona},\ref{inst:ub},\ref{inst:ieec}}
\and
C.~Jordi\orcit{0000-0001-5495-9602}\instref{ub}
\and
G.~Altavilla\orcit{0000-0002-9934-1352}\inst{\ref{inst:oaroma},\ref{inst:asi}}
\and
M.~A.~Barstow\orcit{0000-0002-7116-3259}\instref{lei}
\and
A.~G.~A.~Brown\orcit{0000-0002-7419-9679}\instref{leiden}
\and
P.~W.~Burgess\orcit{0009-0002-6668-4559}\instref{ioa}
\and
M.~Davidson\orcit{0000-0001-9271-4411}\instref{ifa}
\and
N.~C.~Hambly\orcit{0000-0002-9901-9064}\instref{ifa}
\and
D.~L.~Harrison\orcit{0000-0001-8687-6588}\inst{\ref{inst:ioa},\ref{inst:ifc}}
\and
S.~Marinoni\orcit{0000-0001-7990-6849}\inst{\ref{inst:oaroma},\ref{inst:asi}}
\and
M.~Rainer\orcit{0000-0002-8786-2572}\instref{oabr}
\and
N.~Rowell\orcit{0000-0003-3809-1895}\instref{ifa}
\and
L.M.~Sarro\orcit{0000-0002-5622-5191}\instref{daie}
\and
N.~A.~Walton\orcit{0000-0003-3983-8778}\instref{ioa}
}


\institute{
INAF -- Osservatorio di Astrofisica e Scienza dello Spazio di Bologna, Via Gobetti 93/3, 40129 Bologna, Italy
\label{inst:oabo}
\and
Institute of Astronomy, University of Cambridge, Madingley Road, Cambridge CB3 0HA, UK\label{inst:ioa}
\and
Max-Planck-Institute for Astronomy, K\"onigstuhl 17, 69117 Heidelberg, Germany\label{inst:mpia}
\and
Deutsches Zentrum f\"ur Astrophysik, Postplatz 1, 02826 G\"orlitz, Germany\label{inst:dza}
\and
Institut d'Astrophysique et de G\'eophysique, Universit\'e de Li\`ege, 19c, All\'ee du 6 Ao\^ut, 4000, Li\`ege, Belgium\label{inst:liege}
\and
INAF -- Osservatorio Astronomico di Palermo, Piazza del Parlamento, 1, 90134 Palermo, Italy\label{inst:oapa}
\and
INAF -- Osservatorio Astrofisico di Arcetri, Largo E. Fermi, 5, 50125 Firenze, Italy\label{inst:oafi}
\and
INAF - Osservatorio Astronomico di Padova, Vicolo Osservatorio 5, 35122 Padova, Italy\label{inst:oapd}
\and
Departament de F\'isica Qu\`antica i Astrof\'isica (FQA), Universitat de Barcelona (UB), Mart\'i i Franqu\`es, 1, 08028 Barcelona, Spain\label{inst:barcelona}
\and
{Institut de Ci\`encies del Cosmos (ICCUB), Universitat de Barcelona (UB), Mart\'i i Franqu\`es, 1, 08028 Barcelona, Spain\label{inst:ub}}
\and
{Institut d'Estudis Espacials de Catalunya (IEEC), Edifici RDIT, Campus UPC, 08860 Castelldefels (Barcelona), Spain\label{inst:ieec}}
\and
INAF -- Osservatorio Astronomico di Roma, via Frascati 33, 00078 Monte Porzio Catone (Roma), Italy\label{inst:oaroma}
\and
Space Science Data Center - ASI, Via del Politecnico SNC, 00133 Roma, Italy\label{inst:asi}
\and
School of Physics \& Astronomy, University of Leicester, Leicester LE9 1UP, UK\label{inst:lei}
\and
Leiden Observatory, Leiden University, Einsteinweg 55, 2333 CC Leiden, The Netherlands\label{inst:leiden}
\and
Institute for Astronomy, School of Physics and Astronomy, University of Edinburgh, Royal Observatory, Blackford Hill, Edinburgh, EH9~3HJ, UK
\label{inst:ifa}
\and
Kavli Institute for Cosmology, Institute of Astronomy, Madingley Road, Cambridge, CB3 0HA, UK\label{inst:ifc}
\and
INAF - Osservatorio Astronomico di Brera, via E. Bianchi 46, 23807 Merate (LC), Italy\label{inst:oabr}
\and
Department of Artificial Intelligence, Universidad Nacional de Educación a Distancia, c/ Juan del Rosal 16, E-28040 Madrid, Spain\label{inst:daie}
}

\date{Received xxx 00, 2026; accepted xxx 00, 2026}

\abstract
{\gaia Data Release 4 (\gdr{4}) contains astrometry and photometry for about $2.8$ billion sources based on observations collected over the first 66 months of operations. A key data product of this release is the low-resolution Blue and Red Photometer (BP/RP) spectra for $\sim1.8$ billion sources.}
{This paper presents the external calibration of these low-resolution spectra, detailing the input data, algorithms, and validation. We focus on quantifying the data quality and describing the instrumental features necessary for optimal catalogue use.}
{We calibrate an instrument model that links the internal mean BP/RP spectra to their absolute spectral energy distributions (SEDs) using an expanded set of standard calibrators. The calibration models the instrument's dispersion relation, transmission, and line spread functions (LSF), and is optimised through a total least-squares regression that accounts for uncertainties in both the \gaia and reference spectra.}
{The updated \gdr{4} calibration mitigates the magnitude- and colour-dependent systematic biases present in previous releases, eliminating artificial flux depressions and yielding a reliable optical continuum. Synthetic photometry derived from the absolute SEDs demonstrates flat colour terms, stable zero-points between $G=11$ and $G \sim 18$, and all-sky spatial homogeneity bounded within a few millimagnitudes. Furthermore, cross-validation against quasar and Wolf-Rayet samples confirms a global wavelength calibration accuracy of $1-2$~nm across the optical domain.}
{This absolute calibration allows users to project \gaia spectra into absolute physical units or forward-model synthetic spectra from theoretical SEDs. To support these analyses, the complete \gdr{4} instrument model and the necessary calibration tools are released to the community through the \gaiaxpy software package.}
 

\maketitle

\section{Introduction}
\label{sec:introduction}

The Gaia mission \citep{DR1-DPACP-18}, operated by the European Space Agency (ESA), expands our knowledge of the structure and evolution of the Milky Way through astrometric, photometric, and spectroscopic observations. 
The third Data Release \citep[\gdr3,][]{DR3-DPACP-185} provided data collected over the first 34 months of the mission, including low-resolution Blue Photometer/Red Photometer (BP/RP) spectra for about 220 million sources brighter than $G=17.65$. 
\citet{EDR3-DPACP-118} and \citet{EDR3-DPACP-120} described the calibration methodologies for these spectra, providing a foundation to understand the instrumental and observational effects.

Gaia Data Release 4 \citep[\gdr4,][]{DR4-DPACP-297} encompasses all data collected during the first 66 months of the mission (the full nominal operations) and removes any brightness constraint on the BP/RP spectra. 
This expansion increases the data volume and requires the calibration to address the evolution of the instrument response over a longer period. The calibration of Gaia spectroscopic data is a two-step process. First, internal calibration \citep{DR4-DPACP-282} removes spatial and temporal variations in the raw data to establish a common \emph{mean} reference system. Second, external calibration transforms this mean reference into physical units (wavelengths and fluxes) to align the data with established photometric standards.

Over an extended period, the instrument's response drifts due to aging, environmental changes, or operational adjustments. This increased complexity for the internal calibrations impacts the external calibration by increasing the discrepancy between the mean reference system and the pre-launch nominal instrument model. This paper discusses how the calibration methodology has evolved to handle these complexities, refine the instrument model, and account for systematic errors across a broader magnitude range.

A conceptual clarification is necessary. Users often interpret Gaia's mean spectra and integrated photometry as direct reflections of inherent physical source characteristics, assuming a perfectly stable instrument throughout the mission. This assumption leads to the flawed practice of directly comparing instrument models across different data releases. 
In reality, the published mean \emph{data} represent the response of an abstract mean \emph{instrument}. This construct is a convolution of the physical hardware (e.g., optics, detectors, and dispersing elements) and the algorithmic processes used to calibrate and combine individual observational epochs. Consequently, this mean reference system, whether photometric or spectroscopic, does not evolve continuously from one data release to the next. Instead, it undergoes a discrete shift with each release, driven by updates to the calibration models and changes in the initial bootstrap data. 

Therefore, comparing model properties like passbands, zero-point magnitudes, or dispersion relations across different releases is inappropriate, as these characteristics are re-established with each release. For this reason, this paper does not directly compare instrument model components with \gdr3; instead, we compare residuals of calibrated spectra and measurements derived from them, such as synthetic photometry.

\section{Calibrators}\label{sec:calibrators}

In the context of the Gaia mission, external calibration entails anchoring the internally calibrated spectro-photometric data to absolute astronomical standards from ground- and space-based observations. This calibration process defines the physical instrument model and transforms the data into absolute physical units. The procedure benchmarks Gaia's data against an array of primary spectro-photometric standards and auxiliary sources. This combined dataset is used to model light redistribution due to diffraction, calibrate the global spectral response of the BP and RP photometers, accomplish the wavelength calibration, and mitigate residual systematic effects.

For \gdr4, the calibration relies on four primary groups of standards. The core reference is the Spectro-Photometric Standard Stars (SPSS) project, an initiative designed to provide absolute calibrations for Gaia photometry. For this release, version V3.4 of the SPSS was used \citep{LL:MTZ-002}, comprising 174 stars spanning various spectral types calibrated onto the CALSPEC\footnote{\url{https://www.stsci.edu/hst/instrumentation/reference-data-for-calibration-and-tools/astronomical-catalogs/calspec}} scale \citep{bohlin14,bohlin20} with a flux accuracy of about $1\%$ \citep{Pancino2012,Altavilla2015,Pancino2021,DR3-DPACP-136}. This sample is augmented by 60 stars from the Passband Validation Library (PVL) \citep{Pancino2021}. Although originally intended for validation due to less stringent absolute accuracy requirements (up to 5\% and flux stability variations up to $\sim0.05$~mag), a subset of these stars—including bright O, B, and late M types unrepresented in the SPSS—was incorporated into the instrument model calibration. To ensure accurate photometric scaling across the ultraviolet, optical, and near-infrared domains, we also included standard stars from the CALSPEC database \citep{bohlin14}, a reference system now used across multiple space observatories including HST, JWST, and Roman. Finally, the primary set includes 32 hot DA white dwarfs (DAWDs) with $V$ magnitudes between 16.5 and 19.5, sourced from \citet{DAWD}.

The calibrator set has been expanded since \gdr3 to impose additional observational constraints on the instrument model  through the inclusion of secondary calibrators. These secondary sources feature prominent emission lines across the full wavelength spectrum and are used to constrain the wavelength and Line Spread Function (LSF) calibrations. We incorporated 200 of the brightest quasars (QSOs) selected from the Milliquas 7.2 catalogue \citep{Milliquas}. These QSOs were selected for having emission lines within the 330-1100~nm range and $G < 19$. Their spectra, sourced from the SDSS-DR16Q catalogue \citep{SDSS-DR16Q}, were supplemented with models to guarantee continuous coverage across the optical domain (see Appendix C in \citet{DR3-DPACP-101} and \citet{2018MNRAS.473.1785D}). 

Furthermore, we included four compact planetary nebulae (PNe) provided by the Euclid mission's calibration team \citep{EuclidPN}. Because PN spectra are virtually devoid of continuum and possess narrow intrinsic line widths, they deliver a potent constraint on the monochromatic LSF at various wavelengths. To avoid LSF blurring effects caused by Gaia's slitless operation, we selected only the four most compact objects from the Euclid UV-NIR spectral atlas: SMP LMC 58, SMP LMC 104a, SMP SMC 1, and SMP SMC 20.\footnote{For calibration purposes in Gaia, the practical limit for the angular size of a source is set at 0.15 arcseconds.} These PNe place strict constraints on the Instrument Model (see \secref{opt}).

\begin{figure}
\begin{center}
\centerline{
\includegraphics[width=0.4\columnwidth]{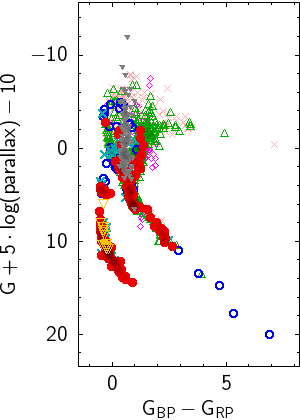}
\includegraphics[width=0.4\columnwidth]{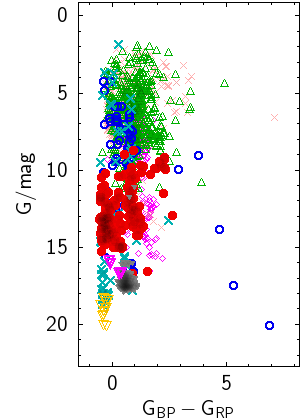}
\includegraphics[width=0.2\columnwidth]{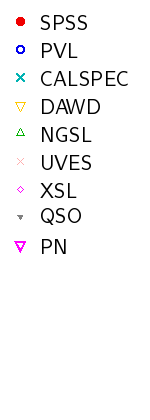}}
\caption{Colour magnitude diagrams for the whole set of calibrators used in external calibration processing and validations. On the vertical axes are absolute (\emph{left}) and apparent (\emph{right}) $G$ magnitudes.}
\label{fig:calibratorsCmd}
\end{center}
\end{figure}

For validation purposes, we also used catalogues from the Next Generation Spectral Library \citep[NGSL,][]{ngsl16, NGSL}, the UVES-POP library \citep{UVES}, and the X-shooter Spectral Library \citep[XSL]{XSL}. 

To provide an overview of the photometric parameter space spanned by our selected sources, \figref{calibratorsCmd} illustrates the colour-magnitude diagram for both the calibrator and the validator datasets. The combined sample covers a broad range of spectral types and magnitudes, ensuring that the resulting instrument model is well-constrained across various source classes. A major improvement over \gdr{3} is that the updated calibrator database now fully covers the entire wavelength range sampled by Gaia's spectrophotometers, whereas many emission-line objects used in \gdr{3} provided only partial coverage of the RP domain. This complete spectral coverage provides a distinct advantage for the optimisation procedure, as detailed in \secref{opt}.

\section{The instrument model}\label{sec:im}

The external calibration instrument model, along with the optimisation process and the calibration strategy for \gdr{3}, was thoroughly outlined by \citet{EDR3-DPACP-120}. Here, we will revisit the primary assumptions that underpin the external calibration, highlighting the differences in the calibration methodology between the current and prior data release.

The expected mean \xpor spectrum of a source is related to its Spectral Energy Distribution (SED) through an integral equation of the form:
\begin{equation}
\label{eq:xpCompact}
n_e(u) = \int\, I(u,\lambda)\cdot n_p(\lambda) \, {\rm d}\lambda 
\end{equation}
where the observed spectrum $n_e(u)$ is the internally calibrated mean spectrum in units of photo-electrons per second, $\textrm{e}^- \textrm{s}^{-1}$ ($u$ denotes a coordinate in the data space, commonly referred to as a \emph{pseudo-wavelength}\footnote{Conventionally, mean spectra are roughly centred at pseudo-wavelength u=30 and can be roughly interpreted as a CCD pixel position in the mean reference frame established by the internal calibration.}, $I(u,\lambda)$ is the instrument kernel (see below, Eq.\eqref{eq:IM}), 
and $n_p(\lambda)$ is the spectral photon flux distribution (SPD). This is a natural choice, provided that the detectors are photon-counting devices.
The SPD (hereafter expressed in units of $\rm photon~ m^{-2} s^{-1} nm^{-1}$) is related to the source SED $f(\lambda)$ by the equation:
\begin{equation}
    n_p(\lambda) = \frac{10^{-8}\lambda}{hc} f(\lambda)
\end{equation}
where $hc$ is the product of the Planck constant and the vacuum speed of light, and $f(\lambda)$ is expressed in units of $\rm W ~m^{-2} nm^{-1}$ (the factor $10^{-8}$ compensates for per-nm flux units; all other measurements and constants are expressed in S.I. units).

\par\noindent The instrument kernel $I(u,\lambda)$ in \eqref{eq:xpCompact} is a combination of the following components:
\begin{equation}
    \label{eq:IM}
    I(u,\lambda) = \pupil\, \mathcal{C}(u)\, L_\lambda\left(u - u_d(\lambda)\right) \, R(\lambda)
\end{equation}
where:
\begin{itemize}
    \item $\mathcal{A}$ is the pupil area of the telescope;
    \item $\mathcal{C}$ is a semi-empirical a-posteriori correction, newly introduced in \gdr{4}, that absorbs residual small-scale systematic variations as a function of pseudo-wavelength (see the online documentation\footnote{\url{https://gea.esac.esa.int/archive/documentation/GDR4/Data_processing/chap_cu5pho/sec_cu5pho_specProcessing/cu5pho_ssec_specExtCalib.html}} for details);
    \item $L_\lambda$ is the LSF, that is, the one-dimensional intensity distribution in the spectrum of a monochromatic point source;
    \item $u_d(\lambda)$ is the dispersion model, i.e., the relation that links absolute wavelengths to pseudo-wavelength coordinates;
    \item $R(\lambda)$ is the response function: it represents the ratio between the number of detected photons and the number of photons entering the telescope aperture per wavelength interval.
\end{itemize}
Integration in equation \eqref{eq:xpCompact} is limited to wavelength intervals where the response is not zero, which approximately span 330 to 675 nm for BP and from 620 to 1060 nm for RP. These intervals correspond roughly to pseudo-wavelength ranges of [50-14] for BP\footnote{The dispersion direction for the BP instrument is inverted: when a mean BP spectrum is represented as a function of pseudo-wavelengths, the wavelength decreases from left to right.} and [10-51] for RP. Beyond these ranges, the tails of the mean spectra are composed entirely of nonlocal photons scattered from other parts of the spectrum, as described by the extended tails of the LSF.
\par\noindent
Eq.\eqref{eq:IM} implicitly assumes that the instrument model does not depend on the source brightness, the observing conditions, the timing, or the number of raw observations. This is because it refers to the mean common reference system defined by the internal calibration process; all differential effects affecting the raw observations, including gate activations and window classes, are ideally removed by the process. For these reasons, the instrument model is the same for all sources and does not depend on the luminosity or colour of the sources.

The instrument model is constructed as a modified version of the nominal instrument model, which was established based on pre-launch data and lab measurements of satellite components. Using a nominal instrument model aids in resolving ambiguous solutions by providing a dependable initial estimate for instrument components that might be poorly constrained by the calibrators used. The instrument model includes perturbation functions that are controlled by parameters adjusted through an optimisation process using a set of calibrators with known SEDs. The only exception to this scheme is the LSF model, which is based on a linear combination of a special set of two-dimensional basis functions computed through a generalised principal component analysis \citep[][]{ye} on a large set of theoretical LSFs, including randomly generated realistic wavefront error (WFE) maps \citep{LL:PMN-012}. In the \gdr{4} implementation, this model incorporates an additional diffuse Gaussian component to better capture extended spatial systematic effects. These effects, which are not adequately addressed by the base calibration model, manifest as significantly higher-than-expected flux levels in the tails of the spectra. 
This addition to the LSF is part of a broader revision of the instrument model components for \gdr{4}; the online documentation provides a complete description of these updates.

\subsection{Discrete matrix formulation and projection}\label{sec:im_sub}
In the software implementation, the integral in Eq. \ref{eq:xpCompact} is numerically evaluated on a discrete wavelength grid $\mathbf{w}$ with step $\Delta\lambda$ and an along-scan (AL) sampling grid $\mathbf{u}$. 
We define the Instrument Matrix $\mathbf{M} \in \mathbb{R}^{n_u \times n_w}$, which maps the SPD to the pseudo-wavelength pixel space, as:
\begin{equation}
\label{eq:inst_matrix}
\mathbf{M}_{ik} = \pupil \cdot \Delta\lambda \cdot \mathcal{C}(u_i) \cdot L(u_i, w_k) \cdot R(w_k)
\end{equation}
The predicted flux density vector in the pixel space $\mathbf{f}_\mathrm{pseudo}$ is calculated as:
\begin{equation}
\mathbf{f}_\mathrm{pseudo} = \mathbf{M} \cdot \mathbf{s}
\end{equation}
where $\mathbf{s}$ is the SPD vector sampled at $\mathbf{w}$.

The Gaia BP/RP (hereafter XP) spectra are represented in a coefficient space. 
As \secref{calibrators} already explained, a major improvement in \gdr{4} compared to previous releases is the availability of calibrators with full wavelength coverage. This makes it possible to project model predictions into the coefficient space, enabling a direct comparison with observations. The main advantage is that the mean spectral covariances in the coefficient space can be inverted to compute weighted residuals. Performing the same operation in sample space is numerically unstable because the transformed covariance matrices become ill-conditioned and lack the full mathematical rank required for stable inversion. 

To align the model with observations, the predicted flux is projected via the pseudo-inverse of the design matrix of the bases used for the mean spectra representation, $\mathbf{D}^{-1}$. The final predicted coefficient vector $\mathbf{c}$ is:
\begin{equation}
\label{eq:projection}
\mathbf{c} =\mathbf{D}^{-1} (\mathbf{M} \cdot \mathbf{s}) = \mathbf{K} \cdot \mathbf{s}
\end{equation}
where $\mathbf{K}$ is the Instrument Kernel matrix.
Another key difference between \gdr{4} and \gdr{3} lies in the choice of the basis functions used to represent the mean spectra. As explained by \citet{DR4-DPACP-282}, the mean spectra in \gdr{4} are modeled as a linear combination of cubic B-splines, instead of the Gauss-Hermite functions adopted in previous releases. This new representation provides full support over the pseudo-wavelength range $[-13, 73]$ and uses 51 and 55 coefficients for the BP and RP spectra, respectively. The main motivation for this change was to reduce the spurious wiggles that are inherent to Gauss-Hermite functions.

\section{Optimisation}\label{sec:opt}

The global objective function is as follows:
\begin{equation}
\label{eq:global_chi2}
    \chi^2(\mathbf{p}) = \left( \sum_{k=1}^{N_\mathrm{obs}} \left\| \mathbf{y}_k - \alpha_k \, \mathcal{M}_k(\mathbf{p}_\mathrm{global}, \mathbf{s}_k) \right\|_{W_k}^2 \right) \cdot \left[ 1 + \sum_{i} \omega_i \, \mathcal{P}_i(\mathbf{p}_\mathrm{global}) \right]
\end{equation}
where the first term represents the fidelity of the raw data ($\chi^2_\mathrm{data}$) and the second term is the penalty factor (Regularisation Term). 
Here:
\begin{itemize}
    \item $\mathbf{y}_k$ represents the observed flux vector for the k-th observation, typically a 1D array of spectral coefficients.
    \item $\mathcal{M}_k(\mathbf{p}_\mathrm{global}, \mathbf{s}_k)$ is the forward instrument model. It takes the current global parameters (LSF, dispersion, response) and the fixed source covariates $\mathbf{s}_k$ (the reference SED) to predict the expected coefficients distribution.
    \item $\left\| \cdot \right\|_{W_k}^2$ denotes the squared Mahalanobis distance, weighted by the inverse covariance matrix $W_k$.
    \item $\alpha_k$ is a local nuisance parameter that accounts for absolute flux variability. This parameter is set to $1.0$ for standard stars (SPSS, CALSPEC), while for the rest of the calibrators, for any given state of $\mathbf{p}_\mathrm{global}$, the optimal $\alpha_k$ is found via a linear least-squares step.
\end{itemize}

The penalty term balances the trade-off between fitting the data perfectly and maintaining a smooth, physically plausible model. In the implementation, this is expanded into a weighted sum $\sum_{i} \omega_i \mathcal{P}_i$ to provide granular control over constraints such as dispersion anchoring or non-negativity of the LSF.

\begin{figure}[]
    \centerline{
    \includegraphics[width=(\columnwidth)-5mm]{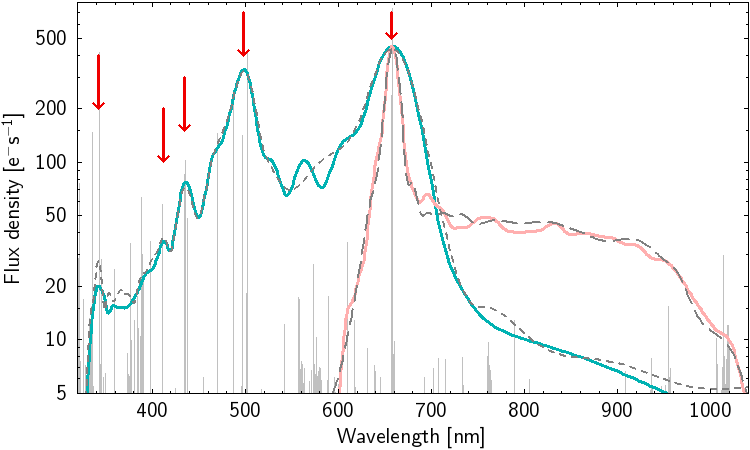}}
    \centerline{
    \includegraphics[width=(\columnwidth)-5mm]{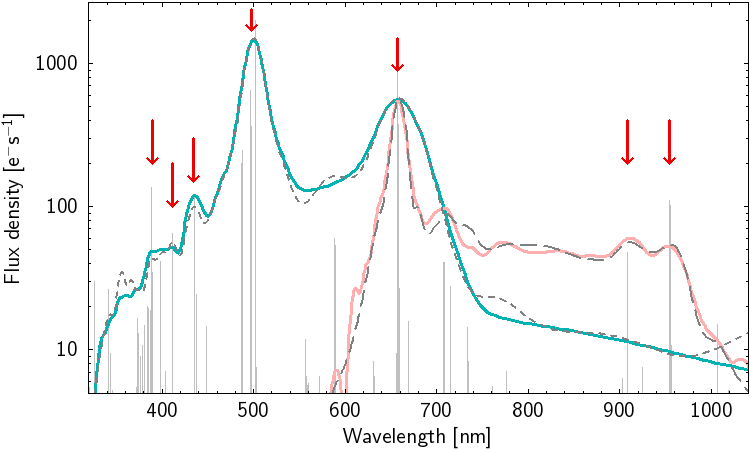}}
\caption{A series of emission lines from two planetary nebulae (\texttt{Gaia\,DR4\,4668711162507220352} on \emph{top} and  \texttt{Gaia\,DR4\,4657934196291640704} on \emph{bottom}) defines a set of anchor points for the dispersion relation (red arrows).
Dashed gray curves represent the model predictions, cyan and pink curves are the sampled mean BP and RP spectra as a function of wavelength, and the vertical gray lines are the full-resolution source SEDs.}
\label{fig:pn}
\end{figure}

Figure~\ref{fig:pn} demonstrates how dispersion anchoring points are defined based on the position of emission lines in a set of planetary nebula spectra. Because these SEDs lack a continuum, we can detect faint spectral features at the edges of the wavelength range, or elusive features like the H$\alpha$ line in the BP spectrum, which is normally overwhelmed by the continuum diffuse light.

The model is optimised in two steps. First, a Differential Evolution (DE) global searcher \citep{storn} explores the parameter space. Second, an Affine-Invariant Markov Chain Monte Carlo (MCMC) sampler \citep{2013PASP..125..306F} maps the full posterior probability distribution.

Due to the relatively large number of model parameters (44 for the BP model and 45 for the RP model), the DE optimisation used a progressively increasing population of walkers\footnote{In DE, a walker is a single candidate solution within the algorithm's population.}. Initial runs employed approximately 1000 walkers over several thousand iterations. In subsequent cycles, the population size increased, reaching $10^4$ walkers for $10^3$ iterations during the final refinement stage. At the end of each cycle, the best model of the walker population was used as the starting point for the next cycle. Following the final DE run, the best 1000 models out of 10000 walkers were selected from the final population ensemble to initialise the MCMC sampler. This allowed a thorough mapping of the full posterior probability distribution. 

The final output of the external calibration process consists of the ensembles of BP and RP instrument models derived from MCMC, each comprising $10^3$ models. These ensembles are available to the community through the \gaiaxpy software package.\footnote{\url{https://gaia-dpci.github.io/GaiaXPy-website/}} For example, in the APSIS pipeline, \citet{DR4-DPACP-192} compute a BP/RP model spectrum for each instrument model in the ensemble and average them into a mean BP/RP model spectrum.

Finally, due to residual inhomogeneities in the mean spectra of gated observations\footnote{In \gaia, gates are electronic mechanisms activated to shorten the effective integration time for bright stars, preventing CCD saturation while slightly altering the instrumental signature.}, external calibration relied primarily on ungated observations ($G>11$). In \secref{validation}, we investigate the presence of systematic residuals for bright sources where gates were activated. 



\section{Basis inversion and SED reconstruction}\label{sec:basisInversion}

The transformation from the internally calibrated mean BP/RP spectra (represented by the coefficient vector $\mathbf{b}$) to the externally calibrated Spectral Energy Distributions (SED) published in \gdr{3} as sampled spectra requires the application of the inverse basis transformation matrix $\mathbf{H}$. This matrix recovers the absolute spectrum while incorporating the external calibration steps (absolute flux and wavelength scaling). $\mathbf{H}$ is constructed so that the number of inverse bases matches the number of original bases, making the transformation square and computationally efficient.

An additive functional fit to the residuals is then applied to the continuous instrument response to correct small systematic discrepancies not captured by the primary calibration.

As Eq.~\eqref{eq:projection} shows, the transformation from the sampled pixel-space fluxes back to the coefficient space uses the pseudo-inverse of the design matrix $\mathbf{D}^{-1}$. The design matrix $\mathbf{D}$ is rectangular because there are more pixels than BP/RP coefficients.

To connect the physical source spectrum to the observed coefficients, the source SPD must be convolved with the instrument's LSF. This step requires a numerical approximation because the integral cannot be solved analytically for arbitrary LSF shapes. To avoid integration errors and aliasing, we convolve the spectra on a dense, high-resolution internal wavelength grid $\lambda$. Because the mean-spectral basis functions are defined in the AL pseudo-wavelength coordinate system, this high-resolution wavelength grid must first be mapped into the AL space using the instrument’s absolute dispersion relation $u_w = u_{0}(\lambda)$. The basis functions are then evaluated at these mapped coordinates, producing the high-resolution internal basis matrix $\boldsymbol{\Phi}_{w}$.

The footprint of the instrument is characterised by the LSF kernel $\mathbf{L}$, which is evaluated in the optimised state and scaled column-by-column by the a-posteriori correction array $\mathcal{C}(u)$. Let $\mathbf{C}$ be a diagonal matrix where the diagonal elements are $\mathbf{C}_{ii} = \mathcal{C}(u_i)$. Mirroring the construction of the Instrument Matrix $\mathbf{M}$ (Eq.~\ref{eq:inst_matrix}), we integrate the LSF over the basis functions by multiplying the kernel with the high-resolution basis matrix, scaling by the integration step size $\Delta\lambda$ and the pupil area \pupil:
\begin{equation}
    \mathbf{M}_\mathrm{basis} = \mathbf{C} \cdot \mathbf{L} \cdot \boldsymbol{\Phi}_{w} \cdot (\Delta\lambda \cdot \pupil)
\end{equation}

This matrix $\mathbf{M}_\mathrm{basis}$ represents the continuous physical model evaluated in the discrete sample space. It is projected back into the coefficient space using the inverse design matrix:
\begin{equation}
    \mathbf{K}_\mathrm{basis} = \mathbf{D}^{-1} \cdot \mathbf{M}_\mathrm{basis}
\end{equation}

Because this projection models a physical smoothing process driven by the instrument's Line Spread Function and non-linear dispersion, it attenuates high-frequency spectral information. Mathematically, this rapid decay of singular values makes the projection ill-conditioned, rendering direct inversion numerically unstable, as it would amplify observational noise into unphysical oscillations. Instead, we perform a singular value decomposition on $\mathbf{K}_\mathrm{basis}$. To obtain the well-conditioned basis transformation matrix $\mathbf{H}$, we regularise the inversion by dropping the $q$ smallest singular values from the decomposition (Hard Quenching). The transposed regularised inverse yields our transformation matrix:
\begin{equation}
    \mathbf{H} = (\mathbf{K}_\mathrm{reg}^{-1})^{T}
\end{equation}

With $\mathbf{H}$ computed, the effective output design matrix mapping optimised coefficients to absolute flux is:
\begin{equation}
    \mathbf{D}_\mathrm{xp} = \mathbf{H} \cdot \mathbf{D}
\end{equation}

For any given source, the effective SPD ($f_{\text{eff}}$) is predicted by operating $\mathbf{D}_\mathrm{xp}$ on the source's optimised spectral coefficients. Because the basis inversion projects the data back into the physical domain without explicitly dividing out the system's transmission efficiency, $f_{\text{eff}}$ represents the source's Spectral Photon Distribution modulated by the actual global response of the instrument (i.e., $f_{\text{eff}} \approx f_{\text{true}} \cdot R_{\text{actual}}$). To account for unmodeled physical systematics across the instrument, a global additive response curve $\Delta R(\lambda)$ is computed. For a set of reliable flux calibrators (e.g., SPSS), we evaluate the residual target difference $\mathbf{t}$ between the normalised effective SPD and the nominal instrument response $R_{\text{nom}}$:
\begin{equation}
    \mathbf{t} = \left( \frac{f_{\text{eff}}}{f_{\text{true}}} \right) - R_{\text{nom}}
\end{equation}
where $f_{\text{true}}$ is the externally known reference flux. The residual target difference is median-smoothed with a window of width $W$ in the wavelength domain to extract the systematic additive response term:
\begin{equation}
    \Delta R(\lambda) = \textrm{MedianSmoother}(\mathbf{t}, \lambda, W)
\end{equation}
The final unified instrument response curve is the nominal response plus this non-parametric empirical correction.

Because the wavelength overlap of the two independent instruments (BP and RP) is small compared to the full optical domain, we choose to merge their reconstructed effective SEDs into a single, continuous spectrum. First, a unified wavelength grid $\lambda$ is defined spanning from the minimum BP wavelength to the maximum RP wavelength with constant step size. We evaluate the effective design matrix $\mathbf{D}_\mathrm{xp}$ for both BP and RP on this unified grid to obtain the partial predicted fluxes $f_\mathrm{BP}(\lambda)$ and $f_\mathrm{RP}(\lambda)$, and their corresponding covariance matrices:
\begin{equation}
    \mathbf{C}_{f} = \mathbf{D}_\mathrm{xp} \cdot\mathbf{\Sigma}_\mathrm{cc} \cdot\mathbf{D}_\mathrm{xp}^T
\end{equation}
where $\mathbf{\Sigma}_\mathrm{cc}$ is the coefficient covariance matrix. Because the grid has more pixels than underlying BP/RP coefficients, $\mathbf{C}_{f}$ is rank-deficient and non-invertible. Consequently, regression based on $\chi^2$ cannot be evaluated on sampled spectra and must be conducted in the coefficient space. While the diagonal of $\mathbf{C}_{f}$ provides the absolute uncertainties $\sigma_\mathrm{BP}(\lambda)$ and $\sigma_\mathrm{RP}(\lambda)$, using these in a diagonal-only $\chi^2$ neglects inter-pixel noise correlations and produces systematically incorrect inferences. 

To bind the two spectra together, a linear transition weighting scheme is applied in the overlapping wavelength region $[\lambda_{o\_lo}, \lambda_{o\_hi}]$. Within this overlap zone, the BP weight decreases linearly from 1 to 0, while the RP weight increases proportionally to ensure that their sum is unity. The final continuous SED and its associated formal errors are computed as a weighted average of the two partial components based on these transition weights. This continuous blending ensures that the final reconstructed SED transitions smoothly between the independent instrument models without introducing flux discontinuities or artificial variance spikes at the instrument boundaries.

%
%

 \begin{figure}[!t]
    \centerline{
    \includegraphics[width=(\textwidth)/2]{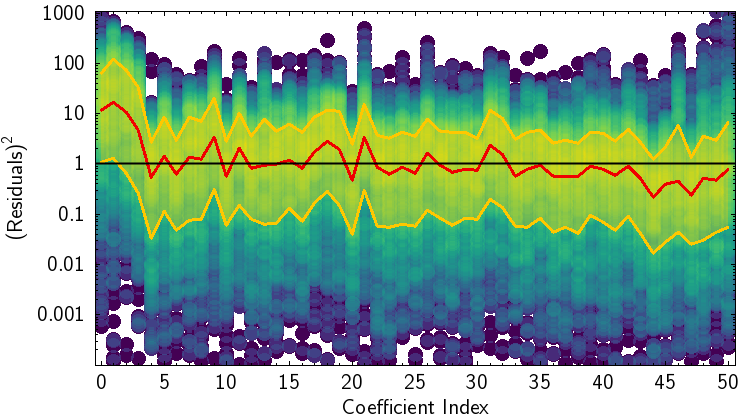}}
    \centerline{
    \includegraphics[width=(\textwidth)/2]{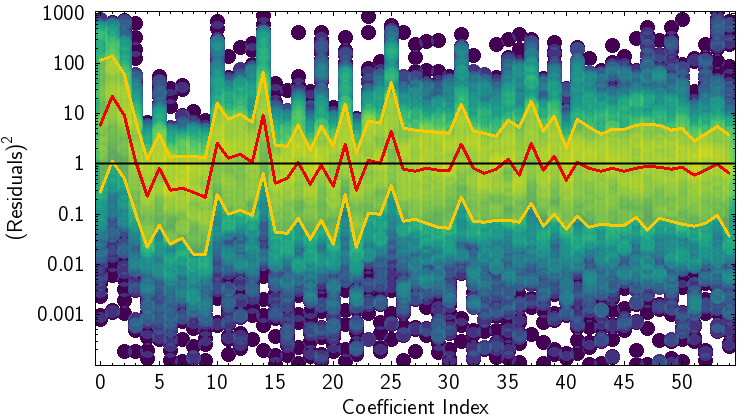}}
\caption{Squared weighted residuals per spectral coefficient for the calibration sources in \gdr{4}. The top and bottom panels show the BP and RP coefficients, respectively. The horizontal axis corresponds to the coefficient index. The colour maps the density of the points, the red line indicates the median value, and the orange lines mark the 16th and 84th percentiles. A horizontal black line at 1 is shown for reference.}
    \label{fig:CoefsResiduals}
\end{figure}

\section{Results} \label{sec:results}
\figref{CoefsResiduals} shows the individual mean squared weighted residuals for each spectral coefficient obtained from the external calibration process. The models were optimised using a combination of flux standard stars (SPSS, CALSPEC, and PVL) and sources exhibiting strong emission lines (QSOs and planetary nebulae), totaling approximately 330 calibrators for BP and 280 calibrators for RP. 

Overall, the calibration yields stable results, with the median residuals anchoring close to the expected value of unity for the majority of the coefficients. However, the first three to four coefficients exhibit systematically larger absolute residuals, with median values around 10. To understand this behaviour, it is helpful to recall the nature of the continuous basis set. 

Although internally calibrated mean spectra are fundamentally modelled using local B-splines \citep{DR4-DPACP-282}, the actual basis set distributed to users was optimised using principal component analysis. This process rotates the native B-splines into an orthogonal parameter space ordered by variance contribution. Consequently, the first few components capture the low-frequency broadband shape, while the higher-order components trace fine spectral details. Because low-order coefficients dominate the total signal and define the overall flux scale, they are naturally more sensitive to small inaccuracies in the absolute flux scale, instrumental response, and intrinsic sample diversity. 

\begin{figure}[]
    \centerline{
    \includegraphics[width=(\textwidth)/2]{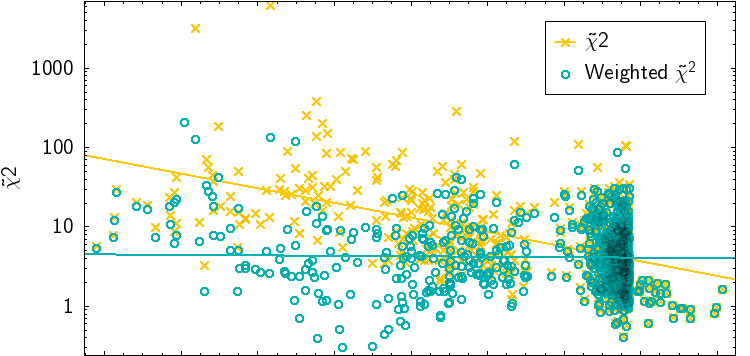}}
    \centerline{
    \includegraphics[width=(\textwidth)/2]{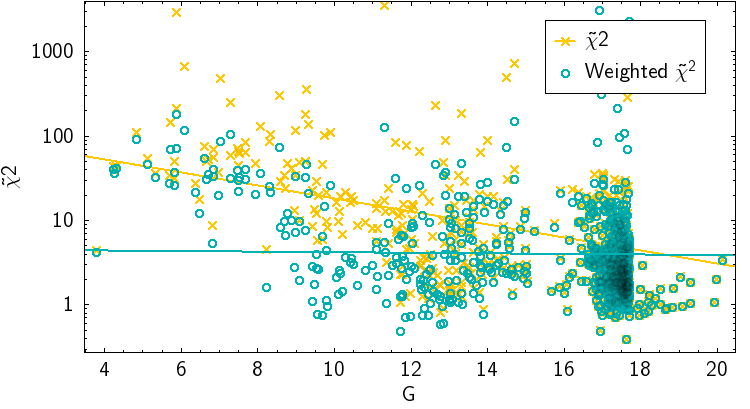}}
\caption{Reduced $\chi^2$ per source as a function of $G$ magnitude for BP (\emph{top}) and RP (\emph{bottom}). Orange crosses show the unweighted $\chi^2$, while cyan open circles indicate the weighted $\chi^2$ after applying the smooth-knee weighting scheme. The orange and cyan lines represent linear fits to the data with $G>11$. The plot includes both calibration and validation sources.}
    \label{fig:GlobalChi2}
\end{figure}

\figref{GlobalChi2} shows the reduced $\chi^2$ per source as a function of $G$ magnitude. As noted previously, external calibration was performed using only sources with $G>11$. The unweighted $\chi^2$ values (orange crosses) reveal that while faint sources are dominated by photon noise, the $\chi^2$ for brighter sources increases linearly with magnitude, indicating the growing dominance of systematic errors. 

To balance the statistical leverage between bright and faint sources in the global optimisation, a "smooth knee" weighting scheme was introduced. The weight for each source is:
\begin{equation}
    W_{\textrm{sys},j} = \frac{\sigma_{\textrm{Poisson}, j}^2}{\sigma_{\textrm{Poisson}, j}^2 + \sigma_{\textrm{sys}, j}^2}
\end{equation}
where the systematic variance is $\sigma^2_{\textrm{sys}, j} = \gamma \cdot F_j$, with $\gamma \approx 0.05$ for BP and $\gamma \approx 0.04$ for RP. For bright observations where electronic gating is active, the systematic variance is capped at the flux level where gating triggers ($G \approx 10$). 

After applying this weighting, the mean $\chi^2$ line for sources with $G>11$ becomes nearly flat (cyan line), with values between 4 and 5. In the BP photometer, the weighted $\chi^2$ for bright sources aligns well with fainter sources, showing only a slight increase at the bright end due to possible saturation effects. In RP, sources brighter than $G \approx 8$ show systematically higher $\chi^2$ values. To understand this bright-source residual excess and the fundamental limitations of the baseline model, these global metrics must be decomposed into their physical spatial components, as discussed in the following section.

\subsection{Spatial diagnostics and model fidelity}
\label{sec:spatial_diagnostics}

While the global weighted $\chi^2$ summarises model performance, evaluating errors solely in coefficient space obscures where and why model discrepancies occur on the detector. To isolate modelling limitations from instrument systematics, we project the residuals back onto the physical AL pixel grid and normalise them by their covariance matrices (whitening). Whitening transforms raw residuals into uncorrelated, standardised noise units ($r/\sigma$), allowing for direct comparison across different fluxes and focal plane locations.

The magnitude of the error in the baseline model, quantified by the reduced $\chi^2$ plateau for standard calibrators ($G > 11$), dictates the expected scatter of these whitened residuals. For an ideal model with Gaussian noise, standardised residuals have a standard deviation of $\sigma=1$, and the central 16th–84th percentile range ($P_{84} - P_{16}$) spans 2 units. Because our baseline model reaches an asymptotic limit of $\chi^2 \approx 4.5$ ($\sigma = \sqrt{4.5} \approx 2.1$), the theoretical baseline scatter envelope across the focal plane should span roughly 4.2 standardised noise units.

Projecting these errors into the spatial domain exposes how this variance is distributed. As shown below, while the spatial median of the empirical residual envelopes aligns with this theoretical baseline of 4.2 units, the spatial distribution reveals instrument-specific variations across the focal plane.

\subsubsection{Computation of whitened spatial residuals}
For a given source $i$, the raw residual vector in coefficient space is the difference between the observed coefficients and the model expectation: $\Delta\mathbf{c}_i = \mathbf{c}_{\textrm{obs}, i} - \mathbf{c}_{\textrm{pred}, i}$. This vector is projected into the AL pixel space using the instrument design matrix $\mathbf{D}$, yielding the physical raw spatial residual: $\Delta\mathbf{f}_i = \mathbf{D} \Delta\mathbf{c}_i$.

To scale these errors, we evaluate the theoretical variance of each spatial pixel. Given the observation covariance matrix $\mathbf{\Sigma}_{\textrm{cc}, i}$ provided by the internal calibration pipeline, the expected sample-space covariance is defined as $\mathbf{\Sigma}_{u,i} = \mathbf{D} \mathbf{\Sigma}_{\textrm{cc},i} \mathbf{D}^T$. The theoretical standard deviation of the $j$-th pixel is the square root of the main diagonal: $\sigma_{u, i, j} = \sqrt{(\mathbf{\Sigma}_{u,i})_{j,j}}$.

The whitened spatial residual for source $i$ at pixel $j$ is thus:
\begin{equation}
    r_{i,j} = \frac{\Delta f_{i,j}}{\sigma_{u, i, j}}
\end{equation}
By transforming the errors into a uniform $\sigma$-space, a $2\sigma$ deviation at the peak of the response curve carries the same diagnostic weight as a $2\sigma$ deviation in the low-flux wings.

\subsubsection{The dynamic lag-$k$ autocorrelation index ($\rho$)}
\label{sec:dynamic_lag}

To quantify whether the parametric model possesses sufficient degrees of freedom to capture the physics of the optical instrument, we compute the autocorrelation of the whitened residuals. Because Gaia XP spectra are reconstructed from a truncated set of continuous basis functions (51 or 55 coefficients projected onto $\sim$300 pixels), the data space is oversampled. A standard lag-1 autocorrelation would artificially approach $+1.0$ due to the intrinsic smoothness of the bases.

A naive approach to bypass this artificial correlation is to adopt a static lag step based on the average oversampling factor (e.g., $N_\textrm{pixels} / N_\textrm{coeffs} \approx 6$). However, this assumes uniform physical resolution across the sample space. In reality, the effective resolving power varies across the focal plane due to non-linear prism dispersion, the changing LSF profile, and the variable knot density of the B-spline bases.\footnote{Mean spectra in \gdr{4} are modelled as a linear combination of cubic B-splines \citep{DR4-DPACP-282}.}

To decouple the residuals, we define a dynamically scaled lag profile, $k_j$. At each pseudo-wavelength pixel $j$, the correlation step $k_j$ is derived empirically by injecting a narrow synthetic Gaussian line into the pipeline and measuring the Full Width at Half Maximum (FWHM) of the resulting impulse response. This data-driven scale captures both the true optical blurring and the intrinsic interpolation broadening enforced by the model. The dynamic lag-$k$ autocorrelation index ($\rho$) is computed as:
\begin{equation}
  \rho = \frac{\sum_{j} (r_j - \bar{r})(r_{j-k_j} - \bar{r})}{\sum_{j=1}^{N_\textrm{pixels}} (r_j - \bar{r})^2}
\end{equation}
where the summation in the numerator is evaluated over valid indices satisfying $j - k_j \ge 1$.

This refined metric isolates physical modelling failures from baseline mathematical smoothing. If $\rho \approx 0$, the remaining residuals are statistically independent white noise across the true resolution elements, indicating an optimised fit. If $\rho$ approaches $+1.0$, the model is underfitting, leaving structured residuals that span multiple independent physical pixels.

\begin{figure}[]
    \centerline{
    \includegraphics[width=(\textwidth)/2]{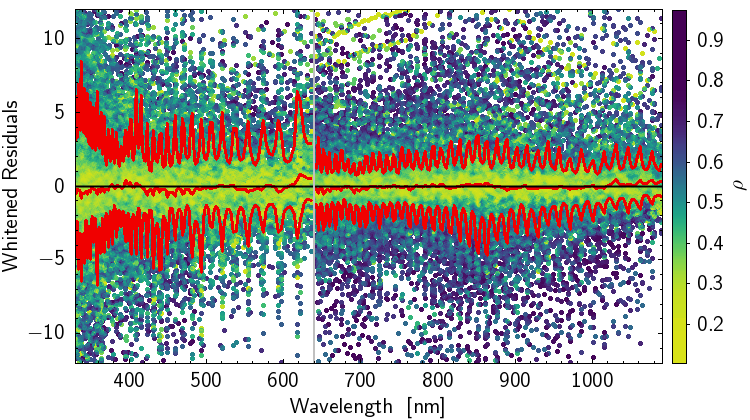}}
\caption{Whitened spatial residuals of the Gaia XP spectra for a selected set of standard calibrators with magnitude $G > 11$. The y-axis displays the standardised error ($\sigma$) evaluated in the AL pixel space. The data are separated into the Blue Photometer (BP, $\lambda < 640$ nm) and Red Photometer (RP, $\lambda > 640$ nm) regimes, demarcated by the vertical gray line. The colormap indicates the lag-$k$ residual autocorrelation ($\rho$) for each source. The solid red curves trace the 16th, 50th, and 84th percentiles of the residual distribution. The periodic vertical banding is a mathematical consequence of the variance modulation induced by the knots of the underlying spectral basis functions.}
    \label{fig:spatial_residuals}
\end{figure}

\subsubsection{Diagnostic results: banding and instrument regimes}
\label{sec:diagnostic_results}

Figure~\ref{fig:spatial_residuals} presents the whitened spatial residuals evaluated within the internal sample space for a subset of standards ($G > 12$) across both photometers. Applying the dynamic lag profile established in \secref{dynamic_lag}, we identify two primary features: vertical banding and the segregation of data into instrument regimes.

First, the residual scatter exhibits vertical banding that correlates directly with the underlying B-spline basis configuration. The precise coordinates of the spline knots \citep{DR4-DPACP-282} correspond to localised minima in the whitened residual scatter. At these coordinates, the cubic spline basis possesses maximum localised control, allowing the optimiser to tie the instrument model to the calibrator data. Conversely, vertical bands of elevated variance are confined to the internodal regions. In these intervals, if the true physical spectrum exhibits high-frequency structures that deviate from a pure cubic form, the spline basis lacks the localised degrees of freedom to track them. This forces an interpolation error, causing the residuals to physically bulge between the knots and producing the vertical striping observed across both photometers.

Beyond vertical banding, diagnostics highlight a divergence driven by instrument-specific physics. For the majority of well-behaved sources, the fidelity of the modelling is homogeneous across both channels, with median autocorrelation values converging near $\rho \approx 0.42 - 0.46$. However, examining the outlier sources reveals a clear bifurcation. The Blue Photometer exhibits a wider $1\sigma$ scatter envelope driven by interpolation bulging, yet its outlier sources generally maintain moderate autocorrelation values. In contrast, the Red Photometer is characterised by a tighter overall amplitude envelope but exhibits a population of outlier sources strongly skewed toward higher autocorrelation values (reaching $\rho > 0.7$). 

This elevated spatial autocorrelation in RP outliers is due to fundamental limitations in LSF basis functions \citep{LL:PMN-012}. Because the RP basis lacks high-frequency flexibility, it cannot fully capture sharp near-infrared absorption features or the charge-diffusion halo of the thicker RP CCD \citep{DR1-DPACP-18, DR1-DPACP-20}. Furthermore, because the training point spread functions relied on simplified wavefront error maps, the basis set is optimised for broad aberrations. At longer wavelengths where diffraction features scale as $\lambda/D$, bases lack the degrees of freedom required to model high-order sidelobes, forcing the optimiser to smooth over physical structure and leaving systematic residual correlation.

\subsection{Residual diagnostics in absolute SED space and effective spectral resolution}
\label{subsec:sed_space_diagnostics}

To evaluate the calibration performance from an astrophysical perspective, we analysed the residuals directly within the absolute SED space. This differs from the internal sample space discussed previously. The absolute SED space represents the data after applying the inverse basis transformation matrix $\mathbf{H}$ (Section~\ref{sec:basisInversion}), which maps the internal instrumental fluxes to externally calibrated SEDs in absolute physical units.

Using $\mathbf{H}$, the observed, predicted and residual fluxes are projected as:
\begin{equation}
    f_{\text{obs}}(\lambda) = \mathbf{H}\cdot c_{\text{obs}}, \quad f_{\text{pred}}(\lambda) = \mathbf{H}\cdot c_{\text{pred}}, \quad f_{\text{diff}}(\lambda) = \mathbf{H}\cdot c_{\text{diff}}
\end{equation}
where $c$ represents the respective coefficient vectors in the native instrument basis. 

\begin{figure}[]
    \centerline{
    \includegraphics[width=(\textwidth)/2]{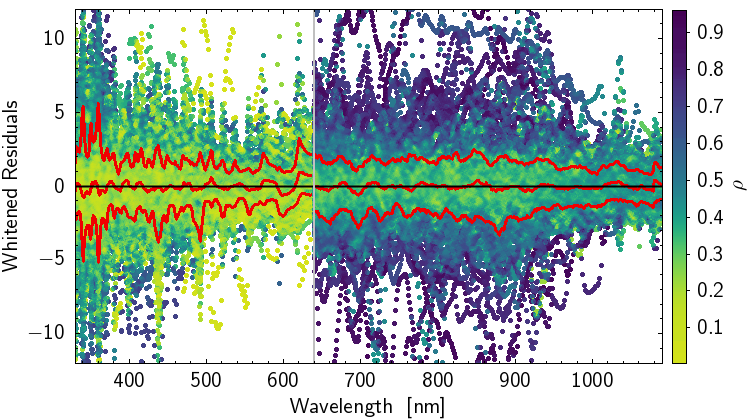}}
    \caption{Whitened residuals of the mean spectra projected into the absolute SED space as a function of physical wavelength ($\lambda$). A vertical gray line at $\lambda = 640$ nm separates the BP (left) and RP (right) data. The red solid lines represent the 16th, 50th, and 84th percentiles of the residual distribution. The projection suppresses the internal spline-knot vertical banding. Evaluated using the dynamically projected spectral resolution, the BP residuals approach statistical independence ($\tilde{\rho} \approx 0.29$), while the RP domain remains structurally stiffer ($\tilde{\rho} \approx 0.40$) with a heavier tail of correlated outliers.}
    \label{fig:ExtWhitenedResiduals}
\end{figure}

Fig.~\ref{fig:ExtWhitenedResiduals} presents the whitened residuals in the SED space. Compared to sample-space diagnostics, projecting  data into absolute SEDs reduces the overall residual amplitude and eliminates the vertical banding associated with the spline knot positions. In the internal sample space, the spline functions are anchored to a fixed pseudo-wavelength grid, causing the interpolation variance to modulate periodically. The $\mathbf{H}$ matrix projection dynamically stretches and mixes these localised nodes across physical wavelengths, washing out the geometric footprint of the spline knots. Furthermore, because deriving $\mathbf{H}$ is an inverse problem requiring numerical regularisation to suppress high-frequency noise, the transformation acts as a low-pass filter that constrains the raw spatial scatter.

This projection fundamentally alters the covariance structure of the noise. To quantify this structure and evaluate spatial autocorrelation ($\rho$) for these SED-space residuals, we mapped the dynamic lag profile (Section~\ref{sec:dynamic_lag}) through the matrix $\mathbf{H}$. Applying this projected lag profile reveals a performance divergence between the two photometers, aligning with the instrumental segregation observed in the internally sampled spectra (Section~\ref{sec:diagnostic_results}). The BP residuals approach statistical independence ($\tilde{\rho} \approx 0.29$), indicating that the inverse transformation deconvolves the optical LSF without forcing excessive structural rigidity. Conversely, the RP domain exhibits a structurally stiffer response ($\tilde{\rho} \approx 0.40$) alongside a tail of highly correlated outlier sources. This is driven by the physical limitations of the RP focal plane, which is affected by severe near-infrared diffraction halos and complex electron diffusion. To suppress these instrumental artefacts, the RP inverse transformation matrix requires strict regularisation constraints, enforcing a mathematically smoother spectral reconstruction than in the BP domain.

\begin{figure}[t]
    \centering
    \includegraphics[width=\columnwidth]{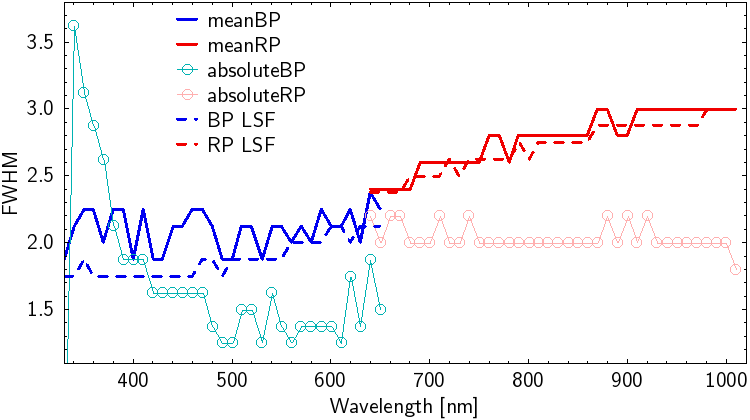}
    \caption{Effective spectral resolution (FWHM), expressed in native AL samples, as a function of physical wavelength for the BP and RP channels. The dashed lines represent the intrinsic optical LSF. The thick solid lines trace the resolution of the internal mean spectra, showing the mathematical broadening imposed by the truncated spline bases. The thin solid lines show the final effective resolution of the absolute SEDs after external calibration. At the extreme blue edge ($\lambda \lesssim 400$ nm), the absolute SED resolution is degraded compared to the optical LSF due to coarse internal spline knots and external regularisation.}
    \label{fig:EffectiveResolution}
\end{figure}

Beyond providing the lag profile for autocorrelation, measuring the FWHM of this projected impulse response provides a direct, data-driven measurement of the effective spectral resolution limits imposed by the calibration framework (\figref{EffectiveResolution}). To properly interpret \figref{EffectiveResolution}, one must distinguish between three distinct resolution curves. The intrinsic optical LSF (dashed lines) represents the physical blurring caused by the instrument optics. The internal mean spectra (thick solid lines) show the effective resolution after the raw data are mathematically modelled by the truncated spline bases. Finally, the absolute SEDs (thin solid lines) represent the final resolution after the inverse transformation matrix ($\mathbf{H}$) is applied.

Across most of the wavelength domain, the absolute SEDs exhibit an effective spectral resolution that is narrower than both the mean spectra and the intrinsic optical LSF. This improvement is a direct consequence of the basis inversion process; the pipeline effectively performs a regularised deconvolution of the instrumental smearing, recovering higher-frequency structural information, and enhancing the final resolving power.

However, a structural bottleneck emerges at the extreme blue edge of the BP channel ($\lambda \lesssim 400$ nm). Here, the absolute SED resolution degrades, exhibiting a FWHM wider than the intrinsic optical LSF. This artificial broadening is driven by a two-stage mathematical limitation. First, the underlying B-spline knot sequence \citep{DR4-DPACP-282} is locally too coarse to fully support the high optical resolving power of the prism in this regime. Second, because instrumental throughput drops at these short wavelengths, regularisation is necessary during the construction of $\mathbf{H}$ to suppress high-frequency noise amplification.\footnote{Alternatively, the BP/RP coefficients could be regularised during internal calibration \citep{DR4-DPACP-282}. However, this violates the Gaia philosophy of producing likelihoods that users can easily combine with other data (e.g., astrometry, RVS spectra). Any regularisation acts as a prior, turning the likelihood into a posterior.}

For future processing cycles, recovering this lost resolution by locally increasing the knot density at the blue edge is recommended. However, due to the lower signal-to-noise ratio caused by the drop in BP response below 400 nm, a compromise must always be struck between basis flexibility and noise suppression. Currently, the effective spectral resolution in the far-blue SEDs is not limited by the optical dispersion of the prism but by the internal basis configuration and the external regularisation filter.

As \secref{ValueAddedBases} discusses, the strict Gaia data processing schedule required freezing this hard quenching configuration (\secref{basisInversion}) for the official \gdr{4} downstream systems (e.g., synthetic photometry, \secref{synthetic_photometry}). However, a parallel, mathematically optimised inversion strategy developed subsequently is provided as a value-added product alongside this release to bypass these artificial broadening effects.

\section{Validation and improvements over \gdr{3}} \label{sec:validation}

A primary objective of the \gdr{4} external calibration is to mitigate known systematic effects that limited the spectrophotometric accuracy of the previous data release. In \gdr{3}, the mean spectra exhibited structured discrepancies, particularly in the tails, as well as colour- and magnitude-dependent biases at specific wavelengths \citep{EDR3-DPACP-120}. 

Evaluating the new \gdr{4} instrument models across $G=12$ isolates ungated, deep-integration observations from the regime dominated by Time Delayed Integration (TDI) gating and non-linear saturation. Because \gaia dynamically activates the TDI gates to prevent pixel saturation, gating alters electron collection physics and modifies effective exposure times. This makes the calibration of bright sources ($G < 12$) more complex than full-integration faint sources ($G > 12$). Adopting this threshold isolates the distinct systematic error budgets of the two regimes.

\subsection{The faint regime (G > 12): ungated spectra}\label{sec:faint}

\begin{figure}[]
    \centerline{
    \includegraphics[width=(\textwidth)/2]{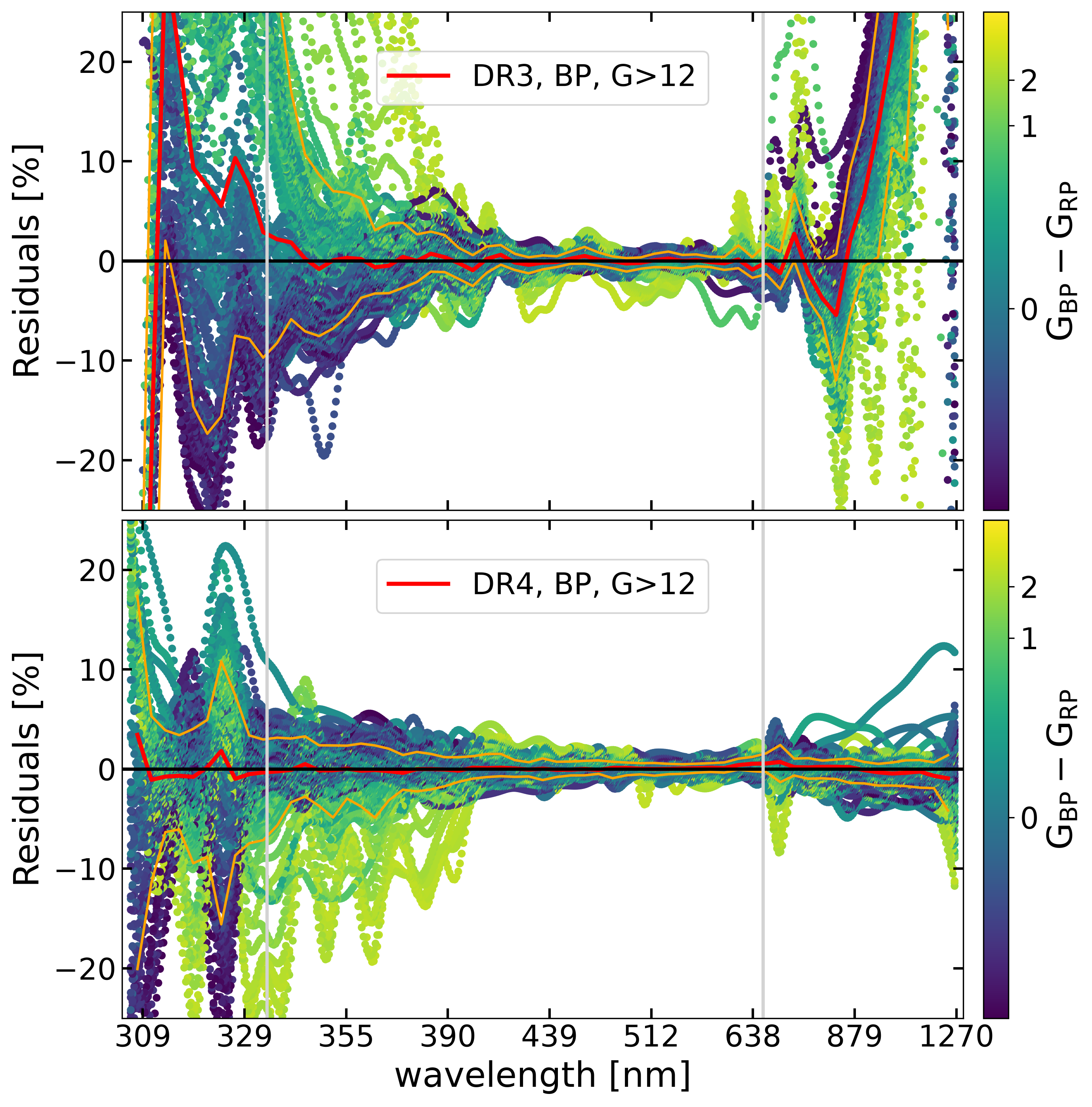}}
\caption{Improvement in SPSS residuals in flux density for BP mean spectra from \gdr{3} (\emph{top}) to \gdr{4} (\emph{bottom}) for faint, ungated sources ($G > 12$). The residuals are expressed as the percentage difference between the observed and predicted mean fluxes. The red line shows the median residual, while the orange lines indicate the 16th and 84th percentiles. The two vertical gray lines roughly define the wavelength range where the instrument response is different from zero. 
The colour of the points encodes the source \bprp colour. The reduction in both the amplitude and systematic patterns of the residuals demonstrates the model improvement achieved in \gdr{4}.}
    \label{fig:BpResid}
\end{figure}

\begin{figure}[]
    \centerline{
    \includegraphics[width=(\textwidth)/2]{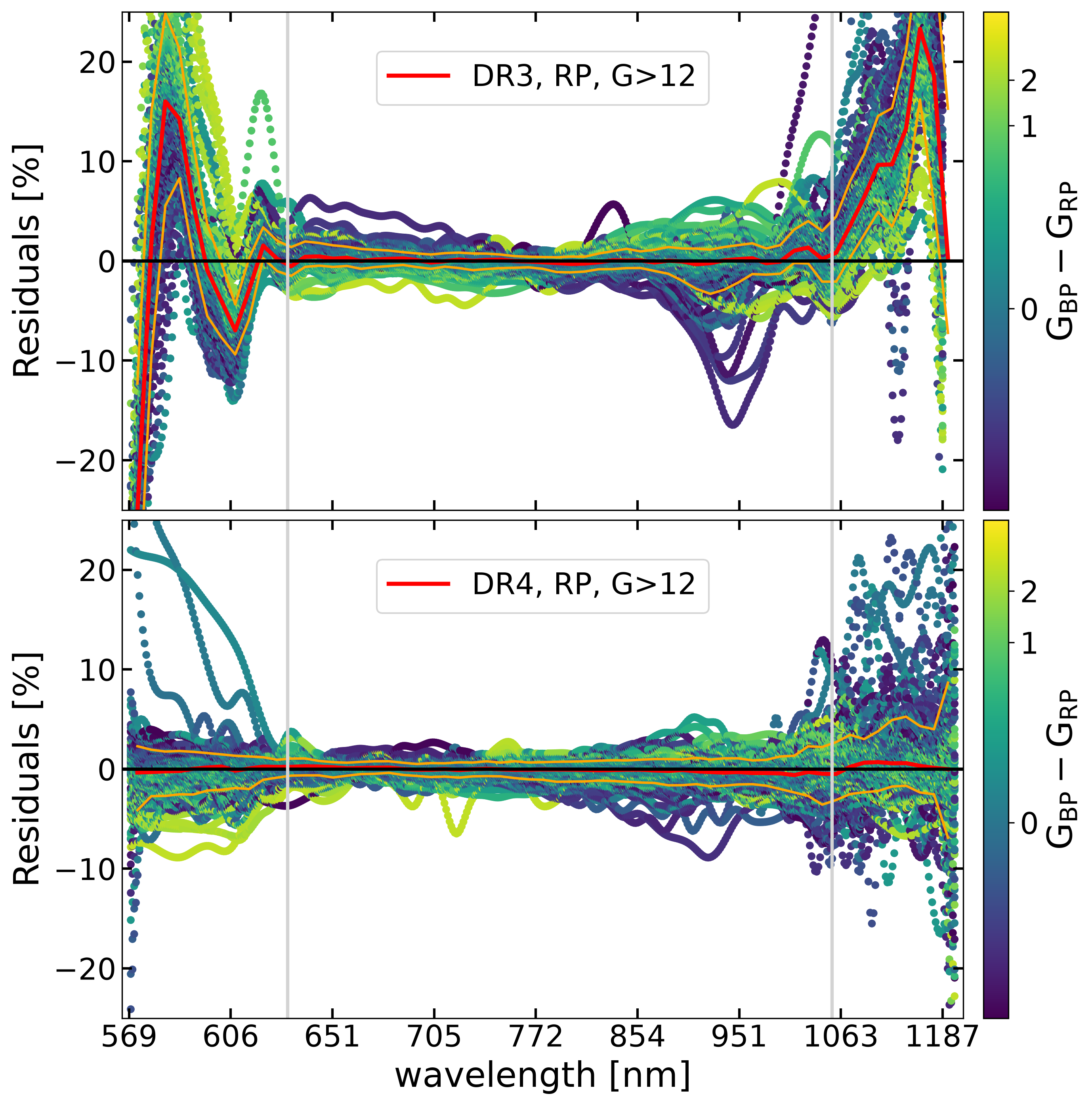}}
\caption{Same as \figref{BpResid}, but for RP mean spectra.}
    \label{fig:RpResid}
\end{figure}

Figures \ref{fig:BpResid} and \ref{fig:RpResid} illustrate the improvement in the reproduction of the mean BP and RP spectra for the faint SPSS sample between \gdr{3} and \gdr{4}. 
The upper and lower panels show the residuals for \gdr{3} and \gdr{4} respectively, expressed as the percentage difference between the observed and predicted mean flux densities. 
To facilitate interpretation, the x-axis is scaled linearly in pseudo-wavelength but annotated with the corresponding physical wavelength.

An improvement is visible across the entire pseudo-wavelength range. In particular, the new LSF model adopted in \gdr{4} reduces systematic residuals in the spectral tails. \gdr{3} poorly reproduced these regions, which exhibited structured deviations. The inclusion of the diffuse component mitigates these previously unmodeled systematics, yielding smaller and more randomly distributed residuals. 
Moreover, the \gdr{4} calibration reduces the colour-dependent trends seen in \gdr{3}. This indicates better consistency between the instrumental parametric model and the observed data across various spectral types. 

However, inspection of the blue edge of the \gdr{4} BP residuals ($\lambda \lesssim 400$ nm) reveals a localised increase in residual scatter and a persistent structural colour term. This effect may arise from uncorrected residual variations between the two fields of view (FoV) within the internal calibration domain. These field-dependent optical systematics, which affect the lowest-flux blue pixels, were not fully corrected during the \gdr{4} internal processing cycle. Physical modelling of these short-wavelength FoV disparities is slated for the \gdr{5} processing pipeline. Residual colour dependencies visible in the tails are not significant because the extremely low local signal amplifies the vertical scale there.

Overall, despite the localised blue-edge feature, this comparison highlights the improvement achieved in the \gdr{4} modelling of the instrumental response, resulting in a reliable baseline representation of the ungated mean spectra.

\subsection{The Bright Regime (G < 12): Gated Spectra and Colour Systematics}
\begin{figure}[]
    \centerline{
    \includegraphics[width=(\textwidth)/2]{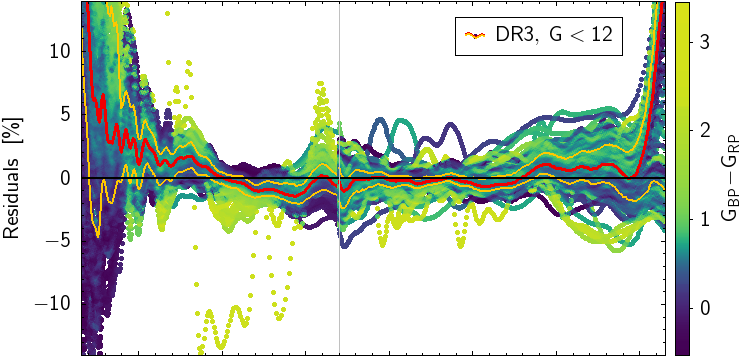}}
    \centerline{
    \includegraphics[width=(\textwidth)/2]{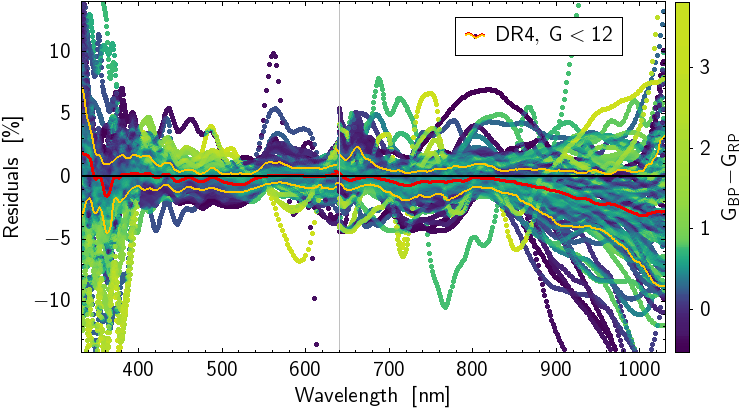}}
\caption{Comparison of residuals for bright stars ($G < 12$) between \gdr{3} (\emph{top}) and \gdr{4} (\emph{bottom}). Residuals are computed as the percentage difference between observed and predicted mean fluxes for both BP and RP spectra. BP and RP data are shown together as a function of wavelength, separated by a vertical gray line at 640 nm. The sample combines SPSS, CALSPEC, and PVL sources. The colour of the points encodes the source \bprp colour. The red line represents the median residual, while the orange lines indicate the 16th and 84th percentiles.}
    \label{fig:ResidBright}
\end{figure}

Figure \ref{fig:ResidBright} compares the residuals of the mean spectra for bright stars ($G < 12$) between \gdr{3} and \gdr{4}. The residuals are shown contiguously for both BP and RP as a function of wavelength, separated by a vertical gray line at 640 nm. 

In \gdr{3}, the BP spectra of bright stars exhibited colour-dependent systematics at short wavelengths ($\lambda < 450$ nm). Median residuals reached $5-10\%$ and demonstrated a dependence on the \bprp colour \citep{EDR3-DPACP-120}. In \gdr{4}, these systematics have been largely eliminated. The residuals are now flat across the majority of the BP range. Some colour systematic trends are still visible, including a minor negative trend that increases for the reddest sources at the extreme blue edge ($\lambda \lesssim 380$ nm).

In contrast, the RP spectra exhibit a more complex behaviour in the bright regime. While the overall residual amplitude remains small, \gdr{4} displays an increase in systematic features at long wavelengths ($\lambda > 850$ nm) compared to \gdr{3}. These new systematics do not appear to correlate with the intrinsic source colour. Instead, as explored in the following section, they depend on the source brightness and the specific gating configurations triggered in this regime.


\subsection{Magnitude-Dependent Systematics and Residual Gate Effects}
\label{sec:bpDip}

\begin{figure}[]
    \centering
    \includegraphics[width=\columnwidth]{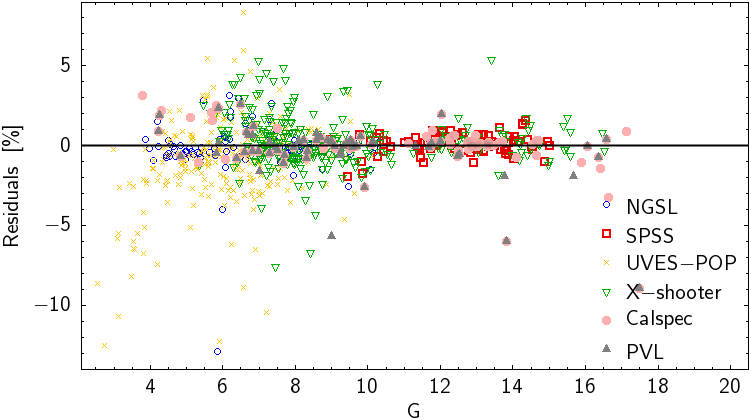}
    \caption{Residuals of the BP mean flux at 580 nm as a function of $G$ magnitude for \gdr{4}. Different symbols indicate sources from various external calibration and validation catalogues. The flat distribution demonstrates the removal of the magnitude-dependent bias that afflicted bright sources ($G < 10$) in \gdr{3}.}
    \label{fig:lambda580}
\end{figure}

To further disentangle the behaviour of the bright sources, Figure \ref{fig:lambda580} shows the residuals of the BP mean flux measured at 580 nm as a function of $G$ magnitude. In \gdr{3}, a magnitude-dependent effect affected the BP spectra between 560 and 600 nm, causing sources brighter than $G \approx 10$ to exhibit a lower flux than predicted \citep[see Fig.~26 from][]{EDR3-DPACP-120}. 

This systematic bias has been resolved in \gdr{4}. The residuals at 580 nm are now consistent with zero across the magnitude baseline, with the exception of ultra-bright sources at $G \lesssim 5$, where uncorrectable CCD saturation effects dominate. 

\begin{figure}[]
    \centering
    \includegraphics[width=\columnwidth]{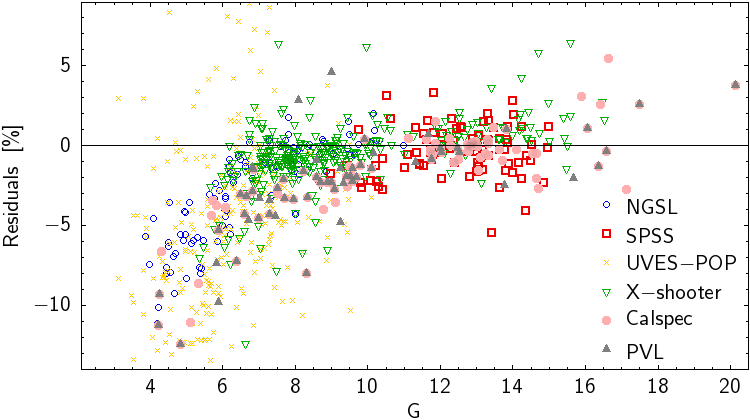}
    \caption{Residuals of the RP mean flux at 950 nm as a function of $G$ magnitude in \gdr{4}. A clear magnitude-dependent trend is visible for heavily gated observations at $G \lesssim 8$, where the observed fluxes are lower than predicted by up to $\sim 10\%$. Different symbols correspond to various calibration and validation catalogues.}
    \label{fig:lambda950}
\end{figure}

However, limits to the gated calibrations remain at the red end of the spectrum. Figure \ref{fig:lambda950} presents the residuals of the mean flux at 950 nm as a function of magnitude $G$. Although the residuals remain stable near zero for ungated and lightly gated sources, a systematic trend emerges for the brightest, heavily gated observations at $G \lesssim 8$. In this regime, the observed fluxes drop below the model predictions, resulting in deviations of up to $5-10\%$. 

This behaviour corroborates the spatial residuals observed in the far-red pseudo-wavelengths of Figure \ref{fig:ResidBright}. The origin of this discrepancy lies within the internal calibration process: the mean spectra derived for the shortest gate configurations did not fully converge to the same absolute reference system as the deeper, ungated data. Consequently, inconsistencies remain in the photometric zero-points for these brightest gated sources, manifesting at the red edge of the RP spectra. Addressing this magnitude-dependent gating effect at long wavelengths remains an objective for future data releases.

\subsection{Externally calibrated spectra in the absolute SED space}

Mapping \gdr{4} internal coefficients into externally calibrated absolute SEDs depends on the numerical stability of the inverse basis regularisation. In large-scale survey pipelines, downstream dependencies require freesing operational configurations early. The Hard Quenching regularisation (Section~\ref{sec:basisInversion}) was locked early to feed downstream systems, including synthetic photometry. However, post-processing analysis revealed that dropping singular values globally suppresses noise at the cost of artificial spectral broadening (Fig.~\ref{fig:EffectiveResolution}) and edge-ringing artefacts.

\subsubsection{Value-added inverse bases: enhanced resolution via hybrid regularisation}
\label{sec:ValueAddedBases}

To deliver SEDs with improved calibration, we derived an alternative inversion methodology. This framework replaces Hard Quenching with a hybrid Tikhonov regularisation, supplemented by dynamic Savitzky-Golay spatial filtering to suppress far-red numerical ringing without compromising spectral resolution (Appendix~\ref{sec:appendix_tikhonov}).
\begin{figure}[t]
    \centering
    \includegraphics[width=\columnwidth]{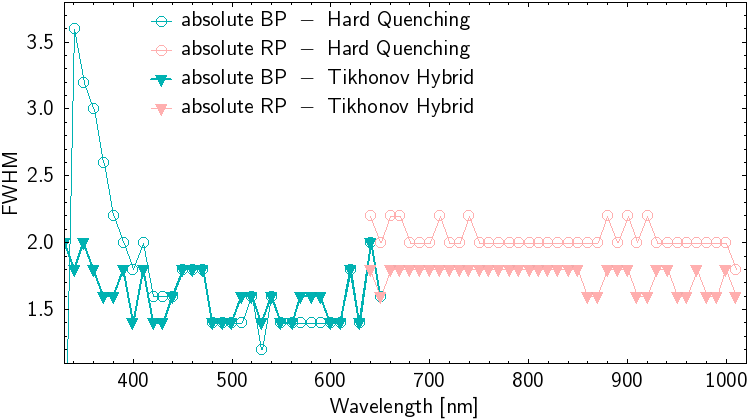}
    \caption{Gain in effective spectral resolution across the BP and RP wavelength domains. Open circles show the nominal FWHM from the pipeline Hard Quenching inversion; filled triangles show the resolution achieved using the hybrid Tikhonov regularization. The improvement occurs primarily at the blue edge of the BP channel.}
    \label{fig:resolutionGain}
\end{figure}
By avoiding sharp truncation in the singular value space, this alternative inversion preserves high-frequency spectral features. As Figure~\ref{fig:resolutionGain} demonstrates, this configuration yields a gain in effective resolution across both instruments, particularly at the blue edge of the BP channel.
\begin{figure}[ht!]
    \centerline{
    \includegraphics[width=(\textwidth)/2]{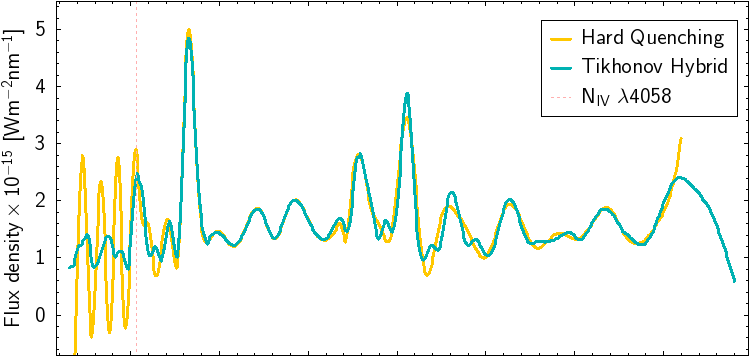}}
    \centerline{
    \includegraphics[width=(\textwidth)/2]{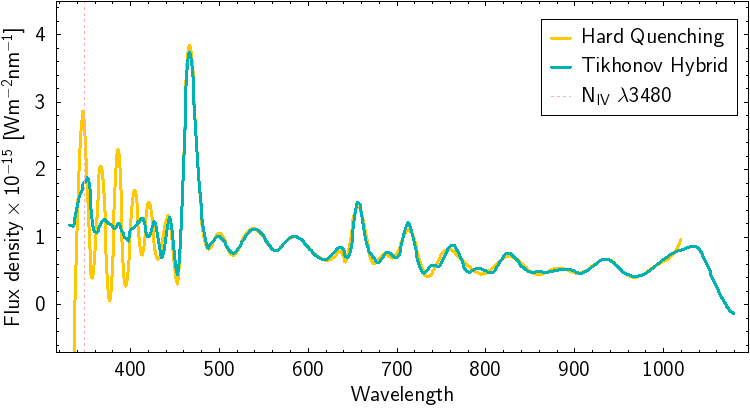}}
    \caption{Comparison of reconstructed absolute SEDs for two nitrogen-sequence (WN) Wolf-Rayet stars: WN6b source \texttt{Gaia\,DR4\,5934037012236694272} (top) and WN4b source \texttt{Gaia\,DR4\,3032940844556081408} (bottom). Orange curves represent SEDs evaluated using the pipeline \gdr{4} Hard Quenching inverse bases, which exhibit numerical ringing artifacts on the blue edge. Cyan curves show SEDs recovered using the hybrid Tikhonov regularization. Vertical dashed lines mark diagnostic N~IV emission lines (N~IV $\lambda4058$, top; N~IV $\lambda3480$, bottom). The hybrid regularization preserves these narrow emission features.}
    \label{fig:WR_comparison}
\end{figure}
The practical impact appears clearly in objects with narrow spectral features. 
Figure~\ref{fig:WR_comparison} shows the SED reconstruction for two nitrogen-sequence (WN) Wolf-Rayet stars. For the WN6b star 
\texttt{Gaia\,DR4\,5934037012236694272}, the N~IV $\lambda4058$ emission line (possibly blended with the $\lambda4100$ complex; 
\citealt{2023MNRAS.521..585C}) is recovered. For the WN4b star 
\texttt{Gaia\,DR4\,3032940844556081408}, the ionised N~IV $\lambda3480$ line is resolved. 
Under the pipeline Hard Quenching regularisation, noise artefacts hide both diagnostic lines; under the hybrid Tikhonov architecture, the lines remain detectable.
While the Wolf-Rayet examples demonstrate the preservation of narrow spectral features, validating the external calibration requires evaluating global photometric stability. We re-evaluated the whitened residuals of the standard calibrator sample (SPSS and CALSPEC) using the hybrid Tikhonov inverse bases. Figure~\ref{fig:TikhonovResiduals} shows the resulting residual distributions and associated autocorrelation indices ($\rho$).

\begin{figure}[]
    \centerline{
     \includegraphics[width=(\textwidth)/2]{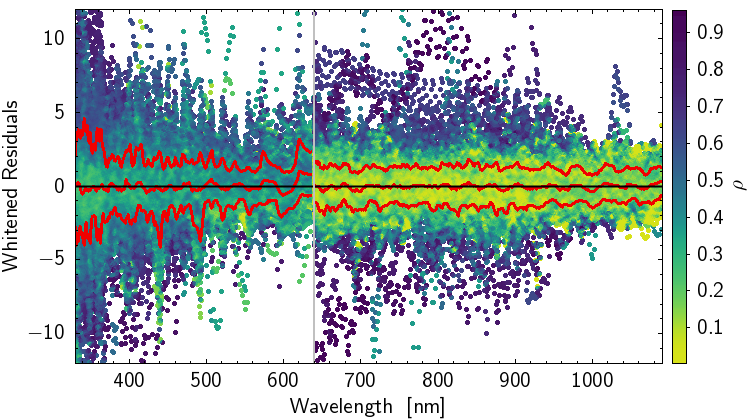}}
    \caption{Whitened residuals of the mean spectra projected into the Absolute SED Space as a function of physical wavelength ($\lambda$). A vertical gray line at $\lambda = 640$ nm separates the BP (left) and RP (right) data. The red solid lines represent the 16th, 50th and 84th percentiles of the residual distribution. The projection successfully suppresses the internal spline-knot vertical banding. Evaluated using the dynamically projected spectral resolution, the BP residuals approach statistical independence ($\tilde{\rho} \approx 0.29$), while the RP domain remains structurally stiffer ($\tilde{\rho} \approx 0.40$) with a heavier tail of correlated outliers.}
    \label{fig:TikhonovResiduals}
\end{figure}

A comparison against the Hard Quenching residuals illustrates the bias-variance tradeoff across the two channels:

\begin{itemize}
    \item \textbf{RP Channel:} In pipeline processing, singular value truncation leaves the red tail of the RP instrument unconstrained, causing low-frequency numerical ringing. Hybrid Tikhonov regularisation suppresses these unconstrained modes and allows input variance to propagate into the output covariance matrix, returning far-red residuals to uncorrelated noise and reducing the autocorrelation index ($\rho$) from 0.42 to 0.18 (Appendix~\ref{sec:appendix_tikhonov}).
    
    \item \textbf{BP Channel:} The BP channel features a higher signal-to-noise ratio and sharper spectral lines. Here, the Tikhonov estimator reduces global noise variance by introducing continuous mathematical smoothing. Because this smoothing applies across adjacent pixels, the residuals become slightly correlated, increasing the autocorrelation index from $\rho = 0.25$ to $\rho = 0.39$.
\end{itemize}

This shift from collapsing unconstrained variance in RP to bounding variance in BP through controlled smoothing is expected for a Tikhonov estimator. It shows that the alternative bases improve photometric stability across the \gdr{4} standard star sample.

The advantage of these alternative inverse bases appears when  synthetic photometry is derived (\secref{synthetic_photometry}). Calculating filter passbands involves integrating the product of the inverse bases and the filter transmission profile. For broad-band photometry, the differences between the baseline and alternative bases are minor because broad integration windows average out high-frequency oscillations. For narrow-band photometry, noise suppression becomes more important. For example, testing with the narrow Pristine CaHK passband (FWHM $\sim 10$~nm; \citealt{DR4-DPACP-286}) shows that alternative inverse bases reduce residual magnitude scatter from $\sigma = 0.043$ to $\sigma = 0.028$~mag.

Because these bases provide an accurate representation of the optical spectrum, researchers are encouraged to use this additional  dataset for direct SED analysis. Both the pipeline Hard Quenching bases and the hybrid Tikhonov bases are available within the \gaiaxpy\ package (\secref{gxpy}). All subsequent discussions in this paper regarding externally calibrated SEDs use this alternative formulation.

\subsubsection{Absolute SED Improvements over \gdr{3}}

To quantify the absolute performance gain of the \gdr{4} external calibration over the previous release, we compared the residuals of the standard calibrator sample against those published in \gdr{3}. Although \gdr{3} provided covariance matrices of the mean spectra, data model and software architecture evolution makes it difficult to inject legacy \gdr{3} data into the \gdr{4} pipeline to compute homogeneous whitened residuals. Therefore, we use unweighted percentage residuals for this comparative diagnostic: $r_{\%} = 100(f_{\text{obs}} - f_{\text{exp}}) / f_{\text{exp}}$. While unweighted residuals inflate variance at the extreme red edge of the RP domain where instrumental throughput and expected flux approach zero, they provide an effective baseline for comparing continuum stability between the two releases. 

\begin{figure}[t!]
    \centerline{
    \includegraphics[width=(\textwidth)/2]{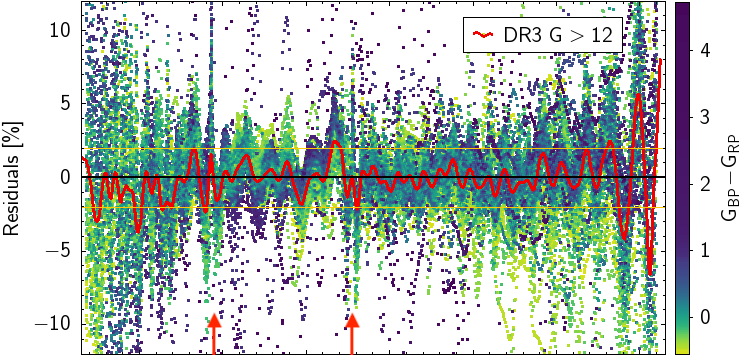}}
    \centerline{
    \includegraphics[width=(\textwidth)/2]{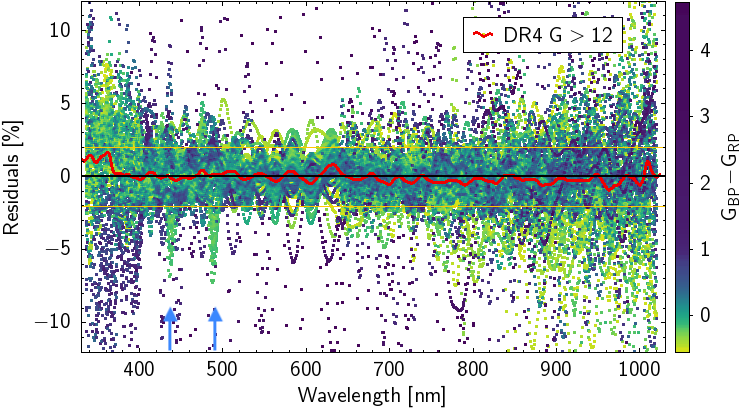}}
    \caption{Unweighted percentage residuals for the faint standard calibrator sample, colour-mapped by the \bprp colour index. \emph{Top:} \gdr{3} absolute SEDs. \emph{Bottom:} \gdr{4} absolute SEDs. The \gdr{3} formulation, relying on Gauss-Hermite polynomials and an earlier instrument model, exhibits non-physical ringing across the continuum and fails to reproduce the H$\alpha$ ($656$~nm) and H$\beta$ ($486$~nm) line shapes (red arrows). The \gdr{4} SEDs demonstrate stability, yielding flat residuals and recovering the H$\alpha$ profile, though minor localized deviations persist around H$\beta$ and H$\gamma$ (blue arrows).}
    \label{fig:DR3vsDR4_Faint}
\end{figure}

\begin{figure}[t!]
    \centerline{
    \includegraphics[width=(\textwidth)/2]{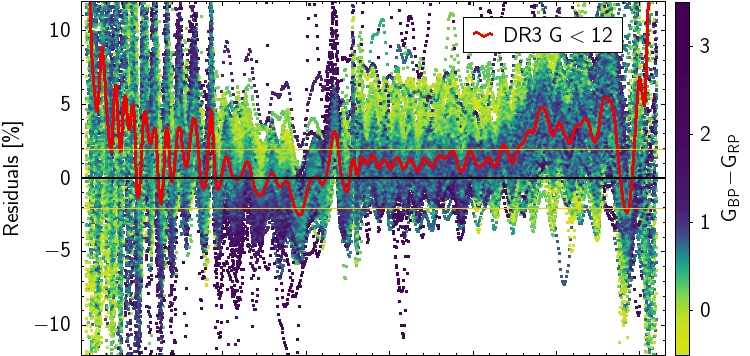}}
    \centerline{
    \includegraphics[width=(\textwidth)/2]{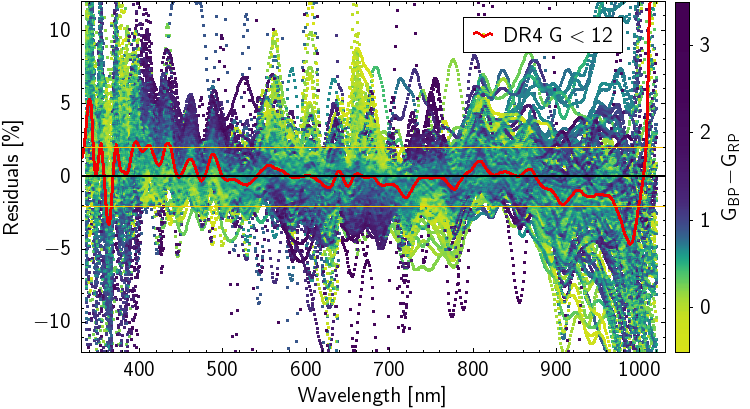}}
    \caption{Unweighted percentage residuals for the bright standard calibrator sample, colour-mapped by the \bprp colour index. \emph{Top:} \gdr{3} absolute SEDs. \emph{Bottom:} \gdr{4} absolute SEDs. The \gdr{4} formulation eliminates structural artifacts present in \gdr{3}, specifically the artificial dip at $580$~nm (Section~\ref{sec:bpDip} and Fig.~\ref{fig:lambda580}) and the upward divergence at $< 400$~nm. While the \gdr{4} bright sample exhibits an upward trend below $500$~nm with some colour dependency (median residuals remaining $< 2\%$), some low-amplitude colour-dependent oscillating trends remain visible in the $400-800$~nm window, with a downturn at extreme red wavelengths ($\gtrsim 1000$~nm). As Section~7.3 explains and Figure~\ref{fig:lambda950} shows, this red downturn is driven by an unmodelled magnitude effect. Despite these localized bright-end systematics, the \gdr{4} SEDs provide a robust and physically accurate representation of the true optical spectrum than previous data releases.}
    \label{fig:DR3vsDR4_Bright}
\end{figure}

Figures~\ref{fig:DR3vsDR4_Faint} and \ref{fig:DR3vsDR4_Bright} illustrate these comparative residuals for the faint and bright calibrator samples, colour-coded by their \bprp colour index. 

\paragraph{The Faint Regime}

Figure~\ref{fig:DR3vsDR4_Faint} shows the improvement in the faint-source regime. In \gdr{3}, internal mean spectra were modelled using Gauss-Hermite polynomials. These polynomials induced non-physical ringing across the continuum, particularly for sources with lower signal-to-noise ratios. Furthermore, significant systematic residuals were present around narrow features, such as the H$\alpha$ ($656$~nm) and H$\beta$ ($486$~nm) lines. The limitations of the global polynomial basis, together with imperfect LSF modelling, played a role in inaccurately rendering the line profiles. 

By contrast, the \gdr{4} B-spline formulation combined with the hybrid Tikhonov regularisation exhibits global stability. The faint residuals \gdr{4} are flat across the wavelength domain, eliminating the broad Gauss-Hermite wiggles and improving the reproduction of the H$\alpha$ profile. Nevertheless, a close inspection reveals minor negative residuals at the wavelengths of H$\beta$ ($486$~nm) and H$\gamma$ ($434$~nm), indicating that the reproduction of these specific line profiles remains imperfect in \gdr{4}.

\paragraph{The Bright Regime}
\label{sec:brightRegime}
In the bright source regime (Fig.~\ref{fig:DR3vsDR4_Bright}), absolute SEDs in Gaia DR4 resolve several prominent systematic failures that affected \gdr{3}. The bright residuals \gdr{3}  exhibit structural anomalies, most notably a pronounced artificial dip around $580$~nm and an upward divergence at the extreme blue edge ($< 400$~nm). As Section~\ref{sec:bpDip} and Figure~\ref{fig:lambda580} detail, suppressing the $580$~nm artefact in \gdr{4} yields a flatter and more physically reliable blue continuum.

While \gdr{4} represents an improvement, some systematics remain in the bright regime. Specifically, the \gdr{4} data exhibit an upward residual trend at $< 500$~nm with some colour dependency. However, the median residual remains confined below the $2\%$ level. Additionally, some low-amplitude, colour-dependent oscillating trends remain visible in the $400-800$~nm window, with a downturn at extreme red wavelengths ($\gtrsim 1000$~nm). As Section~7.3 explains and Figure~\ref{fig:lambda950} shows, this red downturn is driven by an unmodeled magnitude effect. Despite these localised bright-end systematics, the \gdr{4} SEDs provide an improved and more accurate representation of the true optical spectrum compared to previous data releases.

\subsection{Wavelength calibration validation}
\label{sec:wavelength_calib}

To assess the wavelength calibration and the fidelity of the \gdr{4} dispersion solution, we cross-validated emission line centroids using two independent astrophysical populations: quasars and Galactic Wolf-Rayet (WR) stars.

\begin{figure}[t!]
    \centering
    \includegraphics[width=\columnwidth]{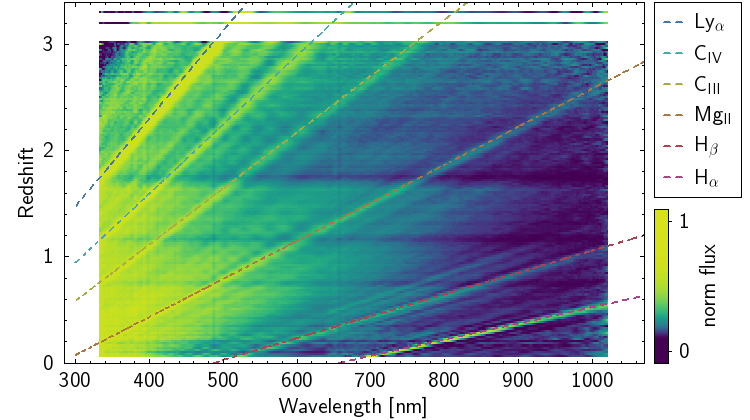} 
    \caption{Normalised absolute XP SEDs for 27,506 quasars as a function of redshift from the Milliquas 7.2 catalogue \citep{Milliquas}. Dashed lines indicate the expected observed wavelengths of six prominent emission lines (Ly$\alpha$, C~IV, C~III, Mg~II, H$\beta$, and H$\alpha$) as a function of redshift. The alignment between observed emission features and theoretical trajectories validates the global wavelength calibration.}
    \label{fig:qso_redshift_map}
\end{figure}

Figure~\ref{fig:qso_redshift_map} presents the absolute SEDs for 27,506 quasars, normalised to unity and ordered by redshift from the Milliquas 7.2 catalogue \citep{Milliquas}. The dashed lines delineate the expected observed wavelength positions of six major emission lines (Ly$\alpha$, C~IV, C~III, Mg~II, H$\beta$, and H$\alpha$) as a function of redshift. This visualisation validates the global wavelength solution.

To validate the wavelengths in detail, we measured offsets between observed and predicted line centroids. To avoid B-spline ringing artefacts, we used a redshift-informed targeted search. By leveraging known cosmological redshifts, we restricted the measurement of discrete Tukey biweight centroids to narrow windows around the six primary atomic transitions. This approach recovered approximately 23,000 individual emission line features. We then compared these observed centroids against expected synthetic SEDs generated by forward-modelling external ground-based quasar spectra through the \gdr{4} instrument model.

To avoid circular dependence from using the pipeline instrument model to generate expected quasar SEDs, we also evaluated a Galactic WR sample. We assembled WR catalogues from \citet{vanderHucht2001}, \citet{Mauerhan2011}, \citet{Shara2012}, and \citet{Kanarek2015} and cross-matched them against the \gdr{4} catalogue to select 204 WR sources with valid XP spectra. We limited the sample to a curated list of dominant ionised transitions for the WC and WN subtypes, comparing the observed centroids directly against the atomic rest wavelengths \citep{2023MNRAS.521..585C, 1995A&AS..113..459H, 1990A&A...238..207V, 2008BaltA..17...39N}.

Figure~\ref{fig:wave_validation} shows the resulting centroid residuals ($\Delta_\lambda$) across the optical domain. The data reveal three distinct trends:

\begin{figure}[t!]
    \centering
    \includegraphics[width=\columnwidth]{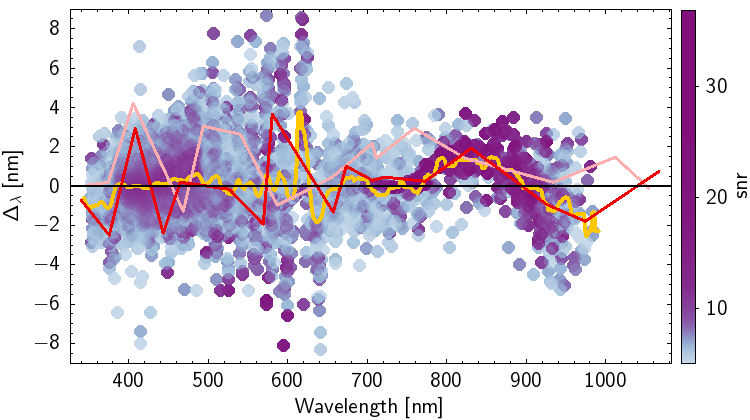} 
    \caption{Wavelength calibration residuals ($\Delta_\lambda$) as a function of physical wavelength. Dots denote redshift-targeted quasar emission lines, color-mapped by signal-to-noise ratio, with the sample median traced by the solid yellow line. Red and pink lines trace median residuals of empirical WC and WN stellar samples evaluated against atomic rest wavelengths. The alignment between the targeted quasar median and the WC median at $\lambda > 800$~nm maps the residual physical drift in the instrument dispersion solution. Oscillations between 520 and 640~nm reflect B-spline mathematical ringing.}
    \label{fig:wave_validation}
\end{figure}

\begin{itemize}
    \item \textbf{Instrumental Dispersion Residuals:} The median residual curves of the targeted quasar sample and the WC stellar sample align closely across the focal plane. Both populations trace a shared systematic trend at $\lambda > 800$~nm, characterised by an upward bump near $840$~nm followed by a downward drift toward $950$~nm. Because this morphology appears across independent source classes, it confirms that this $1-2$~nm trend reflects a physical residual in the instrument dispersion solution.
    \item \textbf{Astrophysical Wind Kinematics in WN Stars:} The median sequence of the WN stellar sample diverges from the instrumental trend. WN stellar winds are stratified, and their dominant transitions exhibit blue-side P-Cygni absorption troughs combined with electron-scattering red wings. These kinematic effects truncate the blue side of the profile and extend the red wing, pulling the flux-weighted centroid redward (yielding positive residuals of several nanometers). Consequently, the sequence traces expanding wind physics rather than instrumental dispersion.
    \item \textbf{Algorithmic Ringing:} The quasar median retains rapid oscillations between 520 and 640~nm. This variance is an algorithmic artefact driven by the underlying B-spline knot geometry, where mathematical ringing produces resonant features. Users should expect peak-to-peak wavelength residuals of $\Delta_\lambda \sim 1-2$~nm in this regime due to the non-linear dispersion relation of the prisms.
\end{itemize}

Cross-validation against quasar and stellar samples shows that the \gdr{4} calibration recovers spectral geometry within $\pm 2$~nm across the optical domain. Residual wavelength shifts in the absolute SEDs are driven by the limits of the dispersion model and the complex kinematics of target sources.

\subsection{Validation of large-scale colour systematics using featureless White Dwarfs}
\label{sec:wd_blackbody_validation}

To validate the large-scale colour stability of the \gdr{4} external calibration and test the accuracy of the pipeline's error estimates at the faint end, we analysed a sample of hot, quasi-featureless White Dwarfs (WDs). Because the continuum emission of these objects closely approximates a theoretical Planck function (blackbody), they are ideal targets for diagnosing broad instrumental systematics that span across the BP and RP photometers. We cross-matched our catalogue with the WD sample from \citet{Cooke}. While the brightest source in the cross-match has a magnitude of $G = 13.5$, the bulk of the sample is faint ($G > 16.5$). 

To mitigate the interference of algorithmic B-spline ringing when evaluating the underlying continuum of these featureless sources, we reconstructed their absolute SEDs using a supplementary "smooth" RP inverse basis (generated with a higher Tikhonov penalty of $f=0.080$). As Appendix~\ref{sec:appendix_tikhonov} details, this regularisation prioritises global continuum shape over high-frequency atomic resolution, making it suitable for faint, featureless targets.

We generated the expected theoretical SEDs by evaluating the Planck law at the effective temperatures ($T_{\mathrm{eff}}$) provided by the reference catalogue, scaling them to match the observed XP absolute SEDs. To ensure that the continuum statistics were not skewed by atomic absorption, we masked the Balmer series lines (H$\alpha$, H$\beta$, H$\gamma$, and H$\delta$) before evaluating the residuals. 
To quantify the presence of large-scale colour systematics (such as a systemic tilt between the blue and red ends of the spectrum), we fitted a line to the flux ratio ($f_{\mathrm{obs}} / f_{\mathrm{exp}}$) over the valid 335--1000~nm wavelength range. The resulting continuum gradient is flat at $2.08 \times 10^{-5}$~nm$^{-1}$ (a tilt of roughly 0.2\% per 100~nm), confirming that the \gdr{4} calibration preserves the global photometric shape across the instrumental transition.

\begin{figure}[t]
    \centerline{
    \includegraphics[width=(\textwidth)/2]{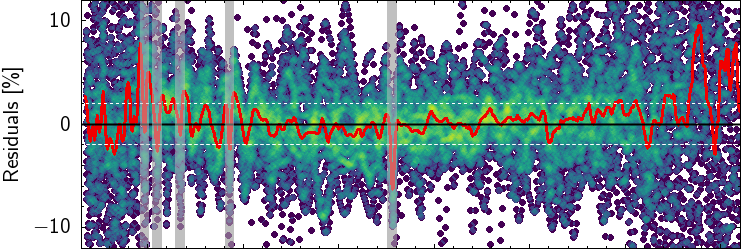}}
    \centerline{
    \includegraphics[width=(\textwidth)/2]{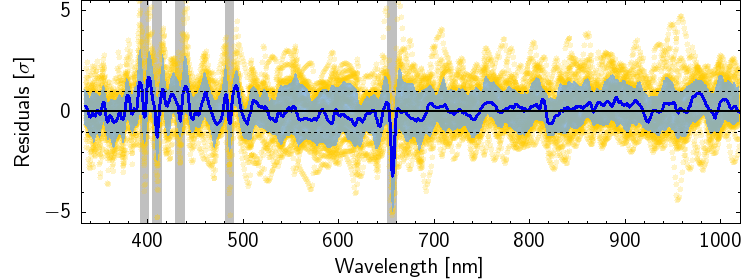}}
    \caption{Validation of large-scale colour systematics and error estimates using White Dwarfs from the \citet{Cooke} sample. \emph{Top panel:} Distribution of percentage residuals, $100 \times (f_{\mathrm{obs}} - f_{\mathrm{exp}}) / f_{\mathrm{exp}}$, across the entire sample. The density of data points is shown by the colour map, with the solid red line tracing the median percentage error. The vertical grey bands denote the masked regions corresponding to the H$\alpha$, H$\beta$, H$\gamma$, and H$\delta$ Balmer absorption lines. \emph{Bottom panel:} The corresponding distribution of normalised residuals, $(f_{\mathrm{obs}} - f_{\mathrm{exp}}) / e_{\mathrm{obs}}$, evaluated across the same sample. Individual pixel residuals are shown as yellow points, with the solid blue line tracing the median normalised residual and the shaded cyan band denoting the 16th to 84th percentile interval. The standard deviation of the normalised residuals, $\sigma = 1.133$ ($\tilde{\chi}^2 \approx 1.28$), agrees well with the known faint-end variance limits of the \gdr{4} error model.}
    \label{fig:bb_validation}
\end{figure}

The top panel of Figure~\ref{fig:bb_validation} illustrates the percentage residuals, $100 \times (f_{\mathrm{obs}} - f_{\mathrm{exp}}) / f_{\mathrm{exp}}$, for the entire sample. The localised variance seen in the spectra is driven by algorithmic B-spline ringing. We measured the Median Absolute Deviation (MAD) of these fractional residuals, finding a scatter of 2.43\% in the BP domain ($< 640$~nm) and 2.66\% in the RP domain ($> 640$~nm). This scatter is sensitive to the faint nature of the bulk sample; when selecting only the brightest sources ($G < 16$), the systematic noise drops to 1.20\% in BP and 1.36\% in RP. The slightly elevated scatter in RP is a known mathematical consequence of the knot configuration struggling against the compressed dispersion of the red prism, though the targeted Tikhonov regularisation floor constrains this ringing to an acceptable amplitude.

We also evaluated the statistical distribution of the normalised residuals, defined as the flux residual divided by the observational error: $(f_{\mathrm{obs}} - f_{\mathrm{exp}}) / e_{\mathrm{obs}}$. The bottom panel of Figure~\ref{fig:bb_validation} shows the normalised residuals across the full sample. The standard deviation of these residuals is $\sigma = 1.133$. This value agrees well with the instrument calibration results presented in Section~\ref{sec:results}. Because the bulk of this WD sample is faint ($G > 16.5$), their error budget is dominated by Poisson noise rather than the irreducible systematic variance floor enforced by the smooth-knee weighting scheme on bright sources. A standard deviation of 1.133 for the normalised residuals corresponds to a mean squared weighted residual of $\tilde{\chi}^2 \approx 1.28$, which matches the faint-end plateau of the whitened residuals and confirms that the formal error spectra ($e_{\mathrm{obs}}$) underestimate the true variance by only $\sim 13\%$.

\subsection{Synthetic photometry validation}
\label{sec:synthetic_photometry}

Synthetic photometry allows us to validate the calibration of the \gdr{4} BP/RP absolute SEDs against external datasets. By integrating the calibrated spectra over instrumental transmission curves, we bypass complex spectral fitting and evaluate the absolute flux scale, zero-points, and passband shapes across various colours, magnitudes, and stellar populations. 

The utility of this technique for Gaia spectra was first demonstrated by \citet{DR3-DPACP-93}. Although the production and catalogue structure of the \gdr{4} synthetic photometry are detailed in \citet{DR4-DPACP-286}, here we present diagnostic comparisons chosen to isolate and stress-test the absolute SED calibration. 

To validate the calibration, each of the following subsections addresses a comparison with a different reference dataset.

\subsubsection{Comparison with ground-based broadband photometry}
\label{sec:ground_based_comp}

\begin{figure}[t]
\centerline{
\includegraphics[width=\columnwidth/2]{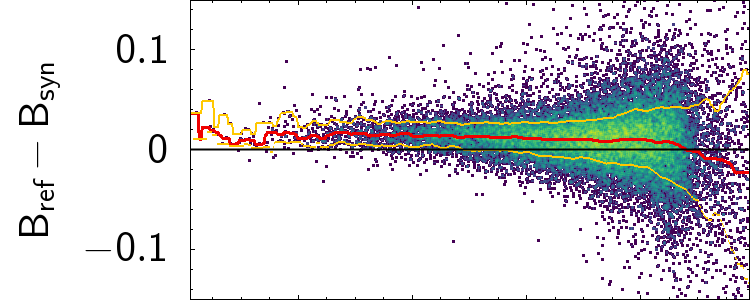}
\includegraphics[width=\columnwidth/2]{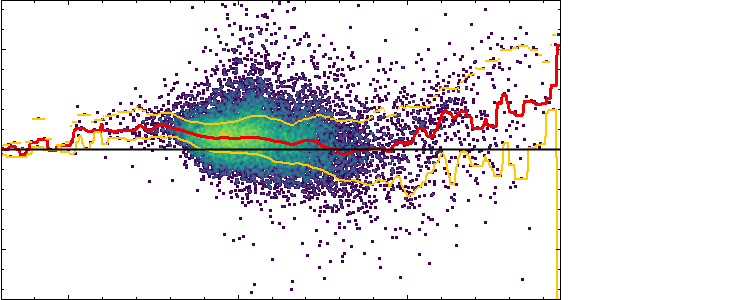}}
\centerline{
\includegraphics[width=\columnwidth/2]{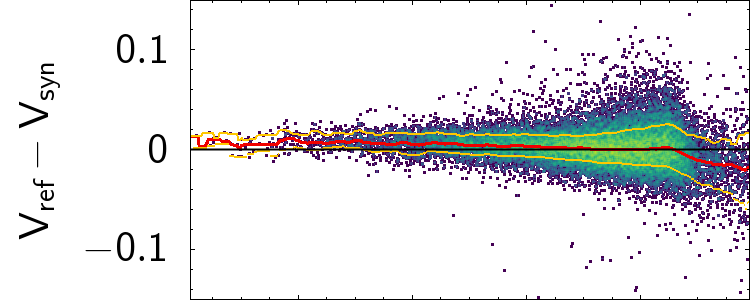}
\includegraphics[width=\columnwidth/2]{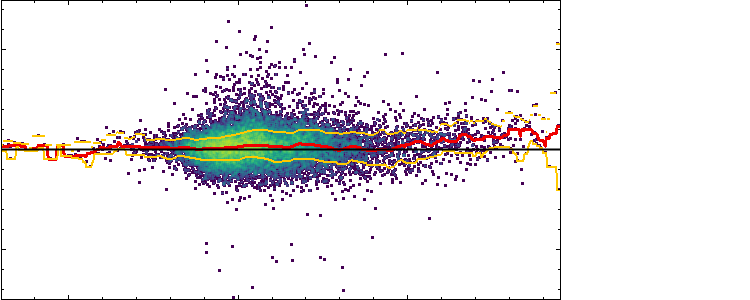}}
\centerline{
\includegraphics[width=\columnwidth/2]{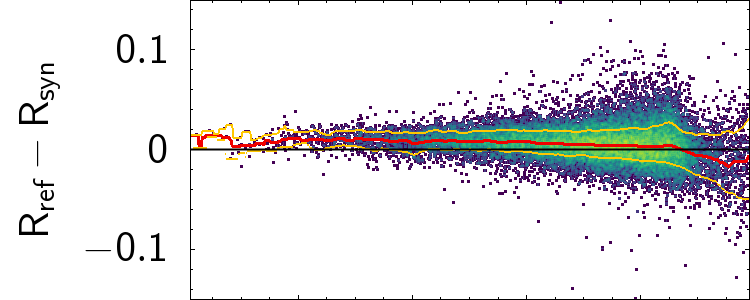}
\includegraphics[width=\columnwidth/2]{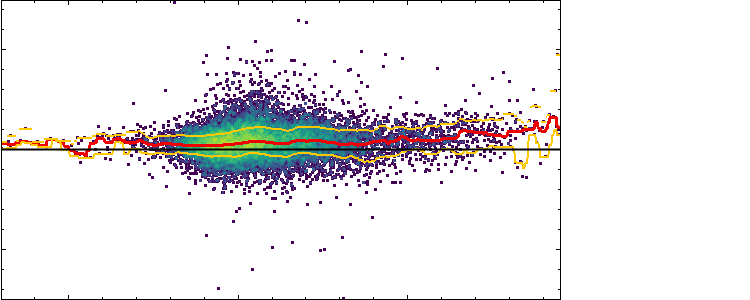}}
\centerline{
\includegraphics[width=\columnwidth/2]{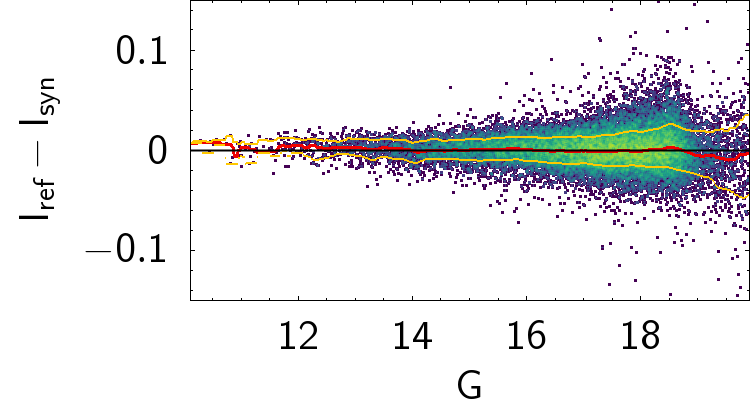}
\includegraphics[width=\columnwidth/2]{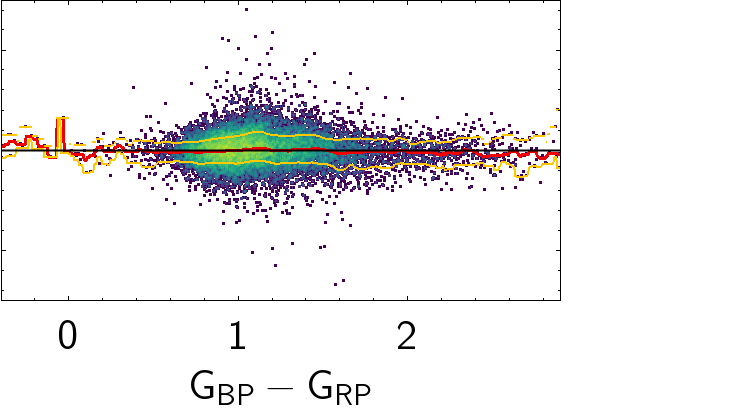}}
    \caption{Photometric residuals ($\Delta m = m_{\text{ref}} - m_{\text{syn}}$) for the Johnson-Kron-Cousins $B, V, R,$ and $I$ bands against the Landolt standard catalogue. \emph{Left panels:} Residuals as a function of \gdr{4} integrated $G$ magnitude. \emph{Right panels:} Residuals as a function of \gdr{4} $G_{\text{BP}} - G_{\text{RP}}$ colour. Red lines represent the smoothed median distributions; orange lines trace the 16th and 84th percentiles. The \gdr{4} synthetic photometry demonstrates linearity for $11 < G < 18$ and zero colour terms, representing an improvement over the \gdr{3} calibration.}
    \label{fig:landolt_comparison}
\end{figure}

To check the absolute scale calibration, we evaluate the synthetic spectra against a vetted subset of the Landolt standard catalogue (\citet{Pancino_Landolt}, with selection criteria described by \citet{DR4-DPACP-286}), which serves as a benchmark for the Johnson-Kron-Cousins (JKC) system. \figref{landolt_comparison} presents the photometric residuals ($\Delta m = m_{\text{ref}} - m_{\text{syn}}$) for a sample of Landolt stars that cover a magnitude range of $G \sim 9$ to $19$. We excluded the Johnson $U$-band from this analysis because its transmission profile extends blueward of the Gaia XP wavelength cutoff ($\approx 330$~nm). 

We evaluated the residuals for the $B, V, R,$ and $I$ bands as a function of the integrated $G$ magnitude (left panels) to test for flux-dependent linearity, and as a function of the $G_{\text{BP}} - G_{\text{RP}}$ colour (right panels) to test for wavelength-dependent flux distortion. A comparison with the equivalent \gdr{3} external calibration validation \citep{EDR3-DPACP-120} shows that \gdr{4} has improved over \gdr{3} in three ways. First, magnitude-dependent non-linearities, which affected the \gdr{3} $B$ band, have been mitigated across all passbands, providing stable flux extraction for intermediate sources ($11 < G < 18$). Second, as the right panels of Figure~\ref{fig:landolt_comparison} show, the colour terms seen in previous releases have been reduced. The residuals remain flat and evenly distributed around zero across the entire colour range ($-0.5 \lesssim G_{\text{BP}} - G_{\text{RP}} \lesssim 3.0$). Third, the global median offsets are constrained to near-zero values across all four passbands, confirming consistency between the absolute flux scale and the Landolt standard system.

\begin{figure}[t]
\centerline{
\includegraphics[width=\columnwidth/2]{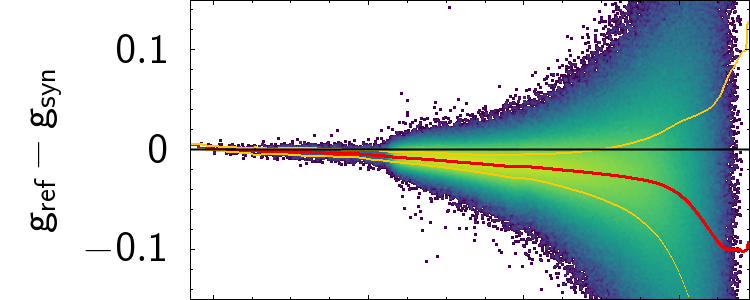}
\includegraphics[width=\columnwidth/2]{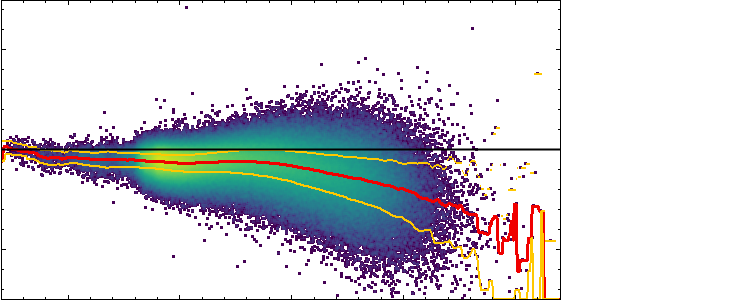}}
\centerline{
\includegraphics[width=\columnwidth/2]{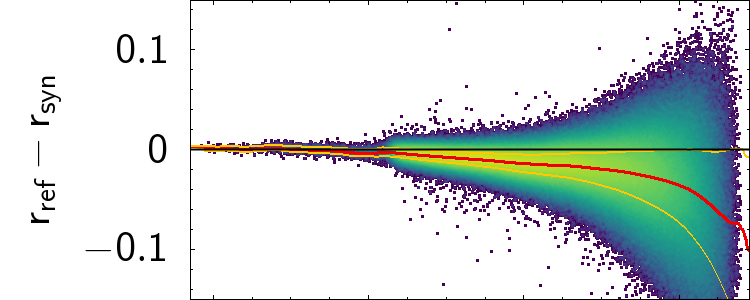}
\includegraphics[width=\columnwidth/2]{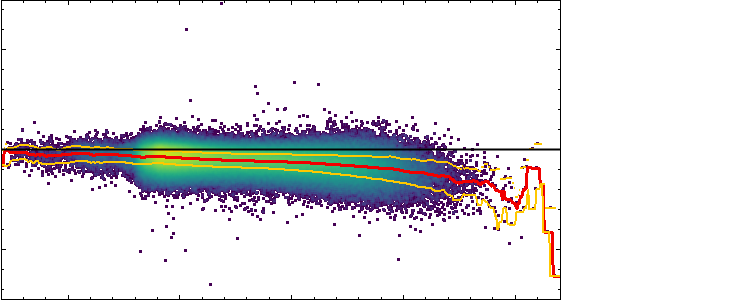}}
\centerline{
\includegraphics[width=\columnwidth/2]{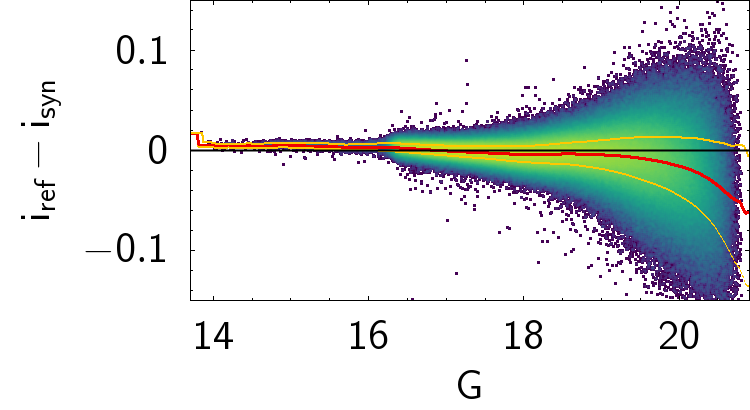}
\includegraphics[width=\columnwidth/2]{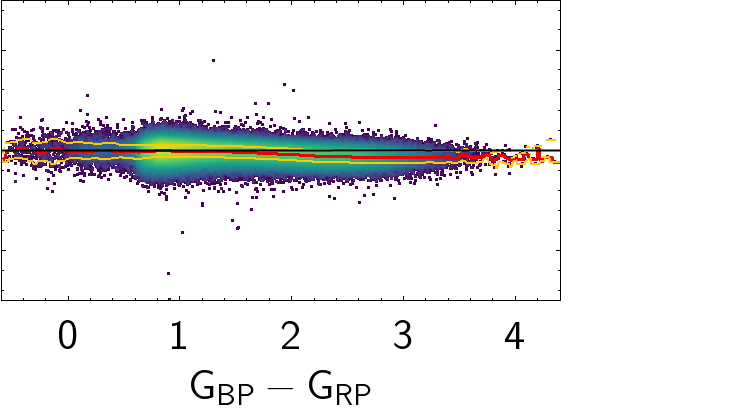}}
    \caption{Photometric residuals ($\Delta m = m_{\text{ref}} - m_{\text{syn}}$) for the DES $g, r,$ and $i$ bands. \emph{Left panels:} Residuals as a function of $G$ magnitude for sources with \bprp < 2, revealing the residual non-linearity trend at the faint end ($G \gtrsim 18.5$). \emph{Right panels:} Residuals as a function of $G_{\text{BP}} - G_{\text{RP}}$ colour for sources with $G<18$. The red solid lines trace the median residual trends, while orange lines trace the 16th and 84th percentiles.}
    \label{fig:des_comparison}
\end{figure}

The Landolt sample confirms calibration stability down to $G \sim 18$. To probe stars fainter than this magnitude, we cross-match the \gdr{4} synthetic photometry against the Dark Energy Survey (DES) $g, r,$ and $i$ broadband photometry for a validation sample of $\sim 3.2$ million sources extracted from the DES-Y6 Calibration Star Catalogue \citep{DESY6}. \figref{des_comparison} illustrates the DES residuals as a function of both magnitude and colour. 

Consistent with the Landolt results, the right panels of \figref{des_comparison} demonstrate that the synthetic photometry maintains flat colour terms for stars fainter than $G \sim 18$. 
The exception is the $g$ band, which exhibits a mild residual colour trend, a behaviour already present in the \gdr{3} synthetic SDSS $g$-band comparisons \citep{DR3-DPACP-93}.
However, the magnitude residuals (left panels) reveal a non-linear deviation emerging at $G>18.5$. Although a portion of the faint-end non-linearity that affected \gdr{3} has been mitigated in this release, a residual trend remains. As detailed by \citet{DR4-DPACP-282}, this deviation is at least partially driven by the asymmetry in the flux error distribution at low signal-to-noise ratios during the weighted fitting of the internal mean spectra. Additionally, a small linear trend becomes apparent in the $g$ and $r$ bands starting around $G\sim16$. The origin of this effect is currently unknown, particularly because it is not observed in comparisons with other photometric systems \citep{DR4-DPACP-286}.
Consequently, while the \gdr{4} absolute SEDs are robust for $G < 18$, users performing synthetic photometry on the faintest sources should account for these magnitude-dependent biases.

\subsubsection{Internal consistency: synthetic vs. integrated G-band photometry}
\label{sec:integrated_g_comp}

The integrated $G$-band photometry provides an independent baseline to evaluate the internal consistency of the XP absolute SEDs. Because the integrated $G$ fluxes are measured directly by the Astrometric Field (AF) CCDs, they bypass the BP/RP spectral extraction pipelines, allowing for a decoupled cross-check of global flux conservation.

To compare these data sets, we used a vetted sample of 1.03 million stars. This sample is built upon the \gdr{3} Gaia Synthetic Photometry Catalogue (GSPC) covering the Galactic caps ($|b| > 20^\circ$). We restricted the selection to sources with high-quality parallaxes to ensure they can be placed on a colour-magnitude diagram and their spectral types estimated. These sources must be identified both as likely single and non-variable. The final sample provides well-measured fluxes across a wide variety of spectral types and overlaps with the internal calibrator sample. Sources within this catalogue having $G > 11$ were used for the standardisation of \gdr{4} passbands, as detailed by \citet{DR4-DPACP-281}.

\begin{figure}[t]
\centerline{
\includegraphics[width=\columnwidth/2]{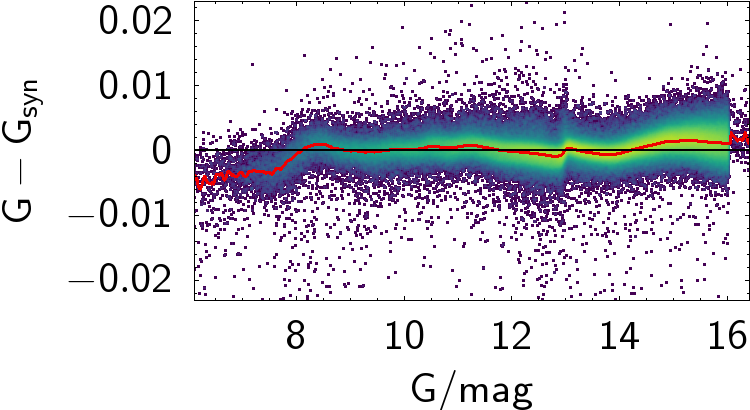}
\includegraphics[width=\columnwidth/2]{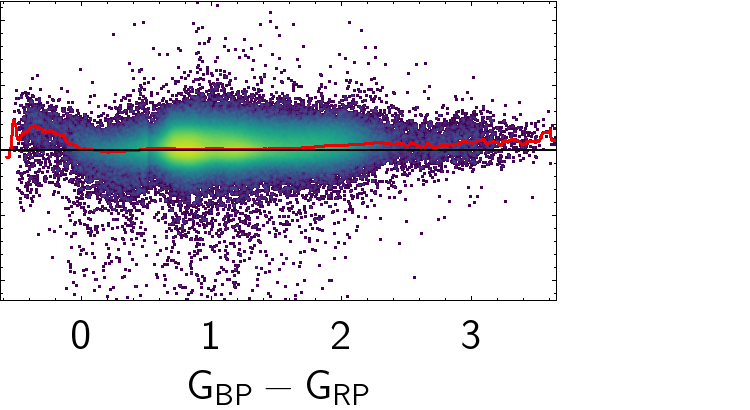}}
\centerline{
    \includegraphics[width=(\textwidth)/2]{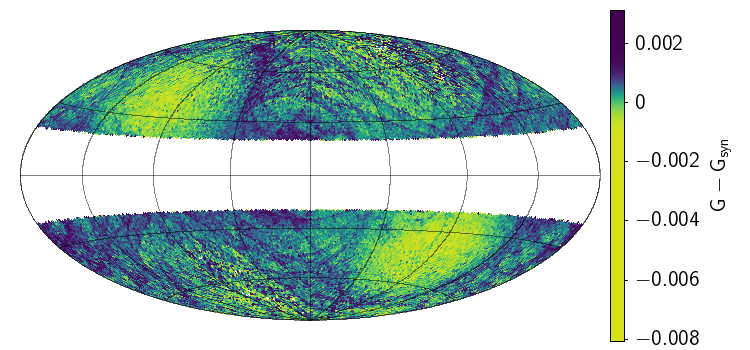}}  
    \caption{Internal consistency check comparing integrated $G$-band magnitudes (derived from Astrometric Field measurements) with synthetic $G_{\text{syn}}$ magnitudes computed from the \gdr{4} XP spectra, utilizing a curated set of 1.03 million stars. \emph{Top left:} Photometric residuals ($G - G_{\text{syn}}$) as a function of $G$ magnitude.
    The deviation at $G \lesssim 8.4$ is driven by known absolute SED limits (see Section~\ref{sec:brightRegime}), while the minor signature near $G \approx 13$ corresponds to AF window class transitions.
     \emph{Top right:} Residuals as a function of $G_{\text{BP}} - G_{\text{RP}}$ colour. \emph{Bottom:} All-sky Aitoff projection of the median residuals for sources with $G > 9$. The map shows residual amplitudes bounded between $-8$ and $+2$~mmag, alongside faint structural imprints corresponding to the Gaia scanning law.}
    \label{fig:pbs}
\end{figure}

\figref{pbs} (top panels) shows the photometric residuals ($G - G_{\text{syn}}$)\footnote{Passbands and zero points used in operations and for the production of the Gaia DR4 archive tables do not correspond to the officially published passbands for \gdr{4} \citep{DR4-DPACP-281}, which have been used for the computation of synthetic G magnitudes: hence an adjustment of +0.003585 has been applied to integrated G magnitudes to compensate for the different zero point.} as a function of the integrated magnitude $G$ and the $G_{\text{BP}} - G_{\text{RP}}$ colour. The colour dependence is flat (with variations below 5~mmag across the $-0.5< \bprp <3.0$ colour range), confirming the internal consistency of the passband models across spectral types. In the magnitude domain, the residuals are linear across the intermediate regime. However, at the bright end ($G \lesssim 8.4$), the residuals grow larger due to the absolute SED calibration limits (Section~\ref{sec:brightRegime}). Additionally, localised structures are visible around $G \approx 13$; these sub-millimagnitude perturbations are a known instrumental signature originating from the AF integrated photometry, corresponding to the window class transitions applied to the CCDs at that magnitude.

To isolate the geometric performance of the pipeline from the bright-end SED anomalies, the bottom panel of Figure~\ref{fig:pbs} projects the median residuals across the sky in an Aitoff projection for sources with $G > 9$. The spatial deviations are within the range $-8$ to $+2$~mmag. The spatial distribution reveals faint geometric patterns that trace the Gaia scanning law. This implies a very small systematic correlation ($\sim 1$~mmag) between the synthetic magnitude residuals and the total number of focal plane transits. The visibility of such an effect underscores the precision and stability achieved by the \gdr{4} absolute calibration pipeline.

\subsubsection{Cross-calibration with Hipparcos and Tycho photometry}
\label{sec:hipparcos_tycho_comp}

While ground-based catalogues provide deep photometric benchmarks, they are limited by atmospheric transmission and restricted sky coverage. To assess the global spatial homogeneity of the \gdr{4} absolute SEDs, we cross-calibrated the synthetic magnitudes against the space-based Hipparcos \citep{Hippaphot1997} and Tycho-2 \citep{2000A&A...355L..27H} catalogues across the entire sky.

The Hipparcos sample consists of 54,336 sources selected with $G > 4$. The remaining sources are excluded due to bright-end saturation limits in the XP spectra, unresolved blending, or variable star filtering. To expand the statistical power of spatial analysis, we also use the Tycho-2 catalogue. From an initial cross-match of $\sim 2.2$ million sources, we restrict the sample to intermediate magnitudes ($4.5 < G < 11$) and apply colour ($G_{\text{BP}} - G_{\text{RP}} < 3.5$) and photometric precision cuts ($e_{BT} < 0.05$ and $e_{VT} < 0.05$ mag). This yields a validation sample of $\sim 284,400$ stars for the $B_T$ band and $\sim 403,800$ stars for the $V_T$ band. Synthetic magnitudes are computed using the passband transmission curves from \citet{bessell}.

\begin{figure}[t]
\centerline{
    \includegraphics[width=\columnwidth/2]{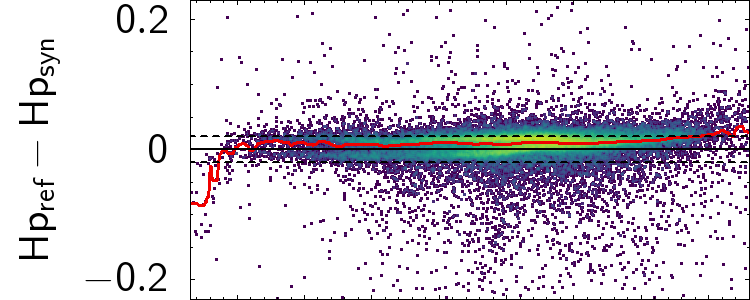} 
    \includegraphics[width=\columnwidth/2]{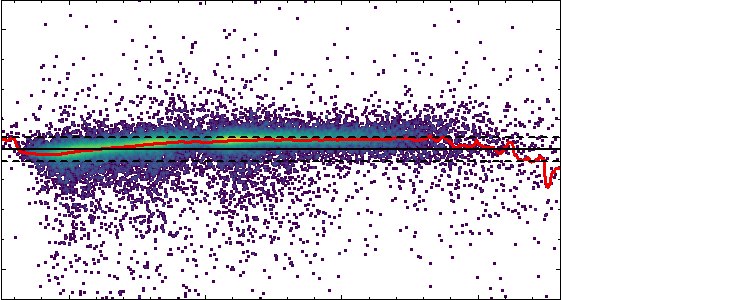}}  
\centerline{
    \includegraphics[width=\columnwidth/2]{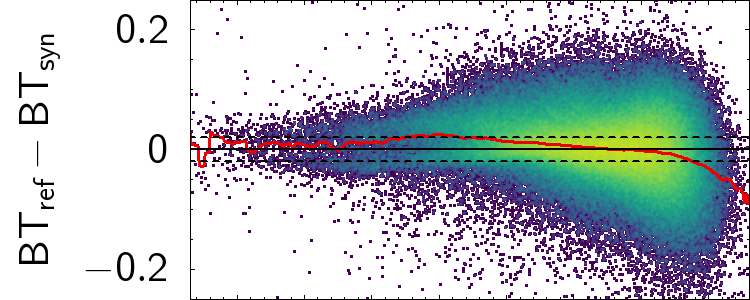} 
    \includegraphics[width=\columnwidth/2]{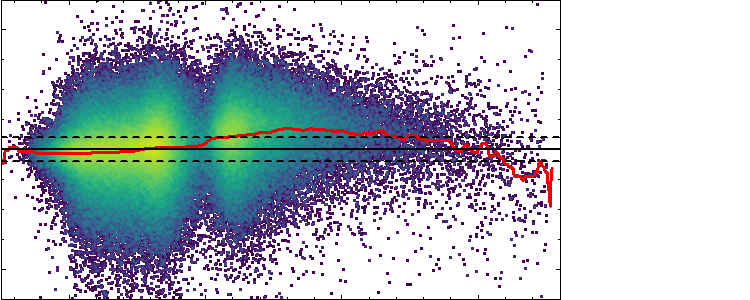}}  
\centerline{
    \includegraphics[width=\columnwidth/2]{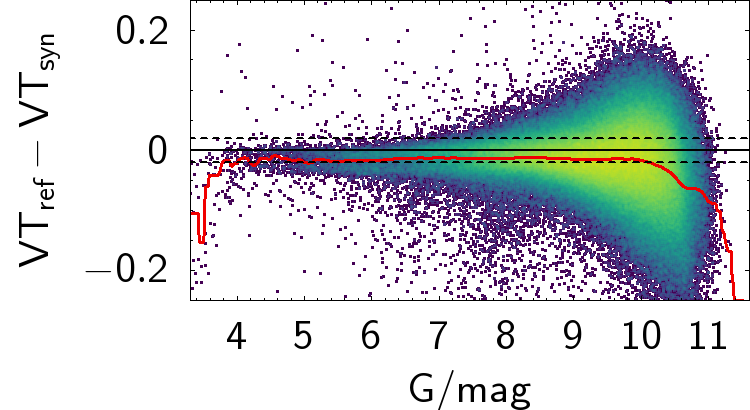} 
    \includegraphics[width=\columnwidth/2]{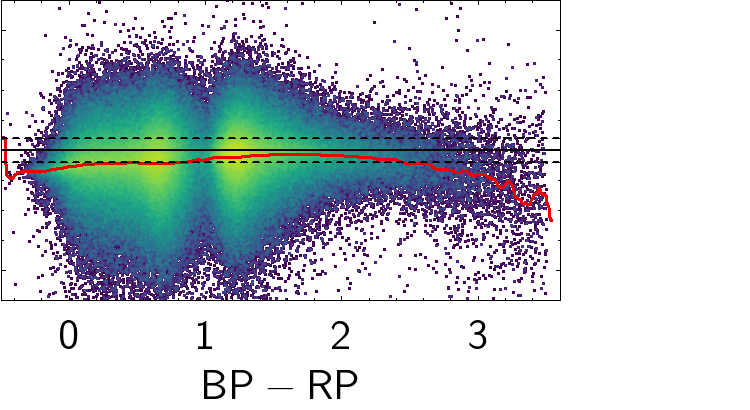}}  
    \caption{Photometric residuals for space-based legacy passbands ($H_p, B_T, V_T$). \emph{Left panels:} Residuals as a function of \gdr{4} $G$ magnitude. \emph{Right panels:} Residuals as a function of \bprp colour. The solid red lines trace the median systematic trends, which are subsequently flattened to isolate spatial inhomogeneities. Dashed black lines at $\pm2\%$ are plotted for reference.}
    \label{fig:hippa_deltas}
\end{figure}

Figure~\ref{fig:hippa_deltas} displays the raw photometric residuals for the $H_p, B_T,$ and $V_T$ bands. The left panels show the residuals vs $G$ magnitude, while the right panels show the residuals vs \bprp colour. Although the overall agreement remains strong, the \gdr{4} synthetic photometry exhibits slight colour terms and offsets relative to these historical passbands. These deviations are more pronounced than those reported for \gdr{3} \citep{EDR3-DPACP-120}, likely reflecting the comprehensive update to the \gdr{4} absolute flux scale and the magnitude-dependent systematics affecting gated observations (see \secref{bpDip}), which has shifted the calibration relative to the assumptions regarding the Hipparcos and Tycho zero-points.

To isolate spatial inhomogeneities across the sky, we decoupled the geometric residuals from the observed colour and magnitude dependencies. For each passband, we computed the median residual ridge line as a function of $G_{\text{BP}} - G_{\text{RP}}$ colour and added this term to the synthetic magnitudes. We then repeated this procedure against the magnitude $G$ to remove any residual magnitude-dependent trends. 
\begin{figure}[t]
\centerline{
    \includegraphics[width=\columnwidth]{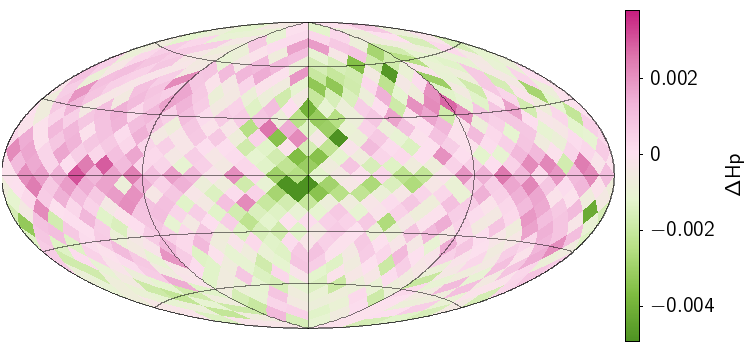}}  
\centerline{
    \includegraphics[width=\columnwidth]{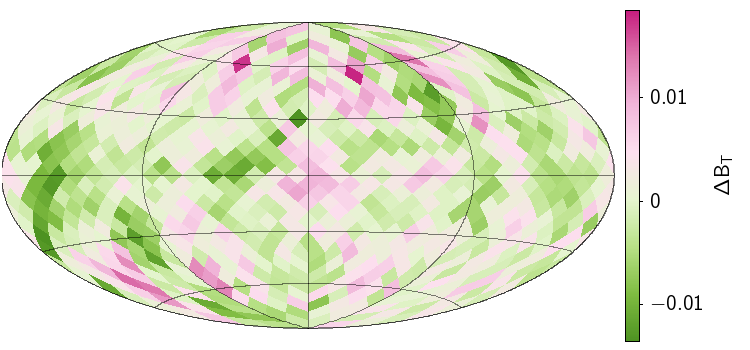}}  
\centerline{
    \includegraphics[width=\columnwidth]{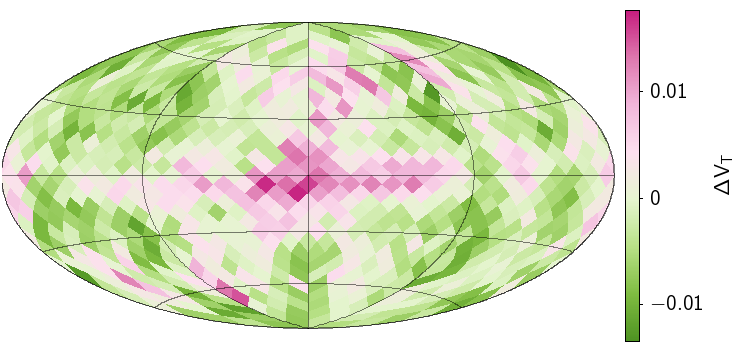}}  
    \caption{All-sky Aitoff projections (Galactic coordinates) of the median photometric residuals for Hipparcos $H_p$ (\emph{top}), Tycho-2 $B_T$ (\emph{middle}), and Tycho-2 $V_T$ (\emph{bottom}), after correcting for the global colour and magnitude dependencies shown in Figure~\ref{fig:hippa_deltas}. The spatial homogeneity of the \gdr{4} synthetic photometry shows variations limited to a few millimagnitudes. The lack of strong correlation between the $B_T$ and $V_T$ maps suggests these tiny residual structures originate from the historical Tycho-2 calibration rather than the Gaia absolute SEDs.}
    \label{fig:hyppa_allsky}
\end{figure}

Figure~\ref{fig:hyppa_allsky} maps the spatially isolated median residuals ($\Delta H_p, \Delta B_T, \Delta V_T$) using an Aitoff projection in Galactic coordinates. The maps demonstrate spatial homogeneity for the \gdr{4} spectra. The median deviations are $\sim 3-4$~mmag in $Hp$, and bounded within $\pm 15$~mmag for $B_T$ and $V_T$. Furthermore, the spatial structures visible in the $B_T$ and $V_T$ maps show little mutual correlation. Because a systemic error in the Gaia XP calibration would imprint a common artefact across both synthetic bands, these differing spatial patterns likely trace the intrinsic systematic limits and original observing patterns of the legacy Tycho-2 catalogue itself, rather than errors in the \gdr{4} absolute SEDs.


\section{\gaiaxpy} \label{sec:gxpy}

\gaiaxpy \citep{RuzMieres2026} is the Python package developed by the Gaia Data Processing and Analysis Consortium (DPAC) to provide the community with direct access to the mathematical models and calibrations discussed in this paper. The tool converts the continuous XP representation distributed through the Gaia Archive into sampled spectra and applies the inverse basis functions (Section~\ref{sec:basisInversion}) to calibrate these spectra to the absolute flux and wavelength system. For \gdr{4}, users can choose among three distinct calibration schemes: the standard Hard Quenching calibration, and two value-added Tikhonov-regularised inverse bases that offer different levels of smoothing (Section~\ref{sec:ValueAddedBases}) to optimise the spectral reconstruction for specific science cases. The package also supports the generation of synthetic photometry across a wide range of external photometric systems \citep{DR4-DPACP-286}. \gdr{4} marks the first time that the full internal Gaia instrument model is released to the community; \gaiaxpy includes a forward-modelling simulator that generates synthetic Gaia XP continuous spectra (and associated covariance matrices) directly from user-provided spectral energy distributions. Comprehensive instructions, format requirements, and usage tutorials are available in the online documentation at \url{https://gaia-dpci.github.io/GaiaXPy-website/}.


\par~\par
~
\section{Summary and Conclusions}
\label{sec:conclusions}

This paper presents a comprehensive external calibration of the \gdr{4} low-resolution BP/RP spectra. Building upon the foundational methodologies of \gdr{3}, the \gdr{4} framework introduces structural advancements to process the full 66-month nominal mission dataset without brightness constraints. 

The new pipeline uses cubic B-splines in place of Gauss-Hermite polynomials for modelling the mean spectra, which mitigates the non-physical ringing artefacts across the continuum that affected previous releases. Furthermore, the Line Spread Function (LSF) model was augmented with a diffuse Gaussian component to capture extended spatial diffusion wings, reducing systematic residuals at the spectral boundaries.

The \gdr{4} absolute Spectral Energy Distributions (SEDs) exhibit photometric improvements. In the bright source regime ($G < 12$), the pronounced artificial flux depression around 580~nm has been eliminated, yielding a flatter and more reliable blue continuum. In the faint regime ($G > 12$), the continuum residuals demonstrate morphological stability and effectively zero colour-dependent biases. 

To reconstruct these absolute SEDs, the pipeline projects the internal coefficients into a physical space using an inverse basis transformation (Section~\ref{sec:basisInversion}). While the official \gdr{4} archive utilises a baseline Hard Quenching regularisation that broadens the effective resolution at the extreme blue edge, we provide alternative Tikhonov-regularised solutions within the \gaiaxpy package (Section~\ref{sec:ValueAddedBases}). This methodology explicitly resolves the bias-variance tradeoff: a ``Fiducial'' basis set preserves the high-frequency optical capability of the instruments to recover narrow diagnostic features, while a supplementary ``Smooth'' basis set acts as a low-pass filter to suppress algorithmic ringing in faint, featureless sources.

Finally, the fidelity of the external calibration \gdr{4} was validated using different independent methodologies. Wavelength calibration checks using quasars and Wolf-Rayet stars confirmed a faithful geometric extraction, isolating a small systematic drift at $\lambda > 650$~nm to the nominal dispersion model. Comparisons against theoretical white dwarf models and established photometric catalogues (Landolt, DES, Hipparcos, and Tycho-2) demonstrated the linearity, spatial homogeneity, and zero-point stability of the absolute flux scale. 

These collective enhancements ensure that the \gdr{4} BP/RP spectra provide a more accurate representation of the optical sky, ready to be used by the community for cutting-edge astronomical research.


\begin{acknowledgements}
We are very grateful to an anonymous Referee for a prompt and constructive report, that improved the quality of the manuscript. We would also like to thank A. G. A. Brown for kindly reviewing an earlier version of this manuscript.

This work presents results from the European Space Agency (ESA) space mission \gaia. \gaia\ data are being processed by the \gaia\ Data Processing and Analysis Consortium (DPAC). Funding for the DPAC is provided by national institutions, in particular the institutions participating in the \gaia\ MultiLateral Agreement (MLA). The \gaia\ mission website is \url{https://www.cosmos.esa.int/gaia}. The \gaia\ archive website is \url{https://archives.esac.esa.int/gaia}. 
The detailed list of acknowledgements for the {\it Gaia} mission and data processing can be found in \citet{DR4-DPACP-297} and at \url{https://gea.esac.esa.int/archive/documentation/GDR4/Miscellaneous/sec_acknowl}. Instructions for how to acknowledge the use of {\it Gaia} data are given at \url{https://www.cosmos.esa.int/web/gaia-users/credits}.

We are very grateful to Dr. Kerry Paterson and Mischa Schirmer from Euclid Calibration Team to have kindly provided PN spectra collected for the Euclid calibration.
Additional acknowledgments are given in Appendix \ref{sec:app_ack}.
\end{acknowledgements}


\bibliographystyle{aa} 
\bibliography{refs,dpac,dr4-papers} 

@unpublished{LL:PMN-012,
	Author = {{Montegriffo}, P.},
	Note = {{Gaia} Data Processing and Analysis Consortium (DPAC) technical note GAIA-C5-OABO-PMN-012, \url{http://www.cosmos.esa.int/web/gaia/public-dpac-documents}},
	Title = "{XP LSF modelling}",
	Url = {https://dms.cosmos.esa.int/COSMOS/doc_fetch.php?id=3571242},
	Year = {2017}
}

@ARTICLE{2018MNRAS.473.1785D,
       author = {{Delchambre}, L.},
        title = "{Determination of astrophysical parameters of quasars within the Gaia mission}",
      journal = {\mnras},
         year = 2018,
        month = jan,
       volume = {473},
       number = {2},
        pages = {1785-1800},
          doi = {10.1093/mnras/stx2417},
archivePrefix = {arXiv},
       eprint = {1709.09378},
 primaryClass = {astro-ph.GA},
       adsurl = {https://ui.adsabs.harvard.edu/abs/2018MNRAS.473.1785D}
}

@article{DR3-DPACP-136,
author = {{Altavilla}, G. and {Marinoni}, S. and {Pancino}, E. and {Galleti}, S. and {Bellazzini}, M. and {Sanna}, N. and {Rainer}, M. and {Tessicini}, G. and {Carrasco}, J.~M. and {Bragaglia}, A. and {Schuster}, W.~J. and {Cocozza}, G. and {Gebran}, M. and {Voss}, H. and {Federici}, L. and {Masana}, E. and {Jordi}, C. and {Mongui{\'o}}, M. and {Castro}, A. and {Pe{\~n}a-Guerrero}, M.~A. and {P{\'e}rez-Villegas}, A.},
title = "{The Gaia spectrophotometric standard stars survey - IV. Results of the absolute photometry campaign}",
journal = {\mnras},
year = 2021,
month = feb,
volume = {501},
number = {2},
pages = {2848-2861},
doi = {10.1093/mnras/staa3655},
archivePrefix = {arXiv},
eprint = {2011.08625},
primaryClass = {astro-ph.SR},
adsurl = {https://ui.adsabs.harvard.edu/abs/2021MNRAS.501.2848A}
}

@article{2000A&A...355L..27H,
	Adsurl = {http://adsabs.harvard.edu/abs/2000A%26A...355L..27H},
	Author = {{H{\o}g}, E. and {Fabricius}, C. and {Makarov}, V.~V. and {Urban}, S. and {Corbin}, T. and {Wycoff}, G. and {Bastian}, U. and {Schwekendiek}, P. and {Wicenec}, A.},
	Journal = {\aap},
	Month = mar,
	Pages = {L27-L30},
	Title = {{The Tycho-2 catalogue of the 2.5 million brightest stars}},
	Volume = 355,
	Year = 2000}

@article{pancino2012,
	Adsurl = {http://cdsads.u-strasbg.fr/abs/2012MNRAS.426.1767P},
	Archiveprefix = {arXiv},
	Author = {{Pancino}, E. and {Altavilla}, G. and {Marinoni}, S. and {Cocozza}, G. and {Carrasco}, J.~M. and {Bellazzini}, M. and {Bragaglia}, A. and {Federici}, L. and {Rossetti}, E. and {Cacciari}, C. and {Balaguer N{\'u}{\~n}ez}, L. and {Castro}, A. and {Figueras}, F. and {Fusi Pecci}, F. and {Galleti}, S. and {Gebran}, M. and {Jordi}, C. and {Lardo}, C. and {Masana}, E. and {Mongui{\'o}}, M. and {Montegriffo}, P. and {Ragaini}, S. and {Schuster}, W. and {Trager}, S. and {Vilardell}, F. and {Voss}, H.},
	Doi = {10.1111/j.1365-2966.2012.21766.x},
	Eprint = {1207.6042},
	Journal = {\mnras},
	Month = nov,
	Pages = {1767-1781},
	Primaryclass = {astro-ph.IM},
	Title = {{The Gaia spectrophotometric standard stars survey - I. Preliminary results}},
	Volume = 426,
	Year = 2012}

@article{bessell,
	Adsurl = {http://adsabs.harvard.edu/abs/2012PASP..124..140B},
	Archiveprefix = {arXiv},
	Author = {{Bessell}, M. and {Murphy}, S.},
	Doi = {10.1086/664083},
	Eprint = {1112.2698},
	Journal = {PASP},
	Month = feb,
	Pages = {140-157},
	Primaryclass = {astro-ph.SR},
	Title = {{Spectrophotometric Libraries, Revised Photonic Passbands, and Zero Points for UBVRI, Hipparcos, and Tycho Photometry}},
	Volume = 124,
	Year = 2012}

@article{DR1-DPACP-18,
	Adsurl = {http://adsabs.harvard.edu/abs/2016A%26A...595A...1G},
	Archiveprefix = {arXiv},
	Author = {{Gaia~Collaboration} and {Prusti}, T. and {de Bruijne}, J.H.J. and {Brown}, A.G.A. and {Vallenari}, A. and {Babusiaux}, C. and {Bailer-Jones}, C.A.L. and {Bastian}, U. and {Biermann}, M. and {Evans}, D.W. and {Eyer}, L. and {Jansen}, F. and {Jordi}, C. and {Klioner}, S.A. and {Lammers}, U. and {Lindegren}, L. and {Luri}, X. and {Mignard}, F. and {Milligan}, D.J. and {Panem}, C. and {Poinsignon}, V. and {Pourbaix}, D. and {Randich}, S. and {Sarri}, G. and {Sartoretti}, P. and {Siddiqui}, H.I. and {Soubiran}, C. and {Valette}, V. and {van Leeuwen}, F. and {Walton}, N.A. and {Aerts}, C. and {Arenou}, F. and {Cropper}, M. and {Drimmel}, R. and {H{\o}g}, E. and {Katz}, D. and {Lattanzi}, M.G. and {O'Mullane}, W. and {Grebel}, E.K. and {Holland}, A.D. and {Huc}, C. and {Passot}, X. and {Bramante}, L. and {Cacciari}, C. and {Casta\~{n}eda}, J. and {Chaoul}, L. and {Cheek}, N. and {De Angeli}, F. and {Fabricius}, C. and {Guerra}, R. and {Hern\'{a}ndez}, J. and {Jean-Antoine-Piccolo}, A. and {Masana}, E. and {Messineo}, R. and {Mowlavi}, N. and {Nienartowicz}, K. and {Ord\'{o}\~{n}ez-Blanco}, D. and {Panuzzo}, P. and {Portell}, J. and {Richards}, P.J. and {Riello}, M. and {Seabroke}, G.M. and {Tanga}, P. and {Th\'{e}venin}, F. and {Torra}, J. and {Els}, S.G. and {Gracia-Abril}, G. and {Comoretto}, G. and {Garcia-Reinaldos}, M. and {Lock}, T. and {Mercier}, E. and {Altmann}, M. and {Andrae}, R. and {Astraatmadja}, T.L. and {Bellas-Velidis}, I. and {Benson}, K. and {Berthier}, J. and {Blomme}, R. and {Busso}, G. and {Carry}, B. and {Cellino}, A. and {Clementini}, G. and {Cowell}, S. and {Creevey}, O. and {Cuypers}, J. and {Davidson}, M. and {De Ridder}, J. and {de Torres}, A. and {Delchambre}, L. and {Dell'Oro}, A. and {Ducourant}, C. and {Fr\'{e}mat}, Y. and {Garc\'{i}a-Torres}, M. and {Gosset}, E. and {Halbwachs}, J.-L. and {Hambly}, N.C. and {Harrison}, D.L. and {Hauser}, M. and {Hestroffer}, D. and {Hodgkin}, S.T. and {Huckle}, H.E. and {Hutton}, A. and {Jasniewicz}, G. and {Jordan}, S. and {Kontizas}, M. and {Korn}, A.J. and {Lanzafame}, A.C. and {Manteiga}, M. and {Moitinho}, A. and {Muinonen}, K. and {Osinde}, J. and {Pancino}, E. and {Pauwels}, T. and {Petit}, J.-M. and {Recio-Blanco}, A. and {Robin}, A.C. and {Sarro}, L.M. and {Siopis}, C. and {Smith}, M. and {Smith}, K.W. and {Sozzetti}, A. and {Thuillot}, W. and {van Reeven}, W. and {Viala}, Y. and {Abbas}, U. and {Abreu Aramburu}, A. and {Accart}, S. and {Aguado}, J.J. and {Allan}, P.M. and {Allasia}, W. and {Altavilla}, G. and {\'{A}lvarez}, M.A. and {Alves}, J. and {Anderson}, R.I. and {Andrei}, A.H. and {Anglada Varela}, E. and {Antiche}, E. and {Antoja}, T. and {Ant\'{o}n}, S. and {Arcay}, B. and {Atzei}, A. and {Ayache}, L. and {Bach}, N. and {Baker}, S.G. and {Balaguer-N\'{u}\~{n}ez}, L. and {Barache}, C. and {Barata}, C. and {Barbier}, A. and {Barblan}, F. and {Baroni}, M. and {Barrado y Navascu\'{e}s}, D. and {Barros}, M. and {Barstow}, M.A. and {Becciani}, U. and {Bellazzini}, M. and {Bellei}, G. and {Bello Garc\'{i}a}, A. and {Belokurov}, V. and {Bendjoya}, P. and {Berihuete}, A. and {Bianchi}, L. and {Bienaym\'{e}}, O. and {Billebaud}, F. and {Blagorodnova}, N. and {Blanco-Cuaresma}, S. and {Boch}, T. and {Bombrun}, A. and {Borrachero}, R. and {Bouquillon}, S. and {Bourda}, G. and {Bouy}, H. and {Bragaglia}, A. and {Breddels}, M.A. and {Brouillet}, N. and {Br\"{u}semeister}, T. and {Bucciarelli}, B. and {Budnik}, F. and {Burgess}, P. and {Burgon}, R. and {Burlacu}, A. and {Busonero}, D. and {Buzzi}, R. and {Caffau}, E. and {Cambras}, J. and {Campbell}, H. and {Cancelliere}, R. and {Cantat-Gaudin}, T. and {Carlucci}, T. and {Carrasco}, J.M. and {Castellani}, M. and {Charlot}, P. and {Charnas}, J. and {Charvet}, P. and {Chassat}, F. and {Chiavassa}, A. and {Clotet}, M. and {Cocozza}, G. and {Collins}, R.S. and {Collins}, P. and {Costigan}, G. and {Crifo}, F. and {Cross}, N.J.G. and {Crosta}, M. and {Crowley}, C. and {Dafonte}, C. and {Damerdji}, Y. and {Dapergolas}, A. and {David}, P. and {David}, M. and {De Cat}, P. and {de Felice}, F. and {de Laverny}, P. and {De Luise}, F. and {De March}, R. and {de Martino}, D. and {de Souza}, R. and {Debosscher}, J. and {del Pozo}, E. and {Delbo}, M. and {Delgado}, A. and {Delgado}, H.E. and {di Marco}, F. and {Di Matteo}, P. and {Diakite}, S. and {Distefano}, E. and {Dolding}, C. and {Dos Anjos}, S. and {Drazinos}, P. and {Dur\'{a}n}, J. and {Dzigan}, Y. and {Ecale}, E. and {Edvardsson}, B. and {Enke}, H. and {Erdmann}, M. and {Escolar}, D. and {Espina}, M. and {Evans}, N.W. and {Eynard Bontemps}, G. and {Fabre}, C. and {Fabrizio}, M. and {Faigler}, S. and {Falc\~{a}o}, A.J. and {Farr\`{a}s Casas}, M. and {Faye}, F. and {Federici}, L. and {Fedorets}, G. and {Fern\'{a}ndez-Hern\'{a}ndez}, J. and {Fernique}, P. and {Fienga}, A. and {Figueras}, F. and {Filippi}, F. and {Findeisen}, K. and {Fonti}, A. and {Fouesneau}, M. and {Fraile}, E. and {Fraser}, M. and {Fuchs}, J. and {Furnell}, R. and {Gai}, M. and {Galleti}, S. and {Galluccio}, L. and {Garabato}, D. and {Garc\'{i}a-Sedano}, F. and {Gar\'{e}}, P. and {Garofalo}, A. and {Garralda}, N. and {Gavras}, P. and {Gerssen}, J. and {Geyer}, R. and {Gilmore}, G. and {Girona}, S. and {Giuffrida}, G. and {Gomes}, M. and {Gonz\'{a}lez-Marcos}, A. and {Gonz\'{a}lez-N\'{u}\~{n}ez}, J. and {Gonz\'{a}lez-Vidal}, J.J. and {Granvik}, M. and {Guerrier}, A. and {Guillout}, P. and {Guiraud}, J. and {G\'{u}rpide}, A. and {Guti\'{e}rrez-S\'{a}nchez}, R. and {Guy}, L.P. and {Haigron}, R. and {Hatzidimitriou}, D. and {Haywood}, M. and {Heiter}, U. and {Helmi}, A. and {Hobbs}, D. and {Hofmann}, W. and {Holl}, B. and {Holland}, G. and {Hunt}, J.A.S. and {Hypki}, A. and {Icardi}, V. and {Irwin}, M. and {Jevardat de Fombelle}, G. and {Jofr\'{e}}, P. and {Jonker}, P.G. and {Jorissen}, A. and {Julbe}, F. and {Karampelas}, A. and {Kochoska}, A. and {Kohley}, R. and {Kolenberg}, K. and {Kontizas}, E. and {Koposov}, S.E. and {Kordopatis}, G. and {Koubsky}, P. and {Kowalczyk}, A. and {Krone-Martins}, A. and {Kudryashova}, M. and {Kull}, I. and {Bachchan}, R.K. and {Lacoste-Seris}, F. and {Lanza}, A.F. and {Lavigne}, J.-B. and {Le Poncin-Lafitte}, C. and {Lebreton}, Y. and {Lebzelter}, T. and {Leccia}, S. and {Leclerc}, N. and {Lecoeur-Taibi}, I. and {Lemaitre}, V. and {Lenhardt}, H. and {Leroux}, F. and {Liao}, S. and {Licata}, E. and {Lindstr{\o}m}, H.E.P. and {Lister}, T.A. and {Livanou}, E. and {Lobel}, A. and {L\"{o}ffler}, W. and {L\'{o}pez}, M. and {Lopez-Lozano}, A. and {Lorenz}, D. and {Loureiro}, T. and {MacDonald}, I. and {Magalh\~{a}es Fernandes}, T. and {Managau}, S. and {Mann}, R.G. and {Mantelet}, G. and {Marchal}, O. and {Marchant}, J.M. and {Marconi}, M. and {Marie}, J. and {Marinoni}, S. and {Marrese}, P.M. and {Marschalk\'{o}}, G. and {Marshall}, D.J. and {Mart\'{i}n-Fleitas}, J.M. and {Martino}, M. and {Mary}, N. and {Matijevi\v{c}}, G. and {Mazeh}, T. and {McMillan}, P.J. and {Messina}, S. and {Mestre}, A. and {Michalik}, D. and {Millar}, N.R. and {Miranda}, B.M.H. and {Molina}, D. and {Molinaro}, R. and {Molinaro}, M. and {Moln\'{a}r}, L. and {Moniez}, M. and {Montegriffo}, P. and {Monteiro}, D. and {Mor}, R. and {Mora}, A. and {Morbidelli}, R. and {Morel}, T. and {Morgenthaler}, S. and {Morley}, T. and {Morris}, D. and {Mulone}, A.F. and {Muraveva}, T. and {Musella}, I. and {Narbonne}, J. and {Nelemans}, G. and {Nicastro}, L. and {Noval}, L. and {Ord\'{e}novic}, C. and {Ordieres-Mer\'{e}}, J. and {Osborne}, P. and {Pagani}, C. and {Pagano}, I. and {Pailler}, F. and {Palacin}, H. and {Palaversa}, L. and {Parsons}, P. and {Paulsen}, T. and {Pecoraro}, M. and {Pedrosa}, R. and {Pentik\"{a}inen}, H. and {Pereira}, J. and {Pichon}, B. and {Piersimoni}, A.M. and {Pineau}, F.-X. and {Plachy}, E. and {Plum}, G. and {Poujoulet}, E. and {Pr\v{s}a}, A. and {Pulone}, L. and {Ragaini}, S. and {Rago}, S. and {Rambaux}, N. and {Ramos-Lerate}, M. and {Ranalli}, P. and {Rauw}, G. and {Read}, A. and {Regibo}, S. and {Renk}, F. and {Reyl\'{e}}, C. and {Ribeiro}, R.A. and {Rimoldini}, L. and {Ripepi}, V. and {Riva}, A. and {Rixon}, G. and {Roelens}, M. and {Romero-G\'{o}mez}, M. and {Rowell}, N. and {Royer}, F. and {Rudolph}, A. and {Ruiz-Dern}, L. and {Sadowski}, G. and {Sagrist\`{a} Sell\'{e}s}, T. and {Sahlmann}, J. and {Salgado}, J. and {Salguero}, E. and {Sarasso}, M. and {Savietto}, H. and {Schnorhk}, A. and {Schultheis}, M. and {Sciacca}, E. and {Segol}, M. and {Segovia}, J.C. and {Segransan}, D. and {Serpell}, E. and {Shih}, I-C. and {Smareglia}, R. and {Smart}, R.L. and {Smith}, C. and {Solano}, E. and {Solitro}, F. and {Sordo}, R. and {Soria Nieto}, S. and {Souchay}, J. and {Spagna}, A. and {Spoto}, F. and {Stampa}, U. and {Steele}, I.A. and {Steidelm\"{u}ller}, H. and {Stephenson}, C.A. and {Stoev}, H. and {Suess}, F.F. and {S\"{u}veges}, M. and {Surdej}, J. and {Szabados}, L. and {Szegedi-Elek}, E. and {Tapiador}, D. and {Taris}, F. and {Tauran}, G. and {Taylor}, M.B. and {Teixeira}, R. and {Terrett}, D. and {Tingley}, B. and {Trager}, S.C. and {Turon}, C. and {Ulla}, A. and {Utrilla}, E. and {Valentini}, G. and {van Elteren}, A. and {Van Hemelryck}, E. and {van Leeuwen}, M. and {Varadi}, M. and {Vecchiato}, A. and {Veljanoski}, J. and {Via}, T. and {Vicente}, D. and {Vogt}, S. and {Voss}, H. and {Votruba}, V. and {Voutsinas}, S. and {Walmsley}, G. and {Weiler}, M. and {Weingrill}, K. and {Werner}, D. and {Wevers}, T. and {Whitehead}, G. and {Wyrzykowski}, \L{}. and {Yoldas}, A. and {\v{Z}erjal}, M. and {Zucker}, S. and {Zurbach}, C. and {Zwitter}, T. and {Alecu}, A. and {Allen}, M. and {Allende Prieto}, C. and {Amorim}, A. and {Anglada-Escud\'{e}}, G. and {Arsenijevic}, V. and {Azaz}, S. and {Balm}, P. and {Beck}, M. and {Bernstein}, H.-H. and {Bigot}, L. and {Bijaoui}, A. and {Blasco}, C. and {Bonfigli}, M. and {Bono}, G. and {Boudreault}, S. and {Bressan}, A. and {Brown}, S. and {Brunet}, P.-M. and {Bunclark}, P. and {Buonanno}, R. and {Butkevich}, A.G. and {Carret}, C. and {Carrion}, C. and {Chemin}, L. and {Ch\'{e}reau}, F. and {Corcione}, L. and {Darmigny}, E. and {de Boer}, K.S. and {de Teodoro}, P. and {de Zeeuw}, P.T. and {Delle Luche}, C. and {Domingues}, C.D. and {Dubath}, P. and {Fodor}, F. and {Fr\'{e}zouls}, B. and {Fries}, A. and {Fustes}, D. and {Fyfe}, D. and {Gallardo}, E. and {Gallegos}, J. and {Gardiol}, D. and {Gebran}, M. and {Gomboc}, A. and {G\'{o}mez}, A. and {Grux}, E. and {Gueguen}, A. and {Heyrovsky}, A. and {Hoar}, J. and {Iannicola}, G. and {Isasi Parache}, Y. and {Janotto}, A.-M. and {Joliet}, E. and {Jonckheere}, A. and {Keil}, R. and {Kim}, D.-W. and {Klagyivik}, P. and {Klar}, J. and {Knude}, J. and {Kochukhov}, O. and {Kolka}, I. and {Kos}, J. and {Kutka}, A. and {Lainey}, V. and {LeBouquin}, D. and {Liu}, C. and {Loreggia}, D. and {Makarov}, V.V. and {Marseille}, M.G. and {Martayan}, C. and {Martinez-Rubi}, O. and {Massart}, B. and {Meynadier}, F. and {Mignot}, S. and {Munari}, U. and {Nguyen}, A.-T. and {Nordlander}, T. and {Ocvirk}, P. and {O'Flaherty}, K.S. and {Olias Sanz}, A. and {Ortiz}, P. and {Osorio}, J. and {Oszkiewicz}, D. and {Ouzounis}, A. and {Palmer}, M. and {Park}, P. and {Pasquato}, E. and {Peltzer}, C. and {Peralta}, J. and {P\'{e}turaud}, F. and {Pieniluoma}, T. and {Pigozzi}, E. and {Poels}, J. and {Prat}, G. and {Prod'homme}, T. and {Raison}, F. and {Rebordao}, J.M. and {Risquez}, D. and {Rocca-Volmerange}, B. and {Rosen}, S. and {Ruiz-Fuertes}, M.I. and {Russo}, F. and {Sembay}, S. and {Serraller Vizcaino}, I. and {Short}, A. and {Siebert}, A. and {Silva}, H. and {Sinachopoulos}, D. and {Slezak}, E. and {Soffel}, M. and {Sosnowska}, D. and {Strai\v{z}ys}, V. and {ter Linden}, M. and {Terrell}, D. and {Theil}, S. and {Tiede}, C. and {Troisi}, L. and {Tsalmantza}, P. and {Tur}, D. and {Vaccari}, M. and {Vachier}, F. and {Valles}, P. and {Van Hamme}, W. and {Veltz}, L. and {Virtanen}, J. and {Wallut}, J.-M. and {Wichmann}, R. and {Wilkinson}, M.I. and {Ziaeepour}, H. and {Zschocke}, S.},
	Doi = {10.1051/0004-6361/201629272},
	Eid = {A1},
	Eprint = {1609.04153},
	Journal = {\aap},
	Month = nov,
	Pages = {A1},
	Primaryclass = {astro-ph.IM},
	Title = {{The Gaia mission}},
	Volume = 595,
	Year = 2016}

@article{DR1-DPACP-20,
	Adsurl = {http://adsabs.harvard.edu/abs/2016A%26A...595A...6C},
	Archiveprefix = {arXiv},
	Author = {{Crowley}, C. and {Kohley}, R. and {Hambly}, N.~C. and {Davidson}, M. and {Abreu}, A. and {van Leeuwen}, F. and {Fabricius}, C. and {Seabroke}, G. and {de Bruijne}, J.~H.~J. and {Short}, A. and {Lindegren}, L. and {Brown}, A.~G.~A. and {Sarri}, G. and {Gare}, P. and {Prusti}, T. and {Prod'homme}, T. and {Mora}, A. and {Mart{\'{\i}}n-Fleitas}, J. and {Raison}, F. and {Lammers}, U. and {O'Mullane}, W. and {Jansen}, F.},
	Doi = {10.1051/0004-6361/201628990},
	Eid = {A6},
	Eprint = {1609.04240},
	Journal = {\aap},
	Month = nov,
	Pages = {A6},
	Primaryclass = {astro-ph.IM},
	Title = {{Gaia Data Release 1. On-orbit performance of the Gaia CCDs at L2}},
	Volume = 595,
	Year = 2016}

@ARTICLE{2013PASP..125..306F,
       author = {{Foreman-Mackey}, Daniel and {Hogg}, David W. and {Lang}, Dustin and {Goodman}, Jonathan},
        title = "{emcee: The MCMC Hammer}",
      journal = {\pasp},
         year = 2013,
        month = mar,
       volume = {125},
       number = {925},
        pages = {306},
          doi = {10.1086/670067},
archivePrefix = {arXiv},
       eprint = {1202.3665},
 primaryClass = {astro-ph.IM},
       adsurl = {https://ui.adsabs.harvard.edu/abs/2013PASP..125..306F}
}

@ARTICLE{DR3-DPACP-185,
	author = {{Gaia Collaboration} and {Vallenari}, A. and {Brown}, A.~G.~A. and {Prusti}, T. and {de Bruijne}, J.~H.~J. and {Arenou}, F. and {et al.}},
	title = "{Gaia Data Release 3. Summary of the content and survey properties}",
	journal = {\aap},
	year = 2023,
	month = jun,
	volume = {674},
	eid = {A1},
	pages = {A1},
	doi = {10.1051/0004-6361/202243940},
	archivePrefix = {arXiv},
	eprint = {2208.00211},
	primaryClass = {astro-ph.GA},
	adsurl = {https://ui.adsabs.harvard.edu/abs/2023A&A...674A...1G}
}

@ARTICLE{EDR3-DPACP-118,
	author = {{De Angeli}, F. and {Weiler}, M. and {Montegriffo}, P. and {Evans}, D.~W. and {Riello}, M. and {et al.}},
	title = "{Gaia Data Release 3. Processing and validation of BP/RP low-resolution spectral data}",
	journal = {\aap},
	year = 2023,
	month = jun,
	volume = {674},
	eid = {A2},
	pages = {A2},
	doi = {10.1051/0004-6361/202243680},
	archivePrefix = {arXiv},
	eprint = {2206.06143},
	primaryClass = {astro-ph.IM},
	adsurl = {https://ui.adsabs.harvard.edu/abs/2023A&A...674A...2D}
}

@ARTICLE{EDR3-DPACP-120,
	author = {{Montegriffo}, P. and {De Angeli}, F. and {Andrae}, R. and {Riello}, M. and {Pancino}, E. and {et al.}},
	title = "{Gaia Data Release 3. External calibration of BP/RP low-resolution spectroscopic data}",
	journal = {\aap},
	year = 2023,
	month = jun,
	volume = {674},
	eid = {A3},
	pages = {A3},
	doi = {10.1051/0004-6361/202243880},
	archivePrefix = {arXiv},
	eprint = {2206.06205},
	primaryClass = {astro-ph.IM},
	adsurl = {https://ui.adsabs.harvard.edu/abs/2023A&A...674A...3M}
}

@ARTICLE{DR3-DPACP-93,
	author = {{Gaia Collaboration} and {Montegriffo}, P. and {Bellazzini}, M. and {De Angeli}, F. and {Andrae}, R. and {Barstow}, M.~A. and {et al.}},
	title = "{Gaia Data Release 3. The Galaxy in your preferred colours: Synthetic photometry from Gaia low-resolution spectra}",
	journal = {\aap},
	year = 2023,
	month = jun,
	volume = {674},
	eid = {A33},
	pages = {A33},
	doi = {10.1051/0004-6361/202243709},
	archivePrefix = {arXiv},
	eprint = {2206.06215},
	primaryClass = {astro-ph.SR},
	adsurl = {https://ui.adsabs.harvard.edu/abs/2023A&A...674A..33G}
}

@ARTICLE{DR3-DPACP-101,
	author = {{Gaia Collaboration} and {Bailer-Jones}, C.~A.~L. and {Teyssier}, D. and {Delchambre}, L. and {Ducourant}, C. and {Garabato}, D. and {et al.}},
	title = "{Gaia Data Release 3. The extragalactic content}",
	journal = {\aap},
	year = 2023,
	month = jun,
	volume = {674},
	eid = {A41},
	pages = {A41},
	doi = {10.1051/0004-6361/202243232},
	archivePrefix = {arXiv},
	eprint = {2206.05681},
	primaryClass = {astro-ph.GA},
	adsurl = {https://ui.adsabs.harvard.edu/abs/2023A&A...674A..41G}
}

@article{DR4-DPACP-192,
	author = {Korn, A. and others},
	title = "{Stellar input libraries and simulations for astrophysical parametrization with Gaia}",
	year = 2026,
	journal = {in prep.}
}

@article{DR4-DPACP-297,
	author = {{Gaia Collaboration, et al.}},
	title = "{Gaia Data Release 4: content and properties}",
	year = 2026,
	journal = {in prep.}
}

@article{DR4-DPACP-281,
	author = {Evans, D.W. and others},
	title = "{Gaia Data Release 4: Photometric calibrations and catalogue}",
	year = 2026,
	journal = {in prep.}
}

@article{DR4-DPACP-282,
	author = {De Angeli, F. and others},
	title = "{Gaia Data Release 4: BP/RP spectra calibration and catalogue}",
	year = 2026,
	journal = {in prep.}
}

@article{DR4-DPACP-286,
	author = {Bellazzini, M. and others},
	title = "{Gaia Data Release 4: Synthetic photometry from Gaia BP/RP spectra and the Gaia-DR4 Synthetic Photometry Catalogue}",
	year = 2026,
	journal = {in prep.}
}

@ARTICLE{bohlin20,
       author = {{Bohlin}, Ralph C. and {Hubeny}, Ivan and {Rauch}, Thomas},
        title = "{New Grids of Pure-hydrogen White Dwarf NLTE Model Atmospheres and the HST/STIS Flux Calibration}",
      journal = {\aj},
         year = 2020,
        month = jul,
       volume = {160},
       number = {1},
          eid = {21},
        pages = {21},
          doi = {10.3847/1538-3881/ab94b4},
   archivePrefix = {arXiv},
       eprint = {2005.10945},
   primaryClass = {astro-ph.SR},
       adsurl = {https://ui.adsabs.harvard.edu/abs/2020AJ....160...21B}
}

@ARTICLE{bohlin14,
       author = {{Bohlin}, Ralph C. and {Gordon}, Karl D. and {Tremblay}, P. -E.},
        title = "{Techniques and Review of Absolute Flux Calibration from the Ultraviolet to the Mid-Infrared}",
      journal = {\pasp},
         year = 2014,
        month = aug,
       volume = {126},
       number = {942},
        pages = {711},
          doi = {10.1086/677655},
   archivePrefix = {arXiv},
       eprint = {1406.1707},
   primaryClass = {astro-ph.IM},
       adsurl = {https://ui.adsabs.harvard.edu/abs/2014PASP..126..711B}
}

@article{Pancino2021,
    author = {Pancino, E and Sanna, N and Altavilla, G and Marinoni, S and Rainer, M and Cocozza, G and Ragaini, S and Galleti, S and Bellazzini, M and Bragaglia, A and Tessicini, G and Voss, H and Carrasco, J M and Jordi, C and Harrison, D L and De Angeli, F and Evans, D W and Fanari, G},
    title = "{The Gaia spectrophotometric standard stars survey – V. Preliminary flux tables for the calibration of Gaia DR2 and (E)DR3}",
    journal = {Monthly Notices of the Royal Astronomical Society},
    volume = {503},
    number = {3},
    pages = {3660-3676},
    year = {2021},
    month = {03},
    issn = {0035-8711},
    doi = {10.1093/mnras/stab766},
    url = {https://doi.org/10.1093/mnras/stab766},
    eprint = {https://academic.oup.com/mnras/article-pdf/503/3/3660/36855213/stab766.pdf},
}

@article{storn,
   author = {Storn, Rainer and Price, Kenneth},
   year = {1997},
   month = {01},
   pages = {341-359},
   title = {Differential Evolution - A Simple and Efficient Heuristic for Global Optimization over Continuous Spaces},
   volume = {11},
   journal = {Journal of Global Optimization},
   doi = {10.1023/A:1008202821328}
}

@INPROCEEDINGS{ye,
   author = {{Ye}, J. and {Janardan}, R. and {Li}, Q.},
   title = "{GPCA: an efficient dimension reduction scheme for image compression and retrieval}",
   booktitle = {Proceedings of the tenth ACM SIGKDD international conference on Knowledge discovery and data mining},
   year = 2004,
   series = {KDD04, Seattle, Washington, USA.},
   editor = {ACM},
   pages = {354-363},
   doi = {10.1145/1014052.1014092},
   url = {http://dl.acm.org/citation.cfm?id=1014092}
}

@ARTICLE{Hippaphot1997,
       author = {{van Leeuwen}, F. and {Evans}, D.~W. and {Grenon}, M. and {Grossmann}, V. and {Mignard}, F. and {Perryman}, M.~A.~C.},
        title = "{The HIPPARCOS mission: photometric data.}",
      journal = {\aap},
         year = 1997,
        month = jul,
       volume = {323},
        pages = {L61-L64},
       adsurl = {https://ui.adsabs.harvard.edu/abs/1997A&A...323L..61V}
}

@ARTICLE{Altavilla2015,
       author = {{Altavilla}, G. and {Marinoni}, S. and {Pancino}, E. and {Galleti}, S. and {Ragaini}, S. and {Bellazzini}, M. and {Cocozza}, G. and {Bragaglia}, A. and {Carrasco}, J.~M. and {Castro}, A. and {Di Fabrizio}, L. and {Federici}, L. and {Figueras}, F. and {Gebran}, M. and {Jordi}, C. and {Masana}, E. and {Schuster}, W. and {Valentini}, G. and {Voss}, H.},
        title = "{The Gaia spectrophotometric standard stars survey: II. Instrumental effects of six ground-based observing campaigns}",
      journal = {Astronomische Nachrichten},
         year = 2015,
        month = aug,
       volume = {336},
       number = {6},
        pages = {515},
          doi = {10.1002/asna.201512176},
archivePrefix = {arXiv},
       eprint = {1505.00970},
 primaryClass = {astro-ph.IM},
       adsurl = {https://ui.adsabs.harvard.edu/abs/2015AN....336..515A}
}

@ARTICLE{Pancino_Landolt,
       author = {{Pancino}, E. and {Marrese}, P.~M. and {Marinoni}, S. and {Sanna}, N. and {Turchi}, A. and {Tsantaki}, M. and {Rainer}, M. and {Altavilla}, G. and {Monelli}, M. and {Monaco}, L.},
        title = "{The Gaia EDR3 view of Johnson-Kron-Cousins standard stars: the curated Landolt and Stetson collections}",
      journal = {\aap},
         year = 2022,
        month = aug,
       volume = {664},
          eid = {A109},
        pages = {A109},
          doi = {10.1051/0004-6361/202243939},
archivePrefix = {arXiv},
       eprint = {2205.06186},
 primaryClass = {astro-ph.SR},
       adsurl = {https://ui.adsabs.harvard.edu/abs/2022A&A...664A.109P}
}

@misc{Milliquas,
       author = {{Flesch}, E.~W.},
        title = "{VizieR Online Data Catalog: The Million Quasars (Milliquas) catalogue, version 7.2 (Flesch, 2021)}",
 howpublished = {VizieR On-line Data Catalog: VII/290.  Originally published in: 2015PASA...32...10F},
         year = 2021,
        month = may,
          eid = {VII/290},
       adsurl = {https://ui.adsabs.harvard.edu/abs/2021yCat.7290....0F}
}

@article{SDSS-DR16Q,
    author = {{Lyke}, B. W. and {Higley}, A. N. and {McLane}, J. N. and {McGurk}, R. C. and {Meisner}, A. M. and {Myers}, A. D. and {Palanque-Delabrouille}, N. and {Petitjean}, P. and {Salvi}, V. and {Schlegel}, D. J. and {Schneider}, D. P. and {Stalin}, C. S. and {Weible}, C. M. and {Yèche}, C. and {Alam}, S. and {Albareti}, F. D. and {Blanton}, M. R. and {Borissova}, J. and {Comparat}, J. and {Cui}, W. and {da Costa}, L. N. and {Dawson}, K. S. and {Gao}, Y. and {Garc{\'\i}a}, R. E. and {Garc{\'\i}a-Hern{\'{a}}ndez}, D. A. and {Garc{\'\i}a-P{\'{e}}rez}, A. E. and {Harding}, P. and {Hern{\'{a}}ndez {\'{A}}lamo}, F. and {Jia}, S. and {Kollmeier}, J. A. and {Krawczyk}, C. M. and {Malanushenko}, E. and {Malanushenko}, V. and {Masters}, K. L. and {Muna}, D. and {Neyrinck}, M. and {Oravetz}, D. and {Oravetz}, A. and {Pan}, K. and {P{\'{e}}rez-Fournon}, I. and {Pieri}, M. M. and {Pinsonneault}, M. and {Recio-Blanco}, A. and {Robin}, A. C. and {Ross}, A. J. and {Rossi}, G. and {Sayres}, C. and {Smith}, J. A. and {Stassun}, K. G. and {Tinker}, J. L. and {Vivas}, A. K. and {Weijmans}, P. A. and {Yanny}, B. and {Zasowski}, G. and {Zhao}, G.},
    title = "{The Sloan Digital Sky Survey Quasar Catalog: Fourteenth Data Release}",
    journal = {The Astrophysical Journal Supplement Series},
    volume = {250},
    number = {1},
    pages = {8},
    year = {2020},
    doi = {10.3847/1538-4365/abaaee},
    adsurl = {https://ui.adsabs.harvard.edu/abs/2020ApJS..250....8L}
}

@ARTICLE{EuclidPN,
       author = {{Euclid Collaboration} and {Paterson}, K. and {Schirmer}, M. and {Copin}, Y. and {Cuillandre}, J. -C. and {Gillard}, W. and {Guti{\'e}rrez Soto}, L.~A. and {Guzzo}, L. and {Hoekstra}, H. and {Kitching}, T. and {Paltani}, S. and {Percival}, W.~J. and {Scodeggio}, M. and {Stanghellini}, L. and {Appleton}, P.~N. and {Laureijs}, R. and {Mellier}, Y. and {Aghanim}, N. and {Altieri}, B. and {Amara}, A. and {Auricchio}, N. and {Baldi}, M. and {Bender}, R. and {Bodendorf}, C. and {Bonino}, D. and {Branchini}, E. and {Brescia}, M. and {Brinchmann}, J. and {Camera}, S. and {Capobianco}, V. and {Carbone}, C. and {Carretero}, J. and {Castander}, F.~J. and {Castellano}, M. and {Cavuoti}, S. and {Cimatti}, A. and {Cledassou}, R. and {Congedo}, G. and {Conselice}, C.~J. and {Conversi}, L. and {Corcione}, L. and {Courbin}, F. and {Da Silva}, A. and {Degaudenzi}, H. and {Dinis}, J. and {Douspis}, M. and {Dubath}, F. and {Dupac}, X. and {Ferriol}, S. and {Frailis}, M. and {Franceschi}, E. and {Fumana}, M. and {Galeotta}, S. and {Garilli}, B. and {Gillis}, B. and {Giocoli}, C. and {Grazian}, A. and {Grupp}, F. and {Haugan}, S.~V.~H. and {Holmes}, W. and {Hornstrup}, A. and {Hudelot}, P. and {Jahnke}, K. and {K{\"u}mmel}, M. and {Kiessling}, A. and {Kilbinger}, M. and {Kohley}, R. and {Kubik}, B. and {Kunz}, M. and {Kurki-Suonio}, H. and {Ligori}, S. and {Lilje}, P.~B. and {Lloro}, I. and {Maiorano}, E. and {Mansutti}, O. and {Marggraf}, O. and {Markovic}, K. and {Marulli}, F. and {Massey}, R. and {Medinaceli}, E. and {Mei}, S. and {Meneghetti}, M. and {Meylan}, G. and {Moresco}, M. and {Moscardini}, L. and {Nakajima}, R. and {Niemi}, S. -M. and {Nightingale}, J.~W. and {Nutma}, T. and {Padilla}, C. and {Pasian}, F. and {Pedersen}, K. and {Polenta}, G. and {Poncet}, M. and {Popa}, L.~A. and {Raison}, F. and {Renzi}, A. and {Rhodes}, J. and {Riccio}, G. and {Rix}, H. -W. and {Romelli}, E. and {Roncarelli}, M. and {Rossetti}, E. and {Saglia}, R. and {Sartoris}, B. and {Schneider}, P. and {Secroun}, A. and {Seidel}, G. and {Serrano}, S. and {Sirignano}, C. and {Sirri}, G. and {Skottfelt}, J. and {Stanco}, L. and {Tallada-Cresp{\'\i}}, P. and {Taylor}, A.~N. and {Tereno}, I. and {Toledo-Moreo}, R. and {Torradeflot}, F. and {Tutusaus}, I. and {Valenziano}, L. and {Vassallo}, T. and {Wang}, Y. and {Weller}, J. and {Zamorani}, G. and {Zoubian}, J. and {Andreon}, S. and {Bardelli}, S. and {Bozzo}, E. and {Colodro-Conde}, C. and {Di Ferdinando}, D. and {Farina}, M. and {Graci{\'a}-Carpio}, J. and {Keih{\"a}nen}, E. and {Lindholm}, V. and {Maino}, D. and {Mauri}, N. and {Scottez}, V. and {Tenti}, M. and {Zucca}, E. and {Akrami}, Y. and {Baccigalupi}, C. and {Ballardini}, M. and {Biviano}, A. and {Borlaff}, A.~S. and {Burigana}, C. and {Cabanac}, R. and {Cappi}, A. and {Carvalho}, C.~S. and {Casas}, S. and {Castignani}, G. and {Castro}, T. and {Chambers}, K.~C. and {Cooray}, A.~R. and {Coupon}, J. and {Courtois}, H.~M. and {Davini}, S. and {De Lucia}, G. and {Desprez}, G. and {Escartin}, J.~A. and {Escoffier}, S. and {Ferrero}, I. and {Gabarra}, L. and {Garcia-Bellido}, J. and {George}, K. and {Giacomini}, F. and {Gozaliasl}, G. and {Hildebrandt}, H. and {Hook}, I. and {Kajava}, J.~J.~E. and {Kansal}, V. and {Kirkpatrick}, C.~C. and {Legrand}, L. and {Loureiro}, A. and {Magliocchetti}, M. and {Mainetti}, G. and {Maoli}, R. and {Marcin}, S. and {Martinelli}, M. and {Martinet}, N. and {Martins}, C.~J.~A.~P. and {Matthew}, S. and {Maurin}, L. and {Metcalf}, R.~B. and {Monaco}, P. and {Morgante}, G. and {Nadathur}, S. and {Patrizii}, L. and {Pollack}, J. and {Porciani}, C. and {Potter}, D. and {P{\"o}ntinen}, M. and {S{\'a}nchez}, A.~G. and {Sakr}, Z. and {Schneider}, A. and {Sefusatti}, E. and {Sereno}, M. and {Shulevski}, A. and {Stadel}, J. and {Steinwagner}, J. and {Valieri}, C.},
        title = "{Euclid preparation. XXVII. A UV-NIR spectral atlas of compact planetary nebulae for wavelength calibration}",
      journal = {\aap},
         year = 2023,
        month = jun,
       volume = {674},
          eid = {A172},
        pages = {A172},
          doi = {10.1051/0004-6361/202346252},
archivePrefix = {arXiv},
       eprint = {2303.15525},
 primaryClass = {astro-ph.GA},
       adsurl = {https://ui.adsabs.harvard.edu/abs/2023A&A...674A.172E}
}

@ARTICLE{NGSL,
       author = {{Pal}, Tathagata and {Khan}, Islam and {Worthey}, Guy and {Gregg}, Michael D. and {Silva}, David R.},
        title = "{HST Low-resolution Stellar Library}",
      journal = {\apjs},
         year = 2023,
        month = jun,
       volume = {266},
       number = {2},
          eid = {41},
        pages = {41},
          doi = {10.3847/1538-4365/accea7},
archivePrefix = {arXiv},
       eprint = {2301.05335},
 primaryClass = {astro-ph.SR},
       adsurl = {https://ui.adsabs.harvard.edu/abs/2023ApJS..266...41P}
}

@ARTICLE{UVES,
       author = {{Borisov}, Sviatoslav B. and {Chilingarian}, Igor V. and {Rubtsov}, Evgenii V. and {Ledoux}, C{\'e}dric and {Melo}, Claudio and {Grishin}, Kirill A. and {Katkov}, Ivan Yu. and {Goradzhanov}, Vladimir S. and {Afanasiev}, Anton V. and {Kasparova}, Anastasia V. and {Saburova}, Anna S.},
        title = "{New Generation Stellar Spectral Libraries in the Optical and Near-infrared. I. The Recalibrated UVES-POP Library for Stellar Population Synthesis}",
      journal = {\apjs},
         year = 2023,
        month = may,
       volume = {266},
       number = {1},
          eid = {11},
        pages = {11},
          doi = {10.3847/1538-4365/acc321},
archivePrefix = {arXiv},
       eprint = {2211.09130},
 primaryClass = {astro-ph.IM},
       adsurl = {https://ui.adsabs.harvard.edu/abs/2023ApJS..266...11B}
}

@ARTICLE{XSL,
       author = {{Verro}, K. and {Trager}, S.~C. and {Peletier}, R.~F. and {Lan{\c{c}}on}, A. and {Gonneau}, A. and {Vazdekis}, A. and {Prugniel}, P. and {Chen}, Y. -P. and {Coelho}, P.~R.~T. and {S{\'a}nchez-Bl{\'a}zquez}, P. and {Martins}, L. and {Arentsen}, A. and {Lyubenova}, M. and {Falc{\'o}n-Barroso}, J. and {Dries}, M.},
        title = "{The X-shooter Spectral Library (XSL): Data Release 3}",
      journal = {\aap},
         year = 2022,
        month = apr,
       volume = {660},
          eid = {A34},
        pages = {A34},
          doi = {10.1051/0004-6361/202142388},
archivePrefix = {arXiv},
       eprint = {2110.10188},
 primaryClass = {astro-ph.SR},
       adsurl = {https://ui.adsabs.harvard.edu/abs/2022A&A...660A..34V}
}

@unpublished{LL:MTZ-002,
	Author = {{Tsantaki}, M. and {Pancino}, E. and {Sanna}, N. and {Rainer}, M. and {Altavilla}, G. and {Marinoni}, S.},
	Note = {{Gaia} Data Processing and Analysis Consortium (DPAC) technical note GAIA-C5-TN-OAA-MTZ-002, \url{http://www.cosmos.esa.int/web/gaia/public-dpac-documents}},
	Title = "{Third post-launch release (V3) of {\em Gaia} external Spectro-Photometric Standard Stars}",
	Url = {https://dms.cosmos.esa.int/COSMOS/doc_fetch.php?id=xxx},
	Year = {2026}
}

@ARTICLE{Cooke,
       author = {{Cooke}, Ryan J. and {Suzuki}, Nao and {Prochaska}, J. Xavier},
        title = "{Featureless stars: flux calibration for extremely large telescopes}",
      journal = {\mnras},
         year = 2026,
        month = feb,
       volume = {546},
       number = {2},
          eid = {staf2246},
        pages = {staf2246},
          doi = {10.1093/mnras/staf2246},
archivePrefix = {arXiv},
       eprint = {2601.05343},
 primaryClass = {astro-ph.SR},
       adsurl = {https://ui.adsabs.harvard.edu/abs/2026MNRAS.546f2246C}
}

@ARTICLE{DESY6,
       author = {{Rykoff}, E.~S. and {Tucker}, D.~L. and {Burke}, D.~L. and {Allam}, S.~S. and {Bechtol}, K. and {Bernstein}, G.~M. and {Brout}, D. and {Gruendl}, R.~A. and {Lasker}, J. and {Smith}, J.~A. and {Wester}, W.~C. and {Yanny}, B. and {Abbott}, T.~M.~C. and {Aguena}, M. and {Alves}, O. and {Andrade-Oliveira}, F. and {Annis}, J. and {Bacon}, D. and {Bertin}, E. and {Brooks}, D. and {Carnero Rosell}, A. and {Carretero}, J. and {Castander}, F.~J. and {Choi}, A. and {da Costa}, L.~N. and {Pereira}, M.~E.~S. and {Davis}, T.~M. and {De Vicente}, J. and {Diehl}, H.~T. and {Doel}, P. and {Drlica-Wagner}, A. and {Everett}, S. and {Ferrero}, I. and {Frieman}, J. and {Garc{\'\i}a-Bellido}, J. and {Giannini}, G. and {Gruen}, D. and {Gutierrez}, G. and {Hinton}, S.~R. and {Hollowood}, D.~L. and {James}, D.~J. and {Kuehn}, K. and {Lahav}, O. and {Marshall}, J.~L. and {Mena-Fern{\'a}ndez}, J. and {Menanteau}, F. and {Myles}, J. and {Nord}, B.~D. and {Ogando}, R.~L.~C. and {Palmese}, A. and {Pieres}, A. and {Plazas Malag{\'o}n}, A.~A. and {Raveri}, M. and {Rodgr{\'\i}guez-Monroy}, M. and {Sanchez}, E. and {Santiago}, B. and {Schubnell}, M. and {Sevilla-Noarbe}, I. and {Smith}, M. and {Soares-Santos}, M. and {Suchyta}, E. and {Swanson}, M.~E.~C. and {Varga}, T.~N. and {Vincenzi}, M. and {Walker}, A.~R. and {Weaverdyck}, N. and {Wiseman}, P.},
        title = "{The Dark Energy Survey Six-Year Calibration Star Catalog}",
      journal = {arXiv e-prints},
         year = 2023,
        month = may,
          eid = {arXiv:2305.01695},
        pages = {arXiv:2305.01695},
          doi = {10.48550/arXiv.2305.01695},
archivePrefix = {arXiv},
       eprint = {2305.01695},
 primaryClass = {astro-ph.IM},
       adsurl = {https://ui.adsabs.harvard.edu/abs/2023arXiv230501695R}
}

@ARTICLE{vanderHucht2001,
       author = {{van der Hucht}, Karel A.},
        title = "{The VIIth catalogue of galactic Wolf-Rayet stars}",
      journal = {\nar},
         year = 2001,
        month = feb,
       volume = {45},
       number = {3},
        pages = {135-232},
          doi = {10.1016/S1387-6473(00)00112-3},
       adsurl = {https://ui.adsabs.harvard.edu/abs/2001NewAR..45..135V}
}

@ARTICLE{Mauerhan2011,
       author = {{Mauerhan}, Jon C. and {Van Dyk}, Schuyler D. and {Morris}, Patrick W.},
        title = "{Red Eyes on Wolf-Rayet Stars: 60 New Discoveries via Infrared Color Selection}",
      journal = {\aj},
         year = 2011,
        month = aug,
       volume = {142},
       number = {2},
          eid = {40},
        pages = {40},
          doi = {10.1088/0004-6256/142/2/40},
archivePrefix = {arXiv},
       eprint = {1105.5134},
 primaryClass = {astro-ph.GA},
       adsurl = {https://ui.adsabs.harvard.edu/abs/2011AJ....142...40M}
}

@ARTICLE{Shara2012,
       author = {{Shara}, Michael M. and {Faherty}, Jacqueline K. and {Zurek}, David and {Moffat}, Anthony F.~J. and {Gerke}, Jill and {Doyon}, Ren{\'e} and {Artigau}, Etienne and {Drissen}, Laurent},
        title = "{A Near-infrared Survey of the Inner Galactic Plane for Wolf-Rayet Stars. II. Going Fainter: 71 More New W-R Stars}",
      journal = {\aj},
         year = 2012,
        month = jun,
       volume = {143},
       number = {6},
          eid = {149},
        pages = {149},
          doi = {10.1088/0004-6256/143/6/149},
archivePrefix = {arXiv},
       eprint = {1106.2196},
 primaryClass = {astro-ph.GA},
       adsurl = {https://ui.adsabs.harvard.edu/abs/2012AJ....143..149S}
}

@ARTICLE{Kanarek2015,
       author = {{Kanarek}, G. and {Shara}, M. and {Faherty}, J. and {Zurek}, D. and {Moffat}, A.},
        title = "{A near-infrared survey of the inner Galactic plane for Wolf-Rayet stars - III. New methods: faintest WR stars}",
      journal = {\mnras},
         year = 2015,
        month = sep,
       volume = {452},
       number = {3},
        pages = {2858-2878},
          doi = {10.1093/mnras/stv1342},
archivePrefix = {arXiv},
       eprint = {1403.0975},
 primaryClass = {astro-ph.SR},
       adsurl = {https://ui.adsabs.harvard.edu/abs/2015MNRAS.452.2858K}
}

@INPROCEEDINGS{ngsl16,
       author = {{Heap}, S.~R. and {Lindler}, D.},
        title = "{From Hubble's Next Generation Spectral Library (NGSL) to Absolute Fluxes}",
    booktitle = {The Science of Calibration},
         year = 2016,
       editor = {{Deustua}, S. and {Allam}, S. and {Tucker}, D. and {Smith}, J.~A.},
       series = {Astronomical Society of the Pacific Conference Series},
       volume = {503},
        month = may,
        pages = {211},
       adsurl = {https://ui.adsabs.harvard.edu/abs/2016ASPC..503..211H}
}

@ARTICLE{DAWD,
       author = {{Axelrod}, Tim and {Saha}, Abhijit and {Matheson}, Thomas and {Olszewski}, Edward W. and {Bohlin}, Ralph C. and {Calamida}, Annalisa and {Claver}, Jenna and {Deustua}, Susana and {Holberg}, Jay B. and {Hubeny}, Ivan and {Mackenty}, John W. and {Malanchev}, Konstantin and {Narayan}, Gautham and {Points}, Sean and {Rest}, Armin and {Sabbi}, Elena and {Stubbs}, Christopher W.},
        title = "{All-sky Faint DA White Dwarf Spectrophotometric Standards for Astrophysical Observatories: The Complete Sample}",
      journal = {\apj},
         year = 2023,
        month = jul,
       volume = {951},
       number = {1},
          eid = {78},
        pages = {78},
          doi = {10.3847/1538-4357/acd333},
archivePrefix = {arXiv},
       eprint = {2305.07563},
 primaryClass = {astro-ph.SR},
       adsurl = {https://ui.adsabs.harvard.edu/abs/2023ApJ...951...78A}
}

@ARTICLE{2023MNRAS.521..585C,
       author = {{Crowther}, Paul A. and {Rate}, G. and {Bestenlehner}, Joachim M.},
        title = "{Line luminosities of Galactic and Magellanic Cloud Wolf-Rayet stars}",
      journal = {\mnras},
         year = 2023,
        month = may,
       volume = {521},
       number = {1},
        pages = {585-612},
          doi = {10.1093/mnras/stad418},
archivePrefix = {arXiv},
       eprint = {2301.11297},
 primaryClass = {astro-ph.SR},
       adsurl = {https://ui.adsabs.harvard.edu/abs/2023MNRAS.521..585C}
}

@ARTICLE{1995A&AS..113..459H,
       author = {{Hamann}, W.-R. and {Koesterke}, L. and {Wessolowski}, U.},
        title = "{Spectral atlas of the Galactic Wolf-Rayet stars (WN sequence).}",
      journal = {\aaps},
         year = 1995,
        month = nov,
       volume = {113},
        pages = {459},
       adsurl = {https://ui.adsabs.harvard.edu/abs/1995A&AS..113..459H}
}

@ARTICLE{1990A&A...238..207V,
       author = {{Vreux}, J.-M. and {Andrillat}, Y. and {Biemont}, E.},
        title = "{Near-infrared observations of galactic northern Wolf-Rayet stars.}",
      journal = {\aap},
         year = 1990,
        month = nov,
       volume = {238},
        pages = {207},
       adsurl = {https://ui.adsabs.harvard.edu/abs/1990A&A...238..207V}
}

@ARTICLE{2008BaltA..17...39N,
       author = {{Nugis}, T. and {Annuk}, K. and {Hirv}, A. and {Niedzielski}, A. and {Czart}, K.},
        title = "{Near Infrared Spectra of Galactic Wolf-Rayet Stars}",
      journal = {Baltic Astronomy},
         year = 2008,
        month = jan,
       volume = {17},
        pages = {39-49},
       adsurl = {https://ui.adsabs.harvard.edu/abs/2008BaltA..17...39N}
}

@ARTICLE{RuzMieres2026,
    author = {{Ruz-Mieres}, D. and {De Angeli}, F. and {Montegriffo}, P. and {Palaversa}, L. and {Evans}, D. W.},
    title = "{GaiaXPy: a Python package for Gaia XP spectra}",
    journal = {in prep.},
    year = 2026,
    adsurl = {}
    }


\begin{appendix} 
\section{Acknowledgements}\label{app:acknowledgements}
\label{sec:app_ack}

The Italian participation in DPAC has been supported by Istituto Nazionale di Astrofisica (INAF) and the Agenzia Spaziale Italiana (ASI) through grants I/037/08/0,  I/058/10/0,  2014-025-R.0, 2014-025-R.1.2015, 2018-24-HH.0 and 2025-10-HH.0 (PI M.G. Lattanzi), and grant 2025-10-HH.0 (PI M.G. Lattanzi to June 2026; PI R. Drimmel from June 2026 on) to INAF.

Co-funded by the European Union (ERC-2022-AdG, {\em "StarDance: the non-canonical evolution of stars in clusters"}, Grant Agreement 101093572, PI: E. Pancino).

This work used IRIS computing resources funded by the Science and Technology Facilities Council (UK).

R.A.\ thanks the German Space Agency DLR for support (grants 50QG1403, 50QG2102, and 50QG2605) and gratefully acknowledges the financial support provided by the German Federal Ministry of Research, Technology and Space (BMFTR) in the framework of the Knowledge creates perspectives for the region!, for the project StStG – DZA – Aufbauphase: Deutsches Zentrum f\"ur Astrophysik, Gro\ss{}forschungszentrum in der s\"achsischen Lausitz: Aufbauphase 2026, grant number 03WSP1746.

The Spanish MICIN/AEI/10.13039/501100011033 and by the "ERDF A way of making Europe" funds by the European Union through grants PID2021-122842OB-C21 and PID2024-157964OB-C21, and the Institute of Cosmos Sciences University of Barcelona (ICCUB, Unidad de Excelencia ’Mar\'{\i}a de Maeztu’) through grant CEX2024-001451-M and the project 2021-SGR-00679 GRC de l'Ag\`encia de Gesti\'o d'Ajuts Universitaris i de Recerca (Generalitat de Catalunya).

\section{Value-added inverse bases and the bias-variance tradeoff}
\label{sec:appendix_tikhonov}

Reconstructing absolute spectral energy distributions (SEDs) from the continuous BP/RP coefficients is an ill-posed inverse problem. As Section~\ref{sec:basisInversion} details, the pipeline utilises a hard quenching strategy (singular value decomposition truncation) to regularise the inversion of the effective design matrix, $K_\mathrm{basis}$. 

To provide an alternative reconstruction that optimises the bias-variance tradeoff (balancing spectral resolution against algorithmic noise), the \gaiaxpy package provides alternative inverse bases generated via Tikhonov regularisation.

\subsection{Mathematical formulation of the hybrid inversion}
The term ``hybrid'' refers to a two-stage approach to optimise and execute the basis inversion. In the first stage, we determine the optimal smoothing parameter $f$ by evaluating the L-curve of a second-order derivative penalty. The L-curve plots the norm of the residuals against the norm of the smoothing penalty on a logarithmic scale. The optimal parameter lies at the point of maximum curvature (the ``corner'' or ``knee'' of this L-shaped plot). This stage identifies the trade-off between preserving spectral resolution (minimising data residuals) and amplifying high-frequency noise (constraining model complexity).

Once $f$ is established, the second stage executes the matrix inversion utilising an unweighted zeroth-order Tikhonov regularisation (ridge regression). Rather than abruptly truncating the singular value space, this zeroth-order formulation derives the inverse transformation matrix $H$ by minimising a penalised least-squares objective function. For a given continuous source spectrum $s$ and an observed coefficient vector $b$, the solution is:
$$s = \arg\min_{s} \left( ||K_\textrm{basis} s - b||^2 + f ||s||^2 \right)$$
where $f$ is the positive smoothing parameter that penalises the magnitude of the reconstructed spectrum vector.

The closed-form solution to this minimisation yields the regularised inverse transformation matrix:
$$H = (K_\textrm{basis}^T K_\textrm{basis} + f \mathbf{I})^{-1} K_\textrm{basis}^T$$
where $\mathbf{I}$ is the identity matrix.

By tuning $f$ within this two-stage framework, we control the stiffness of the reconstruction. To allow users to choose the optimal reconstruction for their science cases, \gaiaxpy distributes two sets of Tikhonov-regularised inverse matrices for the RP photometer.

\subsection{The fiducial bases (optimal resolution)}
The standard alternative bases are generated using an optimal Tikhonov penalty ($f\simeq0.017$ for BP and $f\simeq0.042$ for RP). This configuration preserves the spectral resolving power of the prisms, recovering sharp molecular bands (e.g., TiO) and atomic features in bright calibrator stars. Because this matrix is flexible, it allows raw Poisson noise to propagate to the final SED, producing larger, realistic formal errors.

\subsection{The smooth bases (faint-source optimisation)}
For faint sources ($G > 17.5$) or featureless continua like white dwarfs, the dense B-spline knots can overfit local Poisson noise, resulting in non-physical ringing. To combat this, \gaiaxpy provides a supplementary ``smooth'' basis set, generated with a stiffer Tikhonov penalty ($f=0.080$ for RP). This acts as a low-pass filter, suppressing the internal variance and forcing the SED into a smooth continuum.

\subsection{The smooth bases (error propagation and normalised residuals)}
Users must exercise caution when evaluating normalised residuals across these two basis sets. In basis inversion, the output covariance matrix $C_\mathrm{out}$ is derived from the input noise $\Sigma_\mathrm{cc}$ and the inverse matrix $H$:
\begin{equation}
C_\mathrm{out} = H \cdot \Sigma_\mathrm{cc} \cdot H^T
\end{equation}
 
When applying the smooth ($f=0.080$) basis, the stiff penalty matrix dampens the elements of $H$, artificially shrinking the propagated formal errors. If this smooth basis is applied to a bright star with absorption lines, the model fails to trace the sharp spectral valleys. Because the raw flux differences are large while the formal errors are artificially suppressed, the normalised residuals explode. Conversely, the fiducial basis ($f=0.042$) produces stable normalised residuals across all spectral types because the formal errors reflect the true uncertainty of the instrument's dispersion limits.

\section{\gaia-related acronyms}\label{sec:acronyms}

\begin{table}[hp]
    \caption{\gaia-related acronyms used in the paper. Each acronym is also defined at its first occurrence in the paper.}
    \label{tab:acronyms}
    \centering
    \begin{tabular}{l|l|l}\hline\hline
Acronym & Description & See \\\hline

AF & Astrometric Field & \secref{integrated_g_comp} \\
AL & ALong scan direction & \secref{im} \\
BP & Blue Photometer & \secref{introduction} \\
DE & Differential Evolution Algorithm & \secref{opt} \\
FoV(s) &  Field(s) of View & \secref{faint} \\
G, G$_\mathrm{BP}$, G$_\mathrm{RP}$ & Integrated \gaia magnitudes &\secref{calibrators} \\
JKC & Johnson-Kron-Cousins  & \secref{ground_based_comp} \\
PVL & Passband Validation Library   & \secref{calibrators} \\
RP & Red Photometer & \secref{introduction} \\
\multirow{2}{*}{SPSS} & Spectro-Photometric Standard   & \multirow{2}{*}{\secref{calibrators}} \\
& Stars & \\TDI & Time Delayed Integration & \secref{validation} \\
XP & Blue and/or Red Photometer & \secref{im_sub} \\
\end{tabular}
\end{table}

\end{appendix}

\end{document}